\def\torchextendedversion{}
\PassOptionsToPackage{dvipsnames}{xcolor}
\documentclass[runningheads]{llncs}

\usepackage[T1]{fontenc}
\usepackage{microtype}
\usepackage[numbers,sort&compress]{natbib}
\usepackage[usenames,dvipsnames]{xcolor}
\usepackage{amsmath,amssymb}

\usepackage{amsthm}
\makeatletter
\def\thm@space@setup{\thm@preskip=3pt plus 1pt minus 1pt
  \thm@postskip=\thm@preskip}
\makeatother
\usepackage{thmtools}
\usepackage{thm-restate}
\usepackage{schedules}
\usepackage{wrapfig}
\usepackage{float}
\usepackage{needspace}
\makeatletter
\renewcommand\section{\@startsection{section}{1}{\z@}%
                       {-12\p@ \@plus -2\p@ \@minus -2\p@}%
                       {6\p@ \@plus 2\p@ \@minus 2\p@}%
                       {\normalfont\large\bfseries\boldmath
                        \rightskip=\z@ \@plus 8em\pretolerance=10000 }}
\makeatother
\usepackage{enumitem}
\setlist{topsep=3pt, partopsep=0pt, itemsep=1pt, parsep=0pt}
\usepackage[ruled,vlined]{algorithm2e}
\usepackage{xr}
\usepackage[colorlinks]{hyperref}
\usepackage{orcidlink}
\renewcommand{\orcidID}[1]{\unskip\,\orcidlink{#1}}
\usepackage{cleveref}

\newif\ifevaluationchanges
\evaluationchangesfalse
\ifevaluationchanges\else\hypersetup{hidelinks}\fi
\usepackage{booktabs,longtable,colortbl,textcomp,adjustbox}
\usepackage{pgfplots}
\usepgfplotslibrary{groupplots}
\usetikzlibrary{calc}
\pgfplotsset{compat=1.18}
\newcommand{\evaluationrulecolor}{\ifevaluationchanges\color{red}\else\color{black}\fi}
\newcommand{\evaluationtablerules}{\ifevaluationchanges\arrayrulecolor{red}\else\arrayrulecolor{gray!65}\fi}
\newcommand{\evaluationplot}[1]{%
  \ifevaluationchanges
    \fcolorbox{red}{white}{\begin{minipage}{\dimexpr\linewidth-2\fboxsep-2\fboxrule\relax}\centering\color{red}#1\end{minipage}}%
  \else #1\fi}
\makeatletter
\newcommand{\evaluationredfloats}{%
  \let\evaluationoriginalfloatboxreset\@floatboxreset
  \def\@floatboxreset{\evaluationoriginalfloatboxreset\color{red}}%
  \let\evaluationoriginalmakecaption\@makecaption
  \long\def\@makecaption##1##2{\color{red}\evaluationoriginalmakecaption{##1}{##2}}}

\newcommand{\evaluationbibcolor}[1]{%
  \ifevaluationchanges
    \ifcsname evaluation@newbib@#1\endcsname\color{red}\def\@urlcolor{red}\else\normalcolor\let\@urlcolor\evaluationoriginalurlcolor\fi
  \fi}
\def\evaluationlbibitem[#1]#2{\evaluationbibcolor{#2}\evaluationoriginalbibitem[#1]{#2}}
\def\evaluationbibitem#1{\evaluationbibcolor{#1}\evaluationoriginalbibitem{#1}}
\AtBeginDocument{%
  \let\evaluationoriginalurlcolor\@urlcolor
  \let\evaluationoriginalbibitem\bibitem
  \renewcommand{\bibitem}{\@ifnextchar[{\evaluationlbibitem}{\evaluationbibitem}}}
\expandafter\def\csname evaluation@newbib@torch-simulator\endcsname{}
\expandafter\def\csname evaluation@newbib@cloudpingdataset\endcsname{}
\expandafter\def\csname evaluation@newbib@cloudpingmethod\endcsname{}
\expandafter\def\csname evaluation@newbib@sleepymodel\endcsname{}
\expandafter\def\csname evaluation@newbib@permissionlessconsensus\endcsname{}
\makeatother

\newcommand{\shepherdchange}[1]{%
  \ifpreproceedingsmode #1\else
    {\ifevaluationchanges\color{red}\fi #1}%
  \fi}

\newif\iflncs \lncsfalse
\newif\ifpreproceedingsmode
\newcommand{\preproceedings}{\preproceedingsmodetrue}
\newcommand{\extendedref}[1]{%
  \ifpreproceedingsmode\ref*{extended-#1}\else\ref{#1}\fi}
\newcommand{\appendixref}[1]{%
  Appendix~\extendedref{#1}%
  \ifpreproceedingsmode\ of~\cite{torch-extended}\fi}

\newcommand{\src}[1]{\mathsf{source}(#1)}
\newcommand{\tgt}[1]{\mathsf{target}(#1)}
\newcommand{\estart}[1]{\mathsf{epochStart}(#1)}

\newcommand{\sourceEpoch}[1]{\mathsf{sourceEpoch}(#1)}
\newcommand{\targetEpoch}[1]{\mathsf{targetEpoch}(#1)}

\newcommand{\QCset}{\mathsf{QC}}
\newcommand{\AggQCset}{\mathsf{AggQC}}
\newcommand{\aqc}{\mathit{aggqc}}
\newcommand{\qcof}[1]{\mathsf{qcOf}(#1)}
\newcommand{\parentof}[1]{\mathsf{parent}(#1)}
\newcommand{\heightof}[1]{#1.\mathsf{height}}
\newcommand{\viewof}[1]{#1.\mathsf{view}}
\newcommand{\justif}[1]{#1.\mathsf{justify}}
\newcommand{\digestof}[1]{#1.\mathsf{digest}}
\newcommand{\blockof}[1]{#1.\mathsf{block}}

\newcommand{\comm}[1]{C_{#1}}
\newcommand{\commfun}{\Gamma}
\newcommand{\leaderfun}[1]{\mathsf{Leader}_{#1}}

\DeclareFontFamily{U}{mathx}{\hyphenchar\font45}
\DeclareFontShape{U}{mathx}{m}{n}{<-> mathx10}{}
\DeclareSymbolFont{torchaccents}{U}{mathx}{m}{n}
\DeclareMathAccent{\widecheck}{\mathord}{torchaccents}{"71}

\newcommand{\highqc}[1]{\mathsf{highQC}[#1]}

\newcommand{\NotStarted}{\mathsf{NotStarted}}
\newcommand{\Active}{\mathsf{Active}}
\newcommand{\Completed}{\mathsf{Completed}}

\newcommand{\qcle}{\preceq}

\newcommand{\qcge}{\succeq}
\newcommand{\coloneqq}{\mathrel{:=}}  

\newcommand{\qclink}{\leftarrow}      
\newcommand{\anylink}{\Leftarrow}     

\newcommand{\minlen}{M}               

\ifdefined\spnewtheorem
  \spnewtheorem{assumption}{Assumption}{\bfseries}{\itshape}
  \spnewtheorem*{assumptions}{Assumptions}{\bfseries}{\itshape}
\else
  \newtheorem{assumption}{Assumption}
  
\fi

\newcommand{\runin}[1]{\vspace{2pt plus 0.5pt minus 0.5pt}\noindent\textbf{#1.}\hspace{0.5em}\ignorespaces}

\newif\ifdraftmode
\draftmodefalse

\lncstrue
\preproceedings 
\ifdefined\torchextendedversion\preproceedingsmodefalse\fi
\ifpreproceedingsmode
\fi

\newcommand{\torchpapertitle}{Pass the Torch: Committee Handoff for Fast-HotStuff}
\ifpreproceedingsmode
  \title{\torchpapertitle}
  \hypersetup{pdftitle={\torchpapertitle}}
\else
  \title{\torchpapertitle\space(Extended Version)}
  \hypersetup{pdftitle={\torchpapertitle\space(Extended Version)}}
\fi
\hypersetup{pdfauthor={Andrea Cerone; Ahmed Mujkic; Halil Beglerovic;
Edmundo Lopez Bobeda; Ahmed Sagdati; Tobias Vicenti; Michael Zaikin;
Hans Walter Behrens}}
\titlerunning{Pass the Torch}
\author{Andrea Cerone\orcidID{0000-0003-1349-6693} \and Ahmed Mujkic \and Halil Beglerovic \and
Edmundo Lopez Bobeda \and Ahmed Sagdati \and Tobias Vicenti \and
Michael Zaikin \and Hans Walter Behrens\orcidID{0000-0001-6706-4197}}
\authorrunning{A. Cerone et al.}
\institute{Plasma\\
\email{\{ac,am,halil,el,as,tv,mz,hwb\}@plasma.to}}

\begin{document}

\maketitle

\ifpreproceedingsmode\else
\begingroup
\renewcommand{\thefootnote}{}
\footnotetext{Conference version \textcopyright~IFCA.
This is an extended version of a paper accepted at
\href{https://fc27.ifca.ai/}{Financial Cryptography and Data Security 2027}.}
\endgroup
\fi

\begin{abstract}
Chained BFT consensus protocols certify blocks in a pipeline: a
committee of validators votes once per block, and finality trails the
certified head of the chain. Long-lived deployments periodically hand
the protocol over to a new committee. Existing handoff mechanisms either
finalise the block determining the next committee before the handoff, or
require consecutive committees to share members or jointly certify the
handoff. We present Torch, to
the best of our knowledge the first handoff mechanism for chained BFT
that requires neither. Torch overlays Fast-HotStuff with epoch
boundaries placed by the protocol run itself: a handoff succeeds only
through a certified \emph{transition attempt}, a block descending from
the snapshot that determines the incoming committee. Every
committee's defining data is finalised before that committee certifies a
block of its own. Torch adds $O(\log(\mathit{height}))$ bits of metadata to each block: it is safe
under asynchrony across any number of
epoch boundaries and live under partial synchrony with per-epoch view
synchronisation and fair leader schedules. Votes for each transition
attempt are sent to every incoming validator, so each honest recipient
forms the QC locally. The handoff adds no communication round; its
$O(n^2)$ additional messages
are confined to transition attempts, while ordinary blocks retain the
base protocol's communication pattern.
\shepherdchange{Simulations show that Torch sustains transaction certification
during prolonged finality stalls and reduces transaction-finality latency through
recovery compared with finality-gated handoff.}

\keywords{Byzantine fault tolerance \and state machine replication \and
reconfiguration \and dynamic committees \and HotStuff}
\end{abstract}

\ifpreproceedingsmode
\noindent Full proofs and supplementary schedules appear in the extended
version~\cite{torch-extended}; appendix references below refer to that version.
\fi

\section{Introduction}
\label{sec:introduction}

\shepherdchange{Modern blockchains use Byzantine fault-tolerant (BFT) consensus
to order transactions among mutually distrusting validators, typically tolerating
fewer than one third Byzantine members.} Deployments that prioritise low latency and high
throughput widely adopt \emph{chained} consensus protocols, such as
HotStuff~\cite{hotstuff} or one of its later
descendants~\cite{librabft,fasthotstuff,jolteon,hotstuff2,beegees,monadbft}.
Plasma runs a derivative of Fast-HotStuff (FHS)~\cite{plasmabft}.

The chained family
\emph{pipelines} its rounds: transactions are batched into
\emph{blocks}, each block extending a parent and undergoing a single
round of voting, and the \emph{quorum certificate} (QC) aggregating a
\emph{quorum} of the committee's votes for a block serves as further
evidence for the blocks beneath it.
Certification alone therefore does not make a block irrevocable: a block
is \emph{finalised} once the chain above
it exhibits a pattern of QCs fixed by the protocol; three
QCs at consecutive \emph{views} (the numbered rounds in which
consensus proceeds) in the original HotStuff, two in its later descendants.

Consensus protocols often assume that the committee does not change
throughout the deployment lifetime. Long-lived deployments cannot:
validators join and leave, stake moves, and keys must be retired. Such deployments instead divide their lifetime into \emph{epochs},
each served by a possibly different committee; at the end of an epoch, the protocol
performs a \emph{handoff}: the current committee stops voting, and a new
one, determined by the state of the chain itself, takes over. Handoff mechanisms have received far less attention than the
protocols they serve, yet the handoff is where safety is most fragile:
quorum intersection underpins the safety of a single committee, and
replacing even a single validator can leave quorums from different
committees without an honest validator in common (two quorums of
$2f + 1$ validators over committees of $3f + 1$ sharing $3f$ members may
intersect in only $f$ validators, possibly all Byzantine).
Nothing, then, prevents two committees from finalising
conflicting histories of the chain. 

\shepherdchange{Both longest-chain and BFT protocols can derive committees from
confirmed history: longest-chain protocols use a sufficiently deep
prefix~\cite{snowwhite,ouroborospraos}, while BFT protocols use finalised blocks.
BFT handoffs can alternatively rely on overlap between consecutive committees.}

Protocols in the first family fix the epoch boundary at a predetermined
height or where a reconfiguration command lands; the boundary block ends
the old committee's mandate, and the next committee is read from it. The
handoff is gated on finality: the new committee acts only once the
boundary block is finalised.
Classical state machine replication takes this route: a membership
change is an ordinary command, effective only once
decided~\cite{reconfsm,bftsmart,dyno}.
In chained protocols the gate is expensive: the boundary is finalised
only by certifying blocks above it, where the old committee has, by
definition, no mandate to extend the ledger. The protocol must then fall
back to a non-pipelined mode, or drain through blocks with no
payload, proposed and voted by the old committee for the
sole purpose of finalising the boundary. \shepherdchange{Our simulations show a greater throughput cost for short epochs
when network communication determines progress (\S\ref{sec:evaluation}).}
The pause is potentially unbounded when the boundary falls in an asynchronous period.
The Diem lineage embraces the cost, treating the handoff as a
`stop the world and restart' operation~\cite{librabft}.

The second family couples consecutive committees: in some cases membership changes
gradually, and consecutive
committees share a quorum of honest validators~\cite{dhotstuff}; in 
others, committees are not required to overlap but must cooperate 
by signing proposals during the handoff period~\cite{pala}.
Overlap avoids the finality gate, but rules out replacing many members at
once, a capability needed to rotate a committee wholesale before its
fault threshold is crossed: in 2022, an attacker
obtained the keys of five of the nine Ronin bridge validators, and the
bridge was paused for months while the set was replaced and
expanded~\cite{roninhack}. Cooperation tolerates disjoint committees,
but both must contribute to certifying proposals during the
handoff, which is overlap at the level of quorums rather than of
membership.\looseness=-1

Neither cost is easy to escape, because a handoff without either safeguard
must survive asynchrony. Before the network stabilises, no protocol can
guarantee finalisation~\cite{flp,dls}.
Chained protocols can progress along competing branches during asynchrony
while finalisation stalls: the gap between the chain's head and its last
finalised block grows with the asynchronous period and is potentially
unbounded before the Global
Stabilisation Time ($\mathrm{GST}$).
A fixed epoch boundary inside this gap would be crossed by
every active branch. As the branches may record different
validator sets, a successful handoff on
each branch would leave two disjoint committees operating independently,
eventually finalising conflicting histories. \appendixref{app:fork-run}
gives an explicit message-delay schedule producing such competing branches.
The issue is not only theoretical: \shepherdchange{a BNB Smart Chain bug
reported in March 2026 allows multiple committees to activate at the same
height before finality}, forking the chain~\cite{bscdivergence}.

This paper introduces \emph{Torch}, a handoff protocol that sits on top of
FHS~\cite{fasthotstuff}, a chained protocol that finalises a block
through a \emph{two-chain}: QCs for the block and for a
child extending it at the consecutive view.
Failed views are recovered through \emph{aggregate QCs}
(AggQCs), each of which collects a supermajority of the validators'
greatest known QCs and is used to justify a proposal extending a parent
proposed several views earlier.

\shepherdchange{Torch generalises FHS to multiple epochs, requiring closer
integration with the consensus protocol than a black-box handoff.}
\shepherdchange{Its rules hand an epoch}
over to the next, possibly to a disjoint committee, without
sacrificing safety, and preserving liveness under per-epoch
synchronisation and fair leader schedules (\S\ref{sec:liveness}). \textbf{1.} Epochs have a minimum
length $\minlen$ but no fixed end, and the committee of epoch $e+1$ is extracted from a
\emph{snapshot block} of epoch $e$, $\minlen - 2$ heights after the
epoch has started: competing branches may therefore disagree over the next
committee and over the height at which an epoch started. \textbf{2.} Every
block carries a next-epoch tag, ordinarily equal to its own epoch. A
validator initiates the handoff by setting the tag of its proposal to
the next epoch, and does so only if \textit{(a)} the proposal has height at least
$s_e + \minlen - 1$, where $s_e$ is the start height of epoch $e$ on the proposal's branch, and \textit{(b)} the proposal 
extends its parent at the preceding view. These conditions ensure that certifying the proposal finalises the snapshot
block. \textbf{3.} To recover from failed views
during a handoff, a validator runs one instance of FHS per
active epoch, each with its own state (the new epoch's committee is
resolved per branch until an attempt is certified): if the handoff to the new epoch
fails, view changes in the old epoch lead to a new transition attempt.
\textbf{4.} QCs are ordered by epoch first and view second, and
two-chain finality is truncated at the source epoch's snapshot block.

Torch guarantees
that all certified transition attempts of an epoch extend one
common certified block, which lies at or above the epoch's snapshot
height: the snapshot block is therefore the same on every branch carrying
a certified attempt, and determines one committee.
Torch thus escapes both horns
of the dilemma: every committee's defining data is finalised before that
committee certifies a block of its own, \shepherdchange{without requiring a separate
finalisation phase or payload-free draining.}
To the best of our knowledge, Torch is the first handoff
mechanism for chained BFT that neither gates on finality nor requires
consecutive committees to share members or cooperate during the handoff.
For liveness, every honest voter sends an attempt's vote to every
incoming validator. A timely attempt supported by an honest quorum
therefore lets every honest incoming member form the QC and activate
locally (\S\ref{sec:liveness}). The additional $O(n_e n_{e+1})$
messages, where $n_e$ and $n_{e+1}$ are the outgoing and incoming committee
sizes, are confined to transition attempts; a successful handoff adds
no communication round. Ordinary blocks and NewViews retain the base
protocol's communication pattern.\looseness=-1

\shepherdchange{Under sustained load, our simulations show lower
transaction-finality latency than finality-gated handoff, and higher certified
throughput during prolonged asynchronous periods (\S\ref{sec:evaluation}).}


\section{Background}
\label{sec:model}\label{sec:fhs}

\runin{Validators, committees, epochs}
We consider a potentially unbounded universe of \emph{validators}
$\mathcal{V} = \{V_0, V_1, \cdots \}$. Each validator has a
distinct signing key and corresponding public key.
Validators sign the messages they send, and signatures by distinct
validators, possibly on distinct messages, can be combined into a single
constant-size \emph{aggregate signature}; both primitives are
unforgeable, except with negligible probability, by a computationally
bounded adversary: formally, signatures are existentially unforgeable
under chosen-message attack~\cite{gmr88}, and aggregation satisfies the corresponding
notion in the chosen-key model~\cite{bgls}. 

A \emph{committee} is a
finite set $C \subseteq \mathcal{V}$ of $n = 3f + 1$ validators, of which
at most $f$ are Byzantine, i.e.\ may behave arbitrarily; the remaining
members are \emph{honest} and follow the protocol. A \emph{quorum} of $C$
is a set of $2f + 1$ of its members; any two quorums of the same
committee intersect in at least $f + 1$ validators, of which at least one
is honest. The protocol's lifetime is divided into \emph{epochs}, ranged
over by $e \in \mathbb{N}$; which committee serves which epoch is
a function of the chain (\S\ref{sec:protocol}), and we write
$\comm{e}$ for the committee of epoch $e$, with $n_e = 3f_e + 1$ its
size.

\runin{Adversary and network}
The adversary is computationally bounded, and coordinates the Byzantine
members of every committee. Corruption is static per epoch\shepherdchange{,
with faulty members fixed before the committee-defining snapshot
(\S\ref{sec:protocol}) is finalised.}
\shepherdchange{Torch assumes, rather than guarantees, that each committee
contains at most $f_e$ Byzantine members throughout its participation, including
epoch stretching and handoff.}
\shepherdchange{Torch does not protect an announced incoming committee against
targeted adaptive corruption, which is outside our model.}
\shepherdchange{Protection against historical forgery using retired keys is
assumed at the client layer, through weak subjectivity or checkpointing.}

Validators communicate through authenticated point-to-point links, under
the standard partial synchrony model~\cite{dls}: for each execution there
exist a time $\mathrm{GST}$ and a duration $\delta$, both unknown to the
protocol, such that after $\mathrm{GST}$ messages between honest
validators are delivered within $\delta$; before $\mathrm{GST}$, messages
may be arbitrarily delayed. We assume reliable proposal dissemination:
a valid proposal received by an
honest validator eventually reaches every honest chain follower with
its justification, including committee members before activation.

\iflncs\else\setlength{\intextsep}{2pt}%
\begin{wrapfigure}{r}{0.66\textwidth}\fi
\LinesNumbered
\iflncs\begin{algorithm}[!t]\else\begin{algorithm}[H]\fi
\DontPrintSemicolon
\scriptsize
\SetKwProg{Fn}{function}{:}{}
\SetKwFunction{SafeProposal}{SafeProposal}
\Fn{\SafeProposal{$B$}}{
  \Return $\viewof{B} = \viewof{\justif{B}} + 1
  \ \land\ (\justif{B} \in \AggQCset \Rightarrow
  \viewof{B} > \viewof{\qcof{\justif{B}}})
  \ \land\ \viewof{B} \geq \mathit{curView}\ \land\ \viewof{B}>\mathit{lastVoted}$\;
}
\SetKwFunction{TryFinalise}{TryFinalise}
\Fn{\TryFinalise{$B''$}}{
  $B' \coloneqq \parentof{B''}$;\quad $B \coloneqq \parentof{B'}$\;
  \If{$B \qclink B' \anylink B''$}{
    $\mathit{lastFinalised} \coloneqq
    \max{}_{\heightof{}}(\mathit{lastFinalised}, B)$\;
  }
}
\BlankLine
\tcp{the aggregator, running alongside the state machine}
\lIf{a valid $\mathsf{NewView}(v,qc)$ is received}{forward $\mathsf{Update}(qc)$ immediately}
\If{votes $\{\mathsf{vote}_j(B)\}_{j=1}^{2f+1}$ are received, as
$\mathsf{Leader}(\viewof{B}+1)$}{
  forward $\mathsf{formQC}(\{\mathsf{vote}_j(B)\}_{j=1}^{2f+1})$ to
  the state machine\;
}
\If{NewViews $\{\mathsf{NewView}_j(v, qc_j)\}_{j=1}^{2f+1}$ are
received, as $\mathsf{Leader}(v+1)$}{
  forward
  $\mathsf{formAggQC}(\{\mathsf{NewView}_j(v, qc_j)\}_{j=1}^{2f+1})$
  to the state machine\;
}
\BlankLine
\tcp{the state machine}
\SetKwSwitch{Match}{Case}{Other}{match}{:}{case}{otherwise}{}{}
\If{an event $ev$ is received, with $\qcof{ev}$ verified}{
  $\mathit{highQC}\coloneqq
  \max{}_{\qcle}(\mathit{highQC},\qcof{ev})$;\quad
  $\mathit{curView}\coloneqq
  \max(\mathit{curView},\viewof{\mathit{highQC}}+1)$\;
  \Match{$ev$}{
    \uCase{$j\in\QCset\uplus\AggQCset$ with
    $\viewof{j}+1 \geq \mathit{curView}\ \land\ i=\mathsf{Leader}(\viewof{j}+1)$}{
      $\mathit{curView} \coloneqq \viewof{j}+1$\;
      \If{$i$ has not proposed in $\mathit{curView}$}{
        broadcast $\mathsf{Propose}(B')$ with $\justif{B'}=j$ and
        $\viewof{B'}=\mathit{curView}$\;
      }
    }
    \uCase{$\mathsf{Propose}(B)$ with $\justif{B}$ verified}{
      \TryFinalise{$B$}\;
      \If{$\SafeProposal{B}$}{
        $\mathit{curView} \coloneqq \viewof{B}$;\quad
        $\mathit{lastVoted} \coloneqq \viewof{B}$\;
        send $\mathsf{vote}(B)$ to $\mathsf{Leader}(\viewof{B}+1)$\;
      }
    }
  }
}
\If{the timer of $\mathit{curView}$ expires}{
  send $\mathsf{NewView}(\mathit{curView}, \mathit{highQC})$ to
  $\mathsf{Leader}(\mathit{curView}+1)$;\quad
  $\mathit{curView} \coloneqq \mathit{curView}+1$\;
}
\caption{Pipelined Fast-HotStuff for validator $V_i$}
\label{alg:fhs}
\end{algorithm}
\iflncs\else\end{wrapfigure}\fi

\runin{Blocks and certificates}
A \emph{block} $B \in \mathcal{B}$ carries a payload, the view
$\viewof{B} \in \mathbb{N}$ at which it was proposed, and a
justification $\justif{B}$, defined next, constituting evidence that the
block extends a legitimate parent. We write $\digestof{B}$ for the
digest of block $B$. The \emph{genesis} block is at view $0$ and
is certified by convention.

Validators endorse proposals
by \emph{votes}: $\mathsf{vote}_i(B)$ is $V_i$'s signature on the pair
$(\viewof{B}, \digestof{B})$, preventing the vote's replay in another view.
A quorum of votes for $B$ is
aggregated into a \emph{quorum certificate}
$qc = \langle \digestof{B}, \viewof{B}, \sigma \rangle \in \QCset$,
with $\sigma$ the aggregate of the votes; we write
$\mathsf{formQC}(\{\mathsf{vote}_i(B)\}_i)$ for this construction, let
$\blockof{qc} = B$ and $\viewof{qc} = \viewof{B}$, and we say that
$B$ is \emph{certified}.

A \emph{NewView}
$\mathsf{NewView}_i(v, qc)$ is a signed message carrying a view
$v$ and the sender's greatest observed QC $qc$ under a total order $\qcle$,
defined separately for FHS and Torch. A quorum
of
NewViews for the same view is aggregated into an \emph{aggregate QC} (AggQC)
$\aqc = \langle v, \{qc_i\}_i, \sigma \rangle \in \AggQCset$
(constructor $\mathsf{formAggQC}$), with $\viewof{\aqc}=v$, carrying the QCs
$\{qc_i\}_i$ of the aggregated NewViews.

\runin{Parents, chains, branches}
For a block $B$, its justification
$\justif{B} \in \QCset \uplus \AggQCset$ is either a QC or an AggQC.
Every justification $j$ determines one QC,
$\qcof{j} = j$ if $j \in \QCset$ and
$\qcof{j} = \max_{\qcle} \{qc_i\}_i$ if
$j = \langle v, \{qc_i\}_i, \sigma \rangle \in \AggQCset$. The
\emph{parent} of a block is the block its justification determines,
$\parentof{B} = \blockof{\qcof{\justif{B}}}$. The \emph{height} of a
block is defined inductively from the genesis block:
$\heightof{\mathsf{genesis}} = 0$ and
$\heightof{B} = \heightof{\parentof{B}} + 1$. We write $B \qclink B'$
when $\parentof{B'} = B$ and $\viewof{B'} = \viewof{B} + 1$, and
$B \anylink B'$ when $\parentof{B'} = B$, with no constraint on views. A
\emph{chain} $\rho$ is a sequence of blocks $B_0, B_1, \ldots$ with
$\parentof{B_{k+1}} = B_k$ for every $k$; every block $B$ determines
the chain $\rho_B$ of its ancestors, from the genesis block to $B$. A block is \emph{valid} when it
passes the checks the protocol prescribes (Algorithm~\ref{alg:fhs} and
\S\ref{sec:protocol}); since every valid block carries a QC for
its parent, all ancestors of a valid block are certified. An
\emph{execution} is an interleaving of protocol steps and message
deliveries; since every block determines one parent, the valid blocks of
an execution form a tree, and a \emph{branch} is a maximal chain in this
tree. Two blocks are \emph{chain-comparable} if one is an ancestor of the
other, and \emph{conflicting} otherwise.

\runin{Pipelined Fast-HotStuff}
Torch is an overlay over pipelined FHS~\cite{fasthotstuff}. We
present the base protocol as run by a single fixed committee $C$. It is
parameterised by three functions, whose definitions differ between the
base protocol and Torch: the predicate
$\mathsf{SafeProposal}$, deciding whether to vote for a proposal; the
finalisation function $\mathsf{TryFinalise}$; and the function
$\mathsf{Leader}$, determining the leader of a view. For standalone
FHS, $\mathsf{Leader}$ can be instantiated with
any function selecting two consecutive honest leaders infinitely often.

We present FHS as an aggregator coupled to a state machine
(Algorithm~\ref{alg:fhs}).
The state machine receives \emph{events}, ranged over by $ev$.
An event can be either $\mathsf{Propose}(B)$ from the network or a QC,
an AggQC, or $\mathsf{Update}(qc)$ from the aggregator.
For each event $ev$, we define $\qcof{ev}$ as follows: it is $qc$
when $ev=qc\in\QCset$ or $ev=\mathsf{Update}(qc)$; the greatest
constituent QC under $\qcle$ when $ev$ is an AggQC; and
$\qcof{\justif{B}}$ when $ev=\mathsf{Propose}(B)$.

The \emph{aggregator} forms QCs from vote quorums and AggQCs from
NewView quorums for one view. An AggQC retains the reported QCs and
selects the greatest under $\qcle$, which in FHS orders QCs by view.
Each valid NewView triggers $\mathsf{Update}(qc)$ immediately, regardless
of its view, and is retained for aggregation. The AggQC is a proposer-side
\emph{proof} that the proposal extends the block certified by the quorum's
greatest reported QC.

The state machine proposes using QCs and AggQCs from the aggregator.
In view $v$, the leader proposes a block $B$ justified by a QC or AggQC
$j$ with $\viewof{j}=v-1$, extending the block certified by $\qcof{j}$.
When the justification is a QC, the parent is from the preceding view;
when it is an AggQC, the parent may be from an earlier view.
The leader broadcasts $\mathsf{Propose}(B)$.
Recipients verify the carried QC and update $\mathit{highQC}$ and their
current view, as for every event, then check the proposal and send votes to
the leader of view $v+1$.
$\mathsf{SafeProposal}$ rejects proposals below the validator's current
view and requires the proposal's view to immediately follow its justification's,
$\viewof{B} = \viewof{\justif{B}} + 1$. For an AggQC, the proposal must
also be above its greatest QC's view; recipients verify that its NewViews
are for the preceding view, even for a Byzantine proposer.
The strict $\mathit{lastVoted}$ check ensures at most one vote per view.
Voting retains $\viewof{B}$ as the current view. On timeout, validators
send a NewView for the expired view to the next view's leader.

Votes serve also as view-synchronisation messages. In the happy path
each view adds one certified block: with honest leaders the chain grows
at network speed (\emph{optimistic responsiveness}). Recovery requires
enough honest validators to stay in the same view long enough to exchange
messages. Ensuring this overlap is the task of \emph{view synchronisation};
the mechanism, such as exponential backoff or dedicated
protocols~\cite{bftlive,cogsworth,lumiere}, is orthogonal to the protocol.

FHS finalises a proposal within two voting rounds in the best case. A block
$B$ is \emph{directly finalised} by a witness
$B \qclink B' \anylink B''$, QCs for $B$ and for $B'$ at
consecutive views, the first carried by $\justif{B'}$, the second by
any valid $B''$, itself not necessarily certified (the original paper's commit rule~\cite{fasthotstuff}), and \emph{finalised} if directly so or as
the ancestor of a directly finalised block.

Under a fair schedule, after $\mathrm{GST}$ a fixed committee running
FHS eventually finalises new blocks, and finalised
blocks are chain-comparable under
asynchrony~\cite{fasthotstuff}. Torch uses these per-epoch safety and
liveness guarantees.

\section{The Torch protocol}
\label{sec:protocol}\label{sec:epochs}

Torch is a set of overlay rules on FHS; within an epoch, the
base protocol runs unchanged, with the exception of the functions on
which the protocol is parameterised and of the total order $\qcle$ on
QCs. At a high level, the overlay manages epochs independently: each epoch
is in one of the states $\NotStarted$, $\Active$ or $\Completed$, and
each $\Active$ epoch maintains its own instance of the FHS
state machine. Initially only epoch $0$ is $\Active$, while all other epochs are $\NotStarted$.
The state machine run at each epoch uses definitions of $\mathsf{SafeProposal}$,
$\mathsf{TryFinalise}$, and a total order over QCs that are tailored to the Torch protocol
and explained later in this section.

The overlay is responsible for routing incoming events
to the state machine of the corresponding epoch, according to a logic
that is explained below and illustrated in Algorithm~\ref{alg:overlay}.
Throughout this section, unless stated otherwise, we fix an epoch $e$
and call $\comm{e}$ the \emph{old} committee and $\comm{e+1}$ the
\emph{new} committee; nothing is assumed about the two, which may
overlap, be disjoint, or coincide.

\iflncs\begin{figure}[t]\else\setlength{\intextsep}{2pt}%
\begin{wrapfigure}{r}{0.66\textwidth}\fi
\LinesNumbered
\begin{algorithm}[H]
\DontPrintSemicolon
\scriptsize
$I[0] \coloneqq$ an $\Active$ instance of
Algorithm~\ref{alg:instance} holding the genesis QC\;
\BlankLine
\If{an event $ev$ arrives, with $e \coloneqq \targetEpoch{ev}$ and
$qc \coloneqq \qcof{ev}$}{
  \If(\tcp*[f]{activation}){$I[e] = \NotStarted$}{
    $I[e] \coloneqq \Active \{ \mathit{highQC} \coloneqq qc,\ \mathit{curView} \coloneqq \viewof{qc} + 1,\ \mathit{lastVoted} \coloneqq \bot,\ \mathit{lastFinalised} \coloneqq \bot \}$\;
  }
  \If(\tcp*[f]{stop condition}){$\sourceEpoch{qc} = e$ and
  $\estart{\blockof{qc}} + 1 \leq \heightof{\blockof{qc}}$}{
    $I[e-1] \coloneqq \Completed$\;
  }
  \If{$I[e]\ne\Completed$}{
    \uIf{$ev\in\QCset\uplus\AggQCset \land
    \sourceEpoch{qc}<\sourceEpoch{\highqc{e}}$}{
      discard $ev$\;
    }
    \Else{
      deliver $ev$ to $I[e]$\;
    }
  }
}
\If(\tcp*[f]{membership filter}){$I[e]$ emits output and
$V_i \notin \comm{e}$}{
  drop it\;
}
\If{$I[e]$ emits $\mathsf{vote}(B)$}{
  \uIf{$\tgt{B}=\src{B}$}{
    send it to $\leaderfun{\src{B}}(\viewof{B}+1)$\;
  }
  \Else{
    send it to every member of $\comm{\tgt{B}}$
    \tcp*[f]{boundary fanout}\;
  }
}
\caption{The Torch overlay at a validator $V_i$}
\label{alg:overlay}
\end{algorithm}
\LinesNumbered
\begin{algorithm}[H]
\DontPrintSemicolon
\scriptsize
\SetKwProg{Fn}{function}{:}{}
\SetKwFunction{SafeProposal}{SafeProposal}
\SetKwFunction{TryFinalise}{TryFinalise}
\Fn{\SafeProposal{$B$}}{
  \Return $\mathsf{SafeProposal}(B)$ of Algorithm~\ref{alg:fhs}
  $\land$ the tags of $B$ satisfy
  rules~\eqref{eq:chain}--\eqref{eq:target}
  from Definition~\ref{def:tags}
  $\land$ $\src{B} = e$
  $\land$ $\sourceEpoch{\qcof{\justif{B}}} \geq \sourceEpoch{\highqc{e}}$
  \tcp*[f]{epoch locking}\;
}
\Fn{\TryFinalise{$B''$}}{
  $B' \coloneqq \parentof{B''}$;\quad $B \coloneqq \parentof{B'}$\;
  \If{$B \qclink B' \anylink B''$}{
    $B_s \coloneqq$ the ancestor of $B$ at height
    $\min(\heightof{B}, \estart{B} + \minlen - 2)$\;
    $\mathit{lastFinalised} \coloneqq
    \max{}_{\heightof{}}(\mathit{lastFinalised}, B_s)$
    \tcp*[f]{truncation}\;
  }
}
\caption{Instance $I[e]$: Torch's instantiation of
Algorithm~\ref{alg:fhs}}
\label{alg:instance}
\end{algorithm}
\iflncs\end{figure}\else\end{wrapfigure}\fi



\runin{Epoch tags}
In Torch, epochs have a predefined \emph{minimum epoch length},
denoted $\minlen$; we require $\minlen \ge 3$. Every block $B$
carries a \emph{target epoch} $\tgt{B} \in \mathbb{N}$ and its epoch's start height
$\estart{B} \in \mathbb{N}$,
defined inductively.
\begin{definition}[Epoch tags]
\label{def:tags}
The genesis block $B_0$ has $\tgt{B_0} = 0$ and $\estart{B_0} = 0$.
For any other blocks $B, P$ with $\parentof{B} = P$:
\begin{enumerate}
\item \label{eq:chain} the \emph{source epoch} of $B$ is
$\src{B} = \tgt{P}$;
\item \label{eq:start} $\estart{B} = \heightof{B}$ if
$\src{B} \neq \src{P}$, and $\estart{B} = \estart{P}$ otherwise;
\item \label{eq:target} $\tgt{B} = \src{B} + 1$ if
$\estart{B} + \minlen - 1 \leq \heightof{B}$ and $P \qclink B$, and
$\tgt{B} = \src{B}$ otherwise.
\end{enumerate}
\end{definition}
The source epoch names the epoch a block belongs to, and with it the
committee that proposes and votes for that block; the target epoch, the epoch of
any block extending it. If $\src{B} \neq \tgt{B}$, we say that $B$ is
a \emph{transition attempt}, otherwise it is a \emph{churn} block; a churn
block past the minimum length postpones the boundary by one height (the
epoch \emph{stretches}).
As we will see, the committee of the next epoch is
determined at a \emph{snapshot block}, at height
$\estart{B} + \minlen - 2$ of the current chain, and the restrictions
on the height and view of a transition attempt ensure that, should it be certified, 
the snapshot block determining the next committee
is eventually finalised at every honest node, of the old committee and
of the new (\S\ref{sec:safety}, \S\ref{sec:liveness}). 
The tags are
validated: an honest validator votes only for a block whose tags satisfy
rules~\eqref{eq:chain}--\eqref{eq:target}, so the tags are backed by
certified ancestry to the genesis block.
%

\runin{Epoch-aware QCs and events}
For a QC $qc$ we write
$\sourceEpoch{qc} = \src{\blockof{qc}}$ and
$\targetEpoch{qc} = \tgt{\blockof{qc}}$. 
The notion of target epoch extends to every event, as it is what
Torch's overlay uses to route events to epochs: the target epoch of an
event is that of the QC it carries,
$\targetEpoch{ev} = \targetEpoch{\qcof{ev}}$. For an AggQC the choice of constituent is immaterial: as we will see,
the aggregator only aggregates NewViews whose QCs share a
target epoch. Crucially, a proposal $\mathsf{Propose}(B)$ has target
epoch $\targetEpoch{\justif{B}}$, which is the source epoch of $B$: the
epoch whose committee votes on it.
Finally, we say that a QC is \emph{eligible} for epoch $e$
when its target epoch is $e$. For each valid NewView carrying $qc$,
the aggregator forwards $\mathsf{Update}(qc)$ to the overlay before
aggregation, regardless of view.

\Needspace{4\baselineskip}
\runin{Committee derivation}
\begin{definition}
\label{def:gamma}
A \emph{committee-derivation function} $\commfun$ is a partial
function mapping a chain $\rho$ and an epoch $e$ to a committee
$\commfun(\rho, e)$ and a \emph{leader schedule} $\leaderfun{e}$,
mapping each view to a member of the committee. For epoch $0$, it is
defined on every chain, with committee and schedule fixed by the
genesis block; for $e \geq 1$, it is defined exactly when $\rho$
contains the snapshot block of epoch $e - 1$; and whenever
$\commfun(\rho, e)$ is defined and $\rho'$ extends $\rho$,
$\commfun(\rho', e)$ is defined and equal to $\commfun(\rho, e)$.
\end{definition}

%
On a branch $\rho$, Torch derives the committee
$\comm{e+1} = \commfun(\rho, e+1)$ from the prefix ending at epoch $e$'s
snapshot block (Definition~\ref{def:gamma}). For a transition attempt $B$
from epoch $e$, this snapshot is an ancestor of $B$, so
$\commfun(\rho_B, e+1)$ is defined.
The choice is not arbitrary: all
certified attempts from epoch $e$ extend the snapshot, so every branch
that extends into epoch $e+1$ agrees on the value of $\comm{e+1}$
(Proposition~\ref{prop:ladder}\eqref{it:agreement}); the snapshot is
moreover finalised before epoch $e+1$ certifies anything
(Proposition~\extendedref{prop:snapshot-finality}, \appendixref{app:safety}).
Had the snapshot block been fixed at a greater height, both guarantees
would fail, and competing branches may hand disjoint committees to the
same epoch. This is illustrated in \appendixref{app:ablation-a}.

\shepherdchange{Outgoing leaders may influence $\commfun$'s inputs by delaying or
censoring stake or membership transactions. Torch establishes committee
agreement; ensuring the selected committee satisfies the Byzantine bound remains
the responsibility of the application's selection mechanism.}

\runin{The aggregator}
In Torch the aggregator of \S\ref{sec:fhs} is modified: only votes
and NewViews from the same committee are aggregated together. A vote
for a block $B$ is counted only if its signer belongs to
$\comm{\src{B}}$, read from the snapshot block of epoch $\src{B}-1$ on
$B$'s branch; a NewView is validated likewise, against the committee
named by the target epoch of the QC it carries. Only NewViews
whose QCs share a target epoch are aggregated, so the target
epoch of an AggQC is well defined; and since all
QCs with target epoch $e$ reference blocks that determine the
same $\comm{e}$, any $2f_{e}+1$ of them can be
aggregated together.\looseness=-1

\runin{Event routing and epoch lifecycle}
The overlay routes every event $ev$ it receives to the instance of
epoch $e = \targetEpoch{ev}$. If that epoch is $\Completed$, the event is
ignored. If it is $\NotStarted$, a new instance of the FHS
state machine is created for the epoch and set $\Active$, with
$\highqc{e} \coloneqq \qcof{ev}$,
$\mathit{curView} \coloneqq \viewof{\qcof{ev}} + 1$ and
$\mathit{lastFinalised} \coloneqq \bot$; the instance runs
with the committee $\comm{e}$ and leader schedule $\leaderfun{e}$
derived on the event's branch, arms its
own timer, and on expiry sends its own NewView messages. 
Before delivery, QC and AggQC events with
$\sourceEpoch{\qcof{ev}}<\sourceEpoch{\highqc{e}}$ are discarded:
as shown below, the leader would reject such a proposal.

When the overlay receives an event whose eligible QC
$qc = \qcof{ev}$ certifies a block of epoch $e+1$ at or past the
epoch's second height, formally $\sourceEpoch{qc} = e+1$ and
$\estart{\blockof{qc}} + 1 \leq \heightof{\blockof{qc}}$, it
terminates the state machine for epoch $e$ and transitions the state of
that epoch to $\Completed$ (the \emph{stop condition}). The event
proves that the new
committee will no longer support any block extending a transition
attempt proposed and voted by the old committee. 

During a handoff, a
validator runs instances for the outgoing and incoming epochs. Delayed
delivery of retirement evidence may leave earlier instances active until
their stop certificates are processed.
Every validator runs the
instances, member or not: we assume that the members of a candidate
committee follow the chain, and can therefore run their epoch's
instance from the moment the epoch may start, a \emph{readiness} the
liveness argument of \S\ref{sec:liveness} relies on.

\runin{Output filtering and vote delivery}
The overlay forwards votes, proposals, and NewViews generated by the
epoch-$e$ instance only if the sending validator belongs to
$\comm{e}$ (Algorithm~\ref{alg:overlay}).
A validator belonging to both the old and the new committee runs both
instances, and during a handoff may thus vote twice per view: once for
a block with source epoch $e$, and once for a block with source epoch
$e+1$. This does not compromise safety, since certification is
unique per view \emph{and} epoch
(Proposition~\ref{prop:qc-uniqueness}).

Churn-block votes and NewViews are sent to the next view's leader
in the same epoch.
For a transition attempt $B$ from epoch $e$ to $e+1$, every voter
sends its vote to every member of the branch-derived committee
$\comm{e+1}$. Each incoming member collects and buffers votes, even
before its epoch instance is $\Active$. On receiving $2f_e+1$ distinct
valid votes for $B$, it forms the QC and passes it to its local overlay.
Each incoming member can thus activate its epoch instance and update
its $\mathit{highQC}$ with the transition attempt's QC; only the next
view's designated leader proposes a block extending $B$.
This \emph{cross-epoch} QC has different source and target epochs.
A timely attempt supported by an honest quorum thus activates every
honest incoming member unless its instance is already $\Completed$;
activation requires neither a proposal nor a NewView.
Each attempt, including a retry, uses at most $n_e n_{e+1}$ vote
transmissions in total, an increase of $n_e(n_{e+1}-1)$ over sending
each vote only to the next leader.\looseness=-1

Each epoch instance stores only QCs eligible for that epoch. A QC
certifying a transition attempt from $e$ to $e+1$ therefore updates
$\highqc{e+1}$, never $\highqc{e}$. Until it completes, the old instance
can continue recovering through its own NewViews and AggQCs, potentially
producing another transition attempt. Once activated, the incoming
instance recovers independently: its NewViews can carry the transition
QC, allowing a later leader of the new committee to propose even if the first proposal of
epoch $e+1$ fails.


\runin{Protocol instantiation}
The instance of the FHS protocol for epoch $e$ runs Algorithm~\ref{alg:fhs} with three
changes, gathered in Algorithm~\ref{alg:instance}. 

First, QCs
are ordered lexicographically by source epoch, then view:
$qc \qcle qc'$ iff $\sourceEpoch{qc} < \sourceEpoch{qc'}$, or
$\sourceEpoch{qc} = \sourceEpoch{qc'}$ and
$\viewof{qc} \leq \viewof{qc'}$; this instantiates $\qcle$
wherever FHS selects a greatest QC. 
The intuition is that QCs produced by a committee for an older
epoch are staler than those produced by a committee for a newer epoch, independently
of the views they carry. The distinction matters within a single
aggregate: an AggQC with target epoch $e+1$ can contain
QCs with source epochs $e$ and $e+1$, the former certifying a
transition attempt from epoch $e$. Under the plain view order,
ever-newer cross-epoch QCs drag the new epoch back to a fresh
first block and starve it (\appendixref{app:ablation-f}). Per epoch $e$, a validator stores the
$\qcle$-greatest QC observed among those eligible for $e$,
written $\highqc{e}$ and kept monotone.\looseness=-1


Second, $\mathsf{SafeProposal}$ applies \emph{epoch locking}: a
validator votes for $B$ only if
$\sourceEpoch{\qcof{\justif{B}}} \geq
\sourceEpoch{\highqc{\src{B}}}$.
Once a validator of epoch $e+1$ observes an own-source QC, it refuses
all first-block candidates extending attempts from epoch $e$, whatever
their views. This prevents conflicting handoffs from both finalising
(\appendixref{app:ablation-b}). Older-view QCs of the same
source epoch remain acceptable; storage and AggQC selection retain the
full epoch-and-view order. An own-source justification therefore adds no
voting restriction to FHS, and NewViews carry these QCs forward for
recovery.

Third, $\mathsf{TryFinalise}$ \emph{truncates} each witness
$B \qclink B' \anylink B''$ at the snapshot: it directly finalises
the ancestor $B_s$ of $B$ at height
$\min(\heightof{B},\estart{B}+\minlen-2)$; finalised blocks are these
targets and their ancestors. No same-source check is needed: the tag
rules and truncation ensure that mixed-source two-chains add no
finality (Proposition~\ref{prop:mixed-source-finality}). Truncation protects the old epoch's
tail while the handoff is unresolved. During asynchrony, $\comm{e}$
cannot know whether $\comm{e+1}$ has finalised on another branch;
without truncation, their witnesses can finalise conflicting blocks
(\appendixref{app:ablation-d}).
A valid child of a transition attempt carries the attempt's QC, while
the attempt carries its parent's QC. Together these form the
\emph{boundary witness}, which Torch's truncation rule uses to finalise
the snapshot (Proposition~\extendedref{prop:snapshot-finality}, \appendixref{app:safety}). Blocks above the snapshot
are finalised by inheritance once the new epoch produces its first
intra-epoch witness. Fairness ensures eventual progress without
bounding the number of failed views.

\begin{figure}[!t]
  \centering
  \setlength{\tabcolsep}{0pt}%
  \begin{tabular}{|c|c|}
  \hline
  \begin{minipage}[c]{0.225\textwidth}\centering
    \begin{tikzpicture}[scale=0.80, every node/.style={transform shape}, font=\small,
  note/.append style={font=\scriptsize\itshape}]
\path(0,0.85) node (predots) {$\vdots$};
\path(0,0) node (b10) [block] {$B_{10}$};
\path(0,-0.9) node (b11) [block] {$B_{11}$};
\path(0,-1.8) node (b12) [block] {$B_{12}$};
\path(0,-2.7) node (b13) [block] {$B_{13}$};
\path(0,-3.6) node (b14) [blocknew] {$B_{14}$};
\path(0,-4.5) node (b15) [blocknew] {$B_{15}$};
\path(0,-5.4) node (b16) [blocknew] {$B_{16}$};
\path(0,-6.2) node (postdots) {$\vdots$};
%
\path(b10.east) + (0.42, 0) node[vlabel] {$v_{20}$};
\path(b11.east) + (0.42, 0) node[vlabel] {$v_{21}$};
\path(b12.east) + (0.42, 0) node[vlabel] {$v_{22}$};
\path(b13.east) + (0.42, 0) node[vlabel] {$v_{23}$};
\path(b14.east) + (0.42, 0) node[vlabel] {$v_{24}$};
\path(b15.east) + (0.42, 0) node[vlabel] {$v_{25}$};
\path(b16.east) + (0.42, 0) node[vlabel] {$v_{26}$};
%
\path[arr]
  (b10.north) edge (predots.south)
  (b11.north) edge (b10.south)
  (b12.north) edge (b11.south)
  (b13.north) edge (b12.south)
  (b14.north) edge (b13.south)
  (b15.north) edge (b14.south)
  (b16.north) edge (b15.south)
  (postdots.north) edge (b16.south);
\path(-1.28, -2.7) node[note, text width=1.3cm, align=center] (attlab)
  {transition attempt};
\path[arr, thin] (attlab.east) edge (b13.west);
\path(-1.28, -5.4) node[note, text width=1.3cm, align=center] (stoplab)
  {stop condition fires};
\path[arr, thin] (stoplab.east) edge (b16.west);
\end{tikzpicture}\\[0.3ex]
    {\footnotesize (a) the good case}
  \end{minipage} &
  \begin{minipage}[c]{0.755\textwidth}\centering
    \rule{0pt}{2.5ex}%
    \begin{tikzpicture}[scale=0.80, every node/.style={transform shape}, font=\small,
  note/.append style={font=\scriptsize\itshape}]
\path(0,0) node (predots) {$\cdots$};
\path(predots.center) + (1.0, 0) node (b10) [block] {$B_{10}$};
\path(b10.center) + (1.0, 0)  node (b11) [block] {$B_{11}$};
\path(b10.center) + (1.65, -1.1) node (b11p) [block] {$B_{11}'$};
\path(b11.center) + (1.25, 0) node (b12) [block] {$B_{12}$};
\path(b11p.center) + (1.25, 0) node (b12p) [block] {$B_{12}'$};
\path(b12.center) + (1.6, 0) node (b13) [block] {$B_{13}$};
\path(b12p.center) + (1.6, 0) node (b13p) [block] {$B_{13}'$};
\path(b13.center) + (1.25, 0) node (b14) [block] {$B_{14}$};
\path(b14.center) + (1.0, 0) node (b15) [block] {$B_{15}$};
\path(b15.center) + (1.0, -1.1) node (b16l) [blocknew] {$B_{16}'$};
\path(b15.center) + (1.5, 0) node (b16) [blocknew] {$B_{16}$};
%
\path(b10.south)  + (0, -0.25) node[vlabel] (v14) {$v_{20}$};
\path(b11.south)  + (0.18, -0.25) node[vlabel] (v15) {$v_{21}$};
\path(b11p.south) + (0, -0.25) node[vlabel] {$v_{23}$};
\path(b12.south)  + (0, -0.25) node[vlabel] (v19) {$v_{25}$};
\path(b12p.south) + (0, -0.25) node[vlabel] {$v_{27}$};
\path(b13.south)  + (0, -0.25) node[vlabel] {$v_{29}$};
\path(b13p.south) + (0, -0.25) node[vlabel] {$v_{31}$};
\path(b14.south)  + (0, -0.25) node[vlabel] {$v_{33}$};
\path(b15.south)  + (0, -0.25) node[vlabel] {$v_{34}$};
\path(b16l.south) + (0, -0.25) node[vlabel] {$v_{35}$};
\path(b16.south)  + (0, -0.25) node[vlabel] {$v_{37}$};
%
\path(b16.center) + (1.0, 0) node (postdots) {$\cdots$};
\path[arr]
  (b10.west)  edge (predots.east)
  (b11.west)  edge (b10.east)
  (b15.west)  edge (b14.east)
  (postdots.west) edge (b16.east)
  (b16l.north west) edge (b15.south east);
\path[dasharr]
  (b11p.north west) edge (b10.south east)
  (b12.west)  edge (b11.east)
  (b12p.west) edge (b11p.east)
  (b13.west)  edge (b12.east)
  (b13p.west) edge (b12p.east)
  (b14.west)  edge (b13.east)
  (b16.west)  edge (b15.east);
%
\draw[densely dashed, thin]
  ($(b10.center) + (3.4, 0.9)$) -- ($(b10.center) + (3.4, -1.75)$);
\path(b10.center) + (3.4, 1.25) node[note, align=center]
  {attempts allowed\\from height $13$};
\path(b12.north) + (-0.75, 0.5) node[note] (snaplab) {snapshot block};
\path[arr, thin] (snaplab.south) edge (b12.north);
\path(b15.north) + (-0.3, 0.6) node[note, align=center] (attlab)
  {transition\\attempt};
\path[arr, thin] (attlab.south) edge (b15.north);
\path(b16.north) + (0, 0.65) node[note, text width=1.4cm, align=center] (newlab)
  {first block of epoch $3$};
\path[arr, thin] (newlab.south) edge (b16.north);
\path[arr, thin] (newlab.south west) edge[bend right=20] (b16l.north);
\end{tikzpicture}\\[0.3ex]
    {\footnotesize (b) the new-committee recovery, on a forked chain}\\[-0.6ex]
    \rule{\linewidth}{0.4pt}\\[1.2ex]
    \begin{tikzpicture}[scale=0.80, every node/.style={transform shape}, font=\small,
  note/.append style={font=\scriptsize\itshape}]
\path(0,0) node (predots) {$\cdots$};
\path(predots.center) + (1.0, 0) node (b10) [block] {$B_{10}$};
\path(b10.center) + (1.0, 0) node (b11) [block] {$B_{11}$};
\path(b11.center) + (1.0, 0) node (b12) [block] {$B_{12}$};
\path(b12.center) + (1.0, 0) node (b13) [block] {$B_{13}$};
\path(b13.center) + (1.0, 0) node (b14l) [blocknew, uncertified] {$B_{14}'$};
\path(b14l.center) + (1.1, 0) node (b13s) [block] {$B_{13}'$};
\path(b13s.center) + (1.0, 0) node (b14s) [block] {$B_{14}$};
\path(b14s.center) + (1.0, 0) node (b15s) [blocknew] {$B_{15}$};
\path(b15s.center) + (1.0, 0) node (b16s) [blocknew] {$B_{16}$};
\path(b16s.center) + (0.95, 0) node (postdots) {$\cdots$};
\path(b10.south) + (0, -0.25) node[vlabel] {$v_{20}$};
\path(b11.south) + (0, -0.25) node[vlabel] {$v_{21}$};
\path(b12.south) + (0, -0.25) node[vlabel] {$v_{22}$};
\path(b13.south) + (0, -0.25) node[vlabel] {$v_{23}$};
\path(b14l.south) + (0, -0.25) node[vlabel] {$v_{24}$};
\path(b13s.south) + (0, -0.25) node[vlabel] {$v_{25}$};
\path(b14s.south) + (0, -0.25) node[vlabel] {$v_{26}$};
\path(b15s.south) + (0, -0.25) node[vlabel] {$v_{27}$};
\path(b16s.south) + (0, -0.25) node[vlabel] {$v_{28}$};
\path[arr]
  (b10.west) edge (predots.east)
  (b11.west) edge (b10.east)
  (b12.west) edge (b11.east)
  (b13.west) edge (b12.east)
  (b14l.west) edge (b13.east)
  (b14s.west) edge (b13s.east)
  (b15s.west) edge (b14s.east)
  (b16s.west) edge (b15s.east)
  (postdots.west) edge (b16s.east);
\path[dasharr]
  (b13s.north west) edge[bend right=35] (b12.north);
\path(b13.south) + (-1.15, -0.95) node[note] (att1lab) {first attempt};
\path[arr, thin] (att1lab.north) edge (b13.south);
\path(b14l.south) + (0, -0.95) node[note, text width=1.9cm, align=center] (lostlab)
  {proposal delayed};
\path(b14s.south) + (0.55, -0.95) node[note] (att2lab) {second attempt};
\path[arr, thin] (att2lab.north) edge (b14s.south);
\end{tikzpicture}\\[0.3ex]
    {\footnotesize (c) the old-committee retry}\\[0.2ex]
  \end{minipage} \\
  \hline
  \end{tabular}
  \caption{Three runs of Torch with an epoch $2$ starting at height
  $10$ and $\minlen = 4$; the snapshot block sits at height $12$.
  Blocks are boxes labelled $B_i, B_i', \ldots$, with $i$ the height
  and, beneath, the view at which the block was proposed and voted;
  arrows point to the parent, solid at the consecutive view, dashed
  otherwise. Solid borders mark certified blocks; the dotted border
  marks the delayed, uncertified proposal $B_{14}'$ in (c).
  A QC is identified by its block's view; unextended
  certified blocks lie on abandoned branches.}
  \label{fig:examples}
\end{figure}
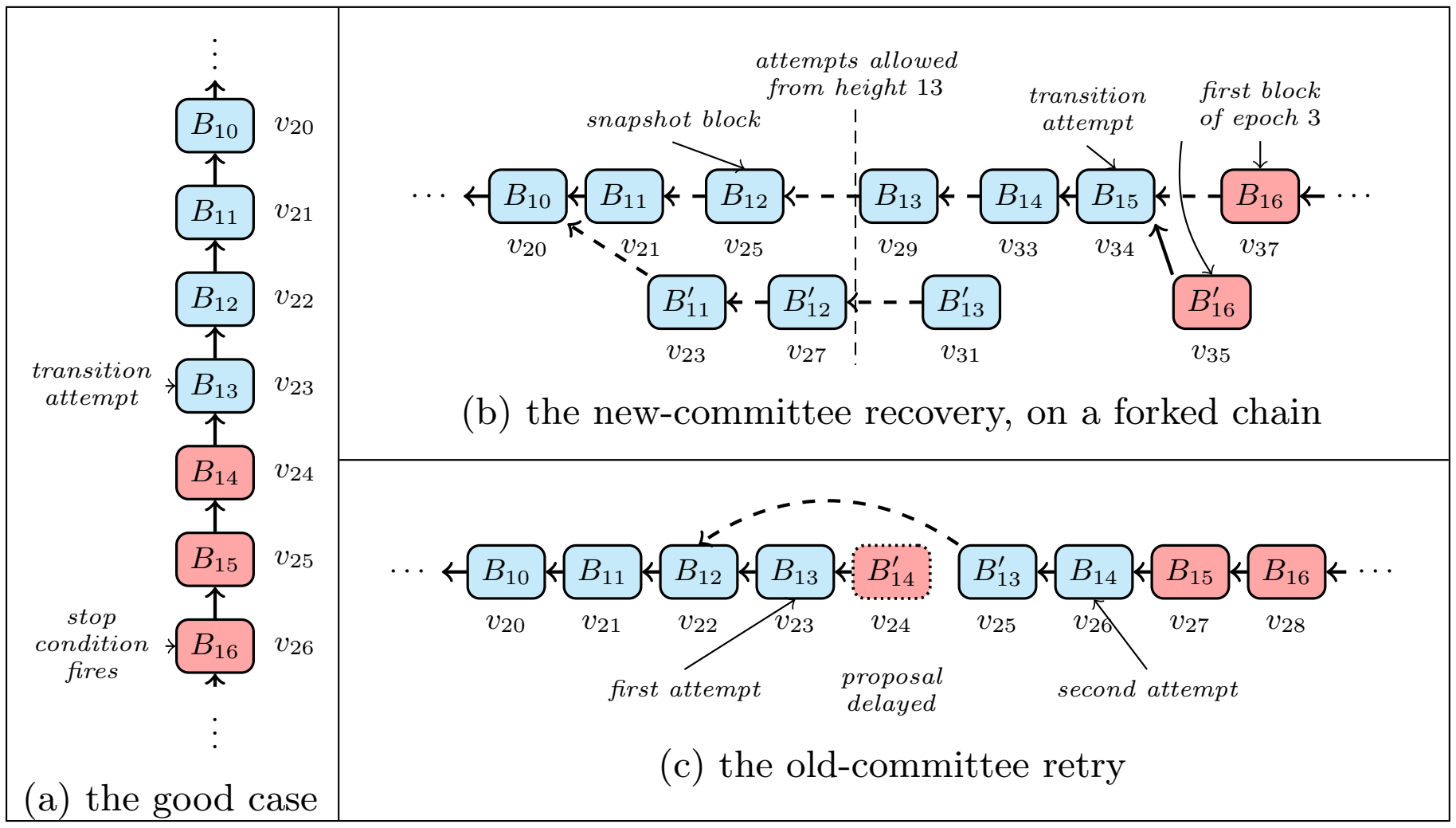

\runin{Examples}
\shepherdchange{Figure~\ref{fig:examples} illustrates the fast path and recovery
through either committee. In (a), the transition attempt is certified and the
incoming committee continues the chain without draining. In (b), certification
of an attempt resolves competing branches; the incoming committee subsequently
recovers through its own AggQC when a collector's next proposal is delayed.
In (c), delayed handoff messages cause the outgoing committee to retry through
its own AggQC. Both attempts derive the same incoming committee from the
snapshot. Details of all three paths appear in
\appendixref{app:fork-run}.}

\iflncs\else
\runin{Lifting the rules}\label{sec:ablations}
\begingroup
\raggedbottom
\setlength{\intextsep}{6pt}
We examine why Torch's rules are needed to preserve its safety and
liveness guarantees. For each counterexample, we change one rule of
the protocol and construct an execution in which the amended protocol
violates safety or liveness. All other rules remain unchanged.
Two schedules serve a different purpose: Appendix~\ref{app:ablation-c} illustrates why
mixed-source witnesses add no finality under Torch's existing rules,
and Appendix~\ref{app:ablation-e} shows the loss of the stop condition's blocking-quorum
guarantee, without establishing a safety or liveness violation.
Notation and parameters are those of \S\ref{sec:protocol}.

Appendices~\ref{app:ablation-a}--\ref{app:ablation-e} concern finality
and the stop condition; Appendices~\ref{app:ablation-f}--\ref{app:ablation-g}
concern liveness. Each subsection presents the rule change, diagram and execution schedule.

\newenvironment{ablationschedule}[2]{%
  \begin{table}[H]
  \caption{#1}\label{#2}
  \centering\small
  \setlength{\tabcolsep}{3pt}
  \renewcommand{\arraystretch}{1.14}
  \begin{tabular}{@{}lccp{0.34\linewidth}p{0.34\linewidth}@{}}
  \hline
  \textbf{View} & \shortstack{\textbf{Leader}\\\textbf{(old)}} & \shortstack{\textbf{Leader}\\\textbf{(new)}} & \textbf{Messages received} & \textbf{Proposal / vote delivery} \\
  \hline
}{%
  \hline
  \end{tabular}
  \end{table}
}

\subsection{Snapshot one height up: conflicting committees}
\label{app:ablation-a}
Suppose that the snapshot determining $\comm{e+1}$ were chosen
one height higher: at $\estart{B}+\minlen-1$ instead of
$\estart{B}+\minlen-2$, for a block $B$ of source epoch $e$ on
the branch. Change only this committee-derivation rule; retain the
original finality truncation height. In this schedule,
$\estart{B}=10$ and $\minlen=4$, so committee derivation moves
from height $12$ to $13$, while truncation remains at height $12$.
Epoch $2$ starts with $B_{10}$ at $v_{20}$, followed by certified
$B_{11},B_{12}$ at $v_{21},v_{22}$. Its committee is
$\comm{2}=\{O_0,O_1,O_2,O_3\}$; each committee has four members,
$f_e=1$ and quorum size three. Old leaders at $v_{23},\ldots,v_{26}$
are $O_0,O_1,O_2,O_3$, repeating. Let the conflicting blocks
$B_{13}$ and $B_{13}'$ determine $\comm{3}=\{N_0,N_1,N_2,N_3\}$ and
$\comm{3}'=\{O_0,O_1,O_2,O_3\}$, respectively. All eight validators are
honest in this schedule. The lower branch retains the old membership for
epoch $3$, so the two incoming committees are disjoint without requiring
extra validators. Upper-branch leaders at $v_{24},v_{25},v_{26}$ are
$N_0,N_1,N_2$; lower-branch leaders at $v_{26},v_{27},v_{28}$ are $O_3,O_0,O_1$.

All displayed events occur before $\mathrm{GST}$; delayed honest
messages, including reliable proposal deliveries, arrive after the
finite schedule. Each successful proposal reaches at least three
honest voters unless its recipients are specified. Each recovery
uses three freshly signed NewViews for the preceding view, including
the proposer's own. Voting in a view does not prevent sending a
NewView for that view, so old-committee recovery can follow an
attempt at the next view.

In Table~\ref{tab:ablation-a}, write $Q(B)$ for a QC certifying $B$.
A proposal ``on $Q$'' has $\qcof{\justif{B}}=Q$; after a view gap,
its justification is an AggQC whose greatest QC is $Q$. Rows give
proposal views, with separate rows for concurrent committee actions.
The leader columns identify the epoch-$2$ and epoch-$3$ roles;
a blank entry means that row describes no action by that role,
not that the committee is inactive. Thus members of $\comm{3}'$
appear in the new-leader column when acting in epoch $3$.
Votes go to the next leader, except that attempt votes go to every
incoming member. Subsequent tables use the same notation.

\begin{figure}[H]
  \centering
  \renewcommand{\thefigure}{B.1}
  \renewcommand{\theHfigure}{appendix-b-1}
  \begin{tikzpicture}[font=\small, note/.append style={font=\scriptsize\itshape}]
\node (predots) at (0,0) {$\cdots$};
\node (b12) [block] at (1.00,0.00) {$B_{12}$};
\node (b13) [block] at (2.40,0.00) {$B_{13}$};
\node (b14) [blocknew] at (3.80,0.00) {$B_{14}$};
\node (b15) [blocknew] at (5.20,0.00) {$B_{15}$};
\node (b16) [blocknew] at (6.60,0.00) {$B_{16}$};
\node (b13s) [block] at (3.80,-1.40) {$B_{13}'$};
\node (b14s) [block] at (5.20,-1.40) {$B_{14}'$};
\node (b15s) [blocknew] at (6.60,-1.40) {$B_{15}'$};
\node (b16s) [blocknew] at (8.00,-1.40) {$B_{16}'$};
\node (b17s) [blocknew] at (9.40,-1.40) {$B_{17}'$};
\path(b12.south) + (0,-0.25) node[vlabel] {$v_{22}$};
\path(b13.south) + (0,-0.25) node[vlabel] {$v_{23}$};
\path(b14.south) + (0,-0.25) node[vlabel] {$v_{24}$};
\path(b15.south) + (0,-0.25) node[vlabel] {$v_{25}$};
\path(b16.south) + (0,-0.25) node[vlabel] {$v_{26}$};
\path(b13s.south) + (0,-0.25) node[vlabel] {$v_{24}$};
\path(b14s.south) + (0,-0.25) node[vlabel] {$v_{25}$};
\path(b15s.south) + (0,-0.25) node[vlabel] {$v_{26}$};
\path(b16s.south) + (0,-0.25) node[vlabel] {$v_{27}$};
\path(b17s.south) + (0,-0.25) node[vlabel] {$v_{28}$};
\path[arr] (b12.west) edge (predots.east);
\path[arr] (b13.west) edge (b12.east);
\path[arr] (b14.west) edge (b13.east);
\path[arr] (b15.west) edge (b14.east);
\path[arr] (b16.west) edge (b15.east);
\path[arr] (b14s.west) edge (b13s.east);
\path[arr] (b15s.west) edge (b14s.east);
\path[arr] (b16s.west) edge (b15s.east);
\path[arr] (b17s.west) edge (b16s.east);
\path[dasharr] (b13s.north west) edge (b12.south east);
\node[note] (n1) at (4.2,0.85) {committee $\comm{3}$};
\path[arr,thin] (n1.south) edge (b14.north);
\node[note] (n2) at (7.0,-2.55) {committee $\comm{3}'\neq\comm{3}$};
\path[arr,thin] (n2.north) edge (b15s.south east);
\end{tikzpicture}
  \caption{Moving the snapshot one height higher permits conflicting incoming committees.
  All displayed blocks are certified.}
  \label{fig:ablation-a}
\end{figure}
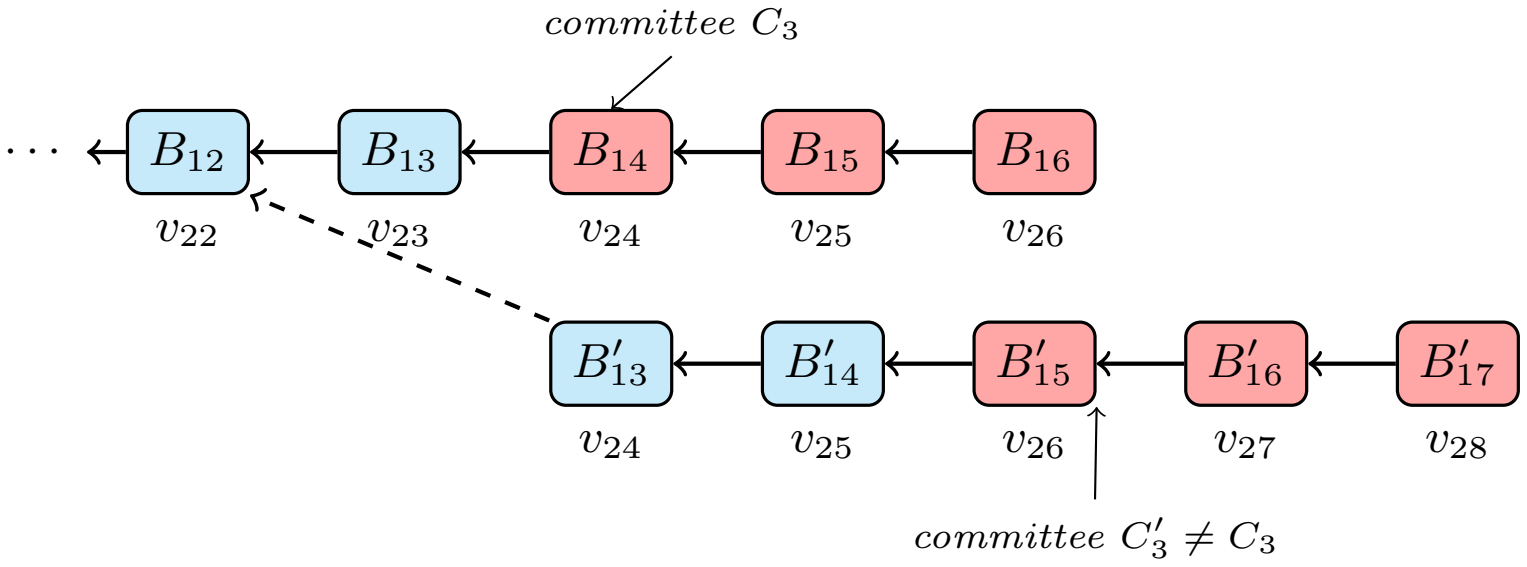
\addtocounter{figure}{-1}

\begin{ablationschedule}{Schedule for Figure~\ref{fig:ablation-a}:
two independently finalising committees.}{tab:ablation-a}
$v_{23}$ & $O_0$ &  & Votes for $B_{12}$ form $Q(B_{12})$. & Attempt $B_{13}$ on $Q(B_{12})$; old votes to all of $\comm{3}$. \\[3pt]
$v_{24}$ & $O_1$ &  & Three NewViews for $v_{23}$, including its own, carry $Q(B_{12})$. & Churn $B_{13}'$ on $Q(B_{12})$; old votes to $O_2$. \\[3pt]
$v_{24}$ &  & $N_0$ & Old votes form $Q(B_{13})$. & $B_{14}$ on $Q(B_{13})$; $\comm{3}$ votes to $N_1$. \\[3pt]
$v_{25}$ & $O_2$ &  & Votes form $Q(B_{13}')$. & Attempt $B_{14}'$ on $Q(B_{13}')$; old votes to all of $\comm{3}'$. \\[3pt]
$v_{25}$ &  & $N_1$ & Votes form $Q(B_{14})$. & $B_{15}$ on $Q(B_{14})$; $\comm{3}$ votes to $N_2$. \\[3pt]
$v_{26}$ &  & $O_3$ & Votes form $Q(B_{14}')$. & $B_{15}'$ on $Q(B_{14}')$; $\comm{3}'$ votes to $O_0$. \\[3pt]
$v_{26}$ &  & $N_2$ & Votes form $Q(B_{15})$. & $B_{16}$ on $Q(B_{15})$ finalises $B_{14}$; a quorum votes. \\[3pt]
$v_{27}$ &  & $O_0$ & Votes form $Q(B_{15}')$. & $B_{16}'$ on $Q(B_{15}')$; $\comm{3}'$ votes to $O_1$. \\[3pt]
$v_{28}$ &  & $O_1$ & Votes form $Q(B_{16}')$. & $B_{17}'$ on $Q(B_{16}')$ finalises $B_{15}'$; a quorum votes. \\
\end{ablationschedule}

Delay the upper-branch certificates for $B_{14},B_{15},B_{16}$ from
the old validators until after $v_{28}$. Their NewViews still carry
$Q(B_{12})$, and their old instances have not stopped when voting for
$B_{14}'$ at $v_{25}$. They activate epoch $3$ from $Q(B_{14}')$ and
learn only the lower branch's own-source QCs for $B_{15}',B_{16}',B_{17}'$. Both incoming committees respect epoch
locking and the full QC order: no honest validator votes on both
branches in epoch $3$. Nevertheless $B_{14}$ and $B_{15}'$ conflict,
and each is its branch's first block of epoch $3$, so truncation leaves
both finality targets unchanged. Reading the committee one height
lower makes attempts $B_{13}$ and $B_{14}'$ select the same committee, as guaranteed by
Remark~\ref{rem:gamma-tight}.

The initial prefix is reachable: epoch $0$ can end at height $3$
and epoch $1$ begin at height $4$, with snapshot at height $6$.
Gap proposals at heights and views $(7,8)$ and $(8,18)$ are churn
blocks; the consecutive attempt $(9,19)$ makes $(10,20)$ the first
block of epoch $2$. AggQCs formed from fresh NewViews justify the
gaps, with earlier proposals delayed before $\mathrm{GST}$.

\subsection{Without epoch locking: conflicting finality in one committee}
\label{app:ablation-b}
Remove only the epoch-locking guard from $\mathsf{SafeProposal}$:
a vote for $B$ no longer requires
$\sourceEpoch{\qcof{\justif{B}}}\geq
\sourceEpoch{\highqc{\src{B}}}$.
Retain the full source-epoch-and-view QC order, all other voting
checks, and committee derivation from the snapshot $B_{12}$.
Use the epoch-$2$ prefix, old leader rotation, committee sizes,
pre-$\mathrm{GST}$ delivery convention and recovery construction
of Appendix~\ref{app:ablation-a}. Here the incoming committee is the
disjoint set $\comm{3}=\{N_0,N_1,N_2,N_3\}$, with only $N_3$
Byzantine. A check, as in $\widecheck{N_3}$, marks a Byzantine
validator; unmarked validators are honest.

Incoming leaders follow round robin, starting with $N_1$ at $v_{24}$:
$N_1,N_2,\widecheck{N_3},N_0$, then repeating.
Call the last block of a two-chain witness its \emph{carrier}:
it carries the QC that completes the witness.
At $v_{26}$, Byzantine leader $\widecheck{N_3}$ proposes both
$B_{15}'$, extending the retry attempt $B_{14}'$, and the upper-branch
carrier $B_{16}$. Honest members first vote for $B_{15}'$, then process
$B_{16}$ without voting for it. Thus $B_{16}$ remains uncertified.

\begin{figure}[H]
  \centering
  \renewcommand{\thefigure}{B.2}
  \renewcommand{\theHfigure}{appendix-b-2}
  \begin{tikzpicture}[font=\small, note/.append style={font=\scriptsize\itshape}]
\node (predots) at (0,0) {$\cdots$};
\node (b12) [block] at (1.00,0.00) {$B_{12}$};
\node (b13) [block] at (2.40,0.00) {$B_{13}$};
\node (b14) [blocknew] at (3.80,0.00) {$B_{14}$};
\node (b15) [blocknew] at (5.20,0.00) {$B_{15}$};
\node (b16) [blocknew, uncertified] at (6.60,0.00) {$B_{16}$};
\node (b13s) [block] at (3.80,-1.40) {$B_{13}'$};
\node (b14s) [block] at (5.20,-1.40) {$B_{14}'$};
\node (b15s) [blocknew] at (6.60,-1.40) {$B_{15}'$};
\node (b16s) [blocknew] at (8.00,-1.40) {$B_{16}'$};
\node (b17s) [blocknew] at (9.40,-1.40) {$B_{17}'$};
\path(b12.south) + (0,-0.25) node[vlabel] {$v_{22}$};
\path(b13.south) + (0,-0.25) node[vlabel] {$v_{23}$};
\path(b14.south) + (0,-0.25) node[vlabel] {$v_{24}$};
\path(b15.south) + (0,-0.25) node[vlabel] {$v_{25}$};
\path(b16.south) + (0,-0.25) node[vlabel] {$v_{26}$};
\path(b13s.south) + (0,-0.25) node[vlabel] {$v_{24}$};
\path(b14s.south) + (0,-0.25) node[vlabel] {$v_{25}$};
\path(b15s.south) + (0,-0.25) node[vlabel] {$v_{26}$};
\path(b16s.south) + (0,-0.25) node[vlabel] {$v_{27}$};
\path(b17s.south) + (0,-0.25) node[vlabel] {$v_{28}$};
\path[arr] (b12.west) edge (predots.east);
\path[arr] (b13.west) edge (b12.east);
\path[arr] (b14.west) edge (b13.east);
\path[arr] (b15.west) edge (b14.east);
\path[arr] (b16.west) edge (b15.east);
\path[arr] (b14s.west) edge (b13s.east);
\path[arr] (b15s.west) edge (b14s.east);
\path[arr] (b16s.west) edge (b15s.east);
\path[arr] (b17s.west) edge (b16s.east);
\path[dasharr] (b13s.north west) edge (b12.south east);
\node[note] (n1) at (4.2,0.85) {finalised};
\path[arr,thin] (n1.south) edge (b14.north);
\node[note] (n2) at (7.0,-2.55) {finalised};
\path[arr,thin] (n2.north) edge (b15s.south east);
\end{tikzpicture}
  \caption{Removing epoch locking permits conflicting finality within one incoming committee.
  The dotted border of $B_{16}$ denotes an uncertified proposal; solid borders denote certified blocks.}
  \label{fig:ablation-b}
\end{figure}
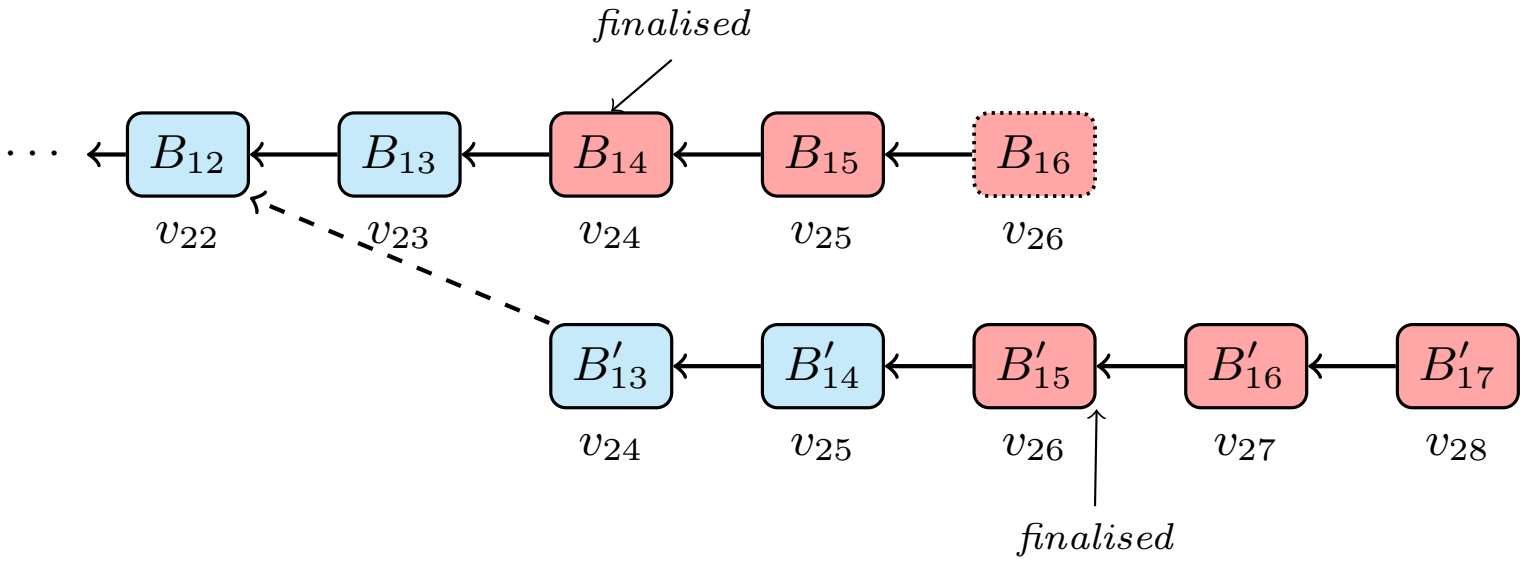
\addtocounter{figure}{-1}

\begin{ablationschedule}{Schedule for Figure~\ref{fig:ablation-b}:
the same incoming committee votes on both branches.}{tab:ablation-b}
$v_{23}$ & $O_0$ &  & $Q(B_{12})$. & Attempt $B_{13}$ on $Q(B_{12})$; old votes to all incoming members. \\[3pt]
$v_{24}$ & $O_1$ &  & NewViews for $v_{23}$ carry $Q(B_{12})$. & Churn $B_{13}'$ on $Q(B_{12})$; old votes to $O_2$. \\[3pt]
$v_{24}$ &  & $N_1$ & Old votes form $Q(B_{13})$. & $B_{14}$ on $Q(B_{13})$; honest incoming votes to $N_2$. \\[3pt]
$v_{25}$ & $O_2$ &  & Votes form $Q(B_{13}')$. & Attempt $B_{14}'$ on $Q(B_{13}')$; old votes to all incoming members. \\[3pt]
$v_{25}$ &  & $N_2$ & Votes form $Q(B_{14})$. & $B_{15}$ on $Q(B_{14})$; honest incoming votes to $\widecheck{N_3}$. \\[3pt]
$v_{26}$ &  & $\widecheck{N_3}$ & Old votes form $Q(B_{14}')$. & First $B_{15}'$ on $Q(B_{14}')$; $N_0,N_1,N_2$ vote to $N_0$. \\[3pt]
$v_{26}$ &  & $\widecheck{N_3}$ & Incoming votes form $Q(B_{15})$. & Then $B_{16}$ on $Q(B_{15})$ finalises $B_{14}$; no honest second vote. \\[3pt]
$v_{27}$ &  & $N_0$ & Votes form $Q(B_{15}')$. & $B_{16}'$ on $Q(B_{15}')$; honest incoming votes to $N_1$. \\[3pt]
$v_{28}$ &  & $N_1$ & Votes form $Q(B_{16}')$. & $B_{17}'$ on $Q(B_{16}')$ finalises $B_{15}'$; votes certify $B_{17}'$. \\
\end{ablationschedule}

Keep the upper branch's own-source QCs for $B_{14},B_{15}$ from the
old committee until it has sent its $v_{25}$ votes for $B_{14}'$.
Deliver the incoming proposal $B_{15}'$ only after
all three honest incoming members have voted for $B_{15}$ and
learned $Q(B_{14})$. The old recovery is legal, and every honest
incoming validator votes at most once per view.
The witnesses $B_{14}\qclink B_{15}\anylink B_{16}$ and
$B_{15}'\qclink B_{16}'\anylink B_{17}'$ finalise conflicting first
blocks of epoch $3$; truncation changes neither target. The first
witness requires no QC for its carrier $B_{16}$. With epoch locking,
the honest holders of $Q(B_{14})$ refuse the retry's $B_{15}'$.

\subsection{Mixed-source witnesses: no additional finality}
\label{app:ablation-c}
No rule is changed in this schedule. It illustrates
Proposition~\ref{prop:mixed-source-finality}: with Torch's tag rules
and truncation intact, allowing two-chain witnesses whose QCs have
different source epochs adds no finality beyond same-source witnesses.
Use the prefix, committees, old leader rotation and delivery and
recovery conventions of Appendix~\ref{app:ablation-b}, with incoming leaders $N_1,\widecheck{N_3},N_2,\widecheck{N_3}$ at $v_{24},\ldots,v_{27}$.
The blocks carrying the witnesses, $B_{15}'$ and $B_{16}''$, remain uncertified.
Delivering carrier $B_{15}'$ only to $N_0$ lets the incoming retry
block $B_{15}''$ obtain a quorum without violating epoch locking.

\begin{figure}[H]
  \centering
  \renewcommand{\thefigure}{B.3}
  \renewcommand{\theHfigure}{appendix-b-3}
  \begin{tikzpicture}[font=\small, note/.append style={font=\scriptsize\itshape}]
\node (predots) at (0,0) {$\cdots$};
\node (b12) [block] at (1.00,0.00) {$B_{12}$};
\node (b13) [block] at (2.40,0.00) {$B_{13}$};
\node (b14l) [blocknew] at (3.80,0.00) {$B_{14}'$};
\node (b15l) [blocknew, uncertified] at (5.20,0.00) {$B_{15}'$};
\node (b13s) [block] at (3.80,-1.40) {$B_{13}''$};
\node (b14s) [block] at (5.20,-1.40) {$B_{14}''$};
\node (b15s) [blocknew] at (6.60,-1.40) {$B_{15}''$};
\node (b16s) [blocknew, uncertified] at (8.00,-1.40) {$B_{16}''$};
\path(b12.south) + (0,-0.25) node[vlabel] {$v_{22}$};
\path(b13.south) + (0,-0.25) node[vlabel] {$v_{23}$};
\path(b14l.south) + (0,-0.25) node[vlabel] {$v_{24}$};
\path(b15l.south) + (0,-0.25) node[vlabel] {$v_{25}$};
\path(b13s.south) + (0,-0.25) node[vlabel] {$v_{24}$};
\path(b14s.south) + (0,-0.25) node[vlabel] {$v_{25}$};
\path(b15s.south) + (0,-0.25) node[vlabel] {$v_{26}$};
\path(b16s.south) + (0,-0.25) node[vlabel] {$v_{27}$};
\path[arr] (b12.west) edge (predots.east);
\path[arr] (b13.west) edge (b12.east);
\path[arr] (b14l.west) edge (b13.east);
\path[arr] (b15l.west) edge (b14l.east);
\path[arr] (b14s.west) edge (b13s.east);
\path[arr] (b15s.west) edge (b14s.east);
\path[arr] (b16s.west) edge (b15s.east);
\path[dasharr] (b13s.north west) edge (b12.south east);
\node[note] (n1) at (2.0,0.85) {both witnesses finalise $B_{12}$};
\path[arr,thin] (n1.south west) edge (b12.north);
\end{tikzpicture}
  \caption{Mixed-source witnesses retain the same truncated finality target under Torch.
  Dotted borders mark the uncertified proposals $B_{15}'$ and $B_{16}''$; all other displayed blocks are certified.}
  \label{fig:ablation-c}
\end{figure}
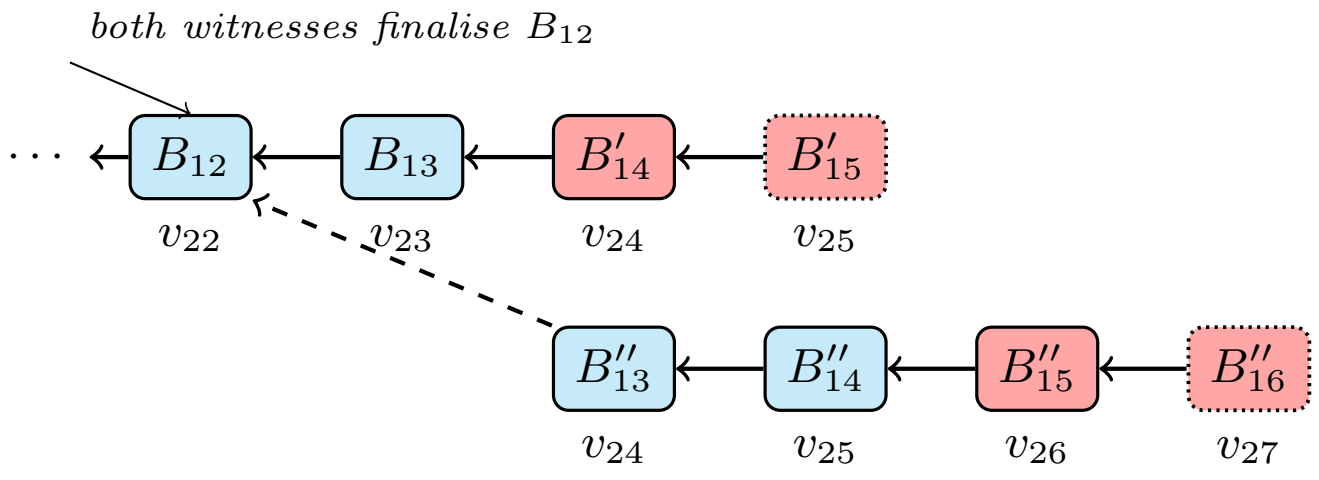
\addtocounter{figure}{-1}

\begin{ablationschedule}{Schedule for Figure~\ref{fig:ablation-c}:
both branches retain the same truncated finality target.}{tab:ablation-c}
$v_{23}$ & $O_0$ &  & $Q(B_{12})$. & Attempt $B_{13}$ on $Q(B_{12})$; old votes to all incoming members. \\[3pt]
$v_{24}$ & $O_1$ &  & NewViews for $v_{23}$ carry $Q(B_{12})$. & Churn $B_{13}''$ on $Q(B_{12})$; old votes to $O_2$. \\[3pt]
$v_{24}$ &  & $N_1$ & Old votes form $Q(B_{13})$. & $B_{14}'$ on $Q(B_{13})$; $N_0,N_1,N_2$ vote to $\widecheck{N_3}$. \\[3pt]
$v_{25}$ &  & $\widecheck{N_3}$ & Votes form $Q(B_{14}')$. & $B_{15}'$ on $Q(B_{14}')$ only to $N_0$, which learns the QC and votes once. \\[3pt]
$v_{25}$ & $O_2$ &  & Votes form $Q(B_{13}'')$. & Attempt $B_{14}''$ on $Q(B_{13}'')$; old votes to all incoming members. \\[3pt]
$v_{26}$ &  & $N_2$ & Old votes form $Q(B_{14}'')$. & $B_{15}''$ on $Q(B_{14}'')$; $N_1,N_2,\widecheck{N_3}$ vote to $\widecheck{N_3}$; $N_0$ refuses. \\[3pt]
$v_{27}$ &  & $\widecheck{N_3}$ & Votes form $Q(B_{15}'')$. & $B_{16}''$ on $Q(B_{15}'')$ only to $N_1$; other deliveries delayed, no voting quorum. \\
\end{ablationschedule}

Delay $N_0$'s NewViews and any other disclosure of $Q(B_{14}')$ until
the incoming retry block $B_{15}''$ is certified. Its quorum excludes
$N_0$, so no honest vote violates the lock. The single vote for carrier
$B_{15}'$ is also insufficient to certify $B_{15}'$.

The mixed-source witnesses
$B_{13}\qclink B_{14}'\anylink B_{15}'$ and
$B_{14}''\qclink B_{15}''\anylink B_{16}''$ both truncate to $B_{12}$.
Their respective same-source predecessors,
$B_{12}\qclink B_{13}\anylink B_{14}'$ and
$B_{13}''\qclink B_{14}''\anylink B_{15}''$, already have that target.
Neither height-$13$ sibling, $B_{13}$ or $B_{13}''$, becomes directly finalised.

\subsection{Without truncation: conflicting finality without a new vote}
\label{app:ablation-d}
Change only $\mathsf{TryFinalise}$: for a valid witness
$B\qclink B'\anylink B''$, directly finalise $B$ instead of its
ancestor at height $\min(\heightof{B},\estart{B}+\minlen-2)$.
Use the prefix, committees, leaders, and delivery and recovery
conventions of Appendix~\ref{app:ablation-b}, but retain epoch locking
and every other Torch rule. At $v_{26}$, the Byzantine
leader sends both the upper carrier $B_{16}$ and the retry carrier
$X$. The proposal $X$ needs no votes: \textsf{TryFinalise} runs before
the local voting check.

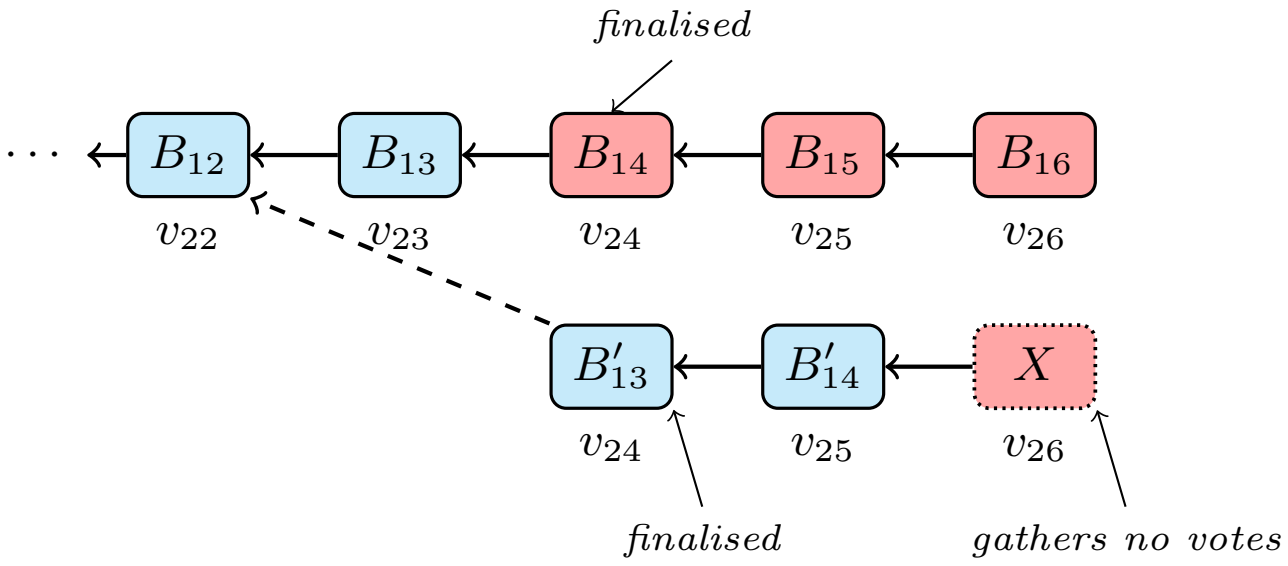
\begin{figure}[H]
  \centering
  \renewcommand{\thefigure}{B.4}
  \renewcommand{\theHfigure}{appendix-b-4}
  \begin{tikzpicture}[font=\small, note/.append style={font=\scriptsize\itshape}]
\node (predots) at (0,0) {$\cdots$};
\node (b12) [block] at (1.00,0.00) {$B_{12}$};
\node (b13) [block] at (2.40,0.00) {$B_{13}$};
\node (b14) [blocknew] at (3.80,0.00) {$B_{14}$};
\node (b15) [blocknew] at (5.20,0.00) {$B_{15}$};
\node (b16) [blocknew] at (6.60,0.00) {$B_{16}$};
\node (b13s) [block] at (3.80,-1.40) {$B_{13}'$};
\node (b14s) [block] at (5.20,-1.40) {$B_{14}'$};
\node (xblk) [blocknew, uncertified] at (6.60,-1.40) {$X$};
\path(b12.south) + (0,-0.25) node[vlabel] {$v_{22}$};
\path(b13.south) + (0,-0.25) node[vlabel] {$v_{23}$};
\path(b14.south) + (0,-0.25) node[vlabel] {$v_{24}$};
\path(b15.south) + (0,-0.25) node[vlabel] {$v_{25}$};
\path(b16.south) + (0,-0.25) node[vlabel] {$v_{26}$};
\path(b13s.south) + (0,-0.25) node[vlabel] {$v_{24}$};
\path(b14s.south) + (0,-0.25) node[vlabel] {$v_{25}$};
\path(xblk.south) + (0,-0.25) node[vlabel] {$v_{26}$};
\path[arr] (b12.west) edge (predots.east);
\path[arr] (b13.west) edge (b12.east);
\path[arr] (b14.west) edge (b13.east);
\path[arr] (b15.west) edge (b14.east);
\path[arr] (b16.west) edge (b15.east);
\path[arr] (b14s.west) edge (b13s.east);
\path[arr] (xblk.west) edge (b14s.east);
\path[dasharr] (b13s.north west) edge (b12.south east);
\node[note] (n1) at (4.2,0.85) {finalised};
\path[arr,thin] (n1.south) edge (b14.north);
\node[note] (n2) at (4.4,-2.55) {finalised};
\path[arr,thin] (n2.north) edge (b13s.south east);
\node[note] (n3) at (7.2,-2.55) {gathers no votes};
\path[arr,thin] (n3.north) edge (xblk.south east);
\end{tikzpicture}
  \caption{Removing truncation permits conflicting finality without a new incoming vote.
  The dotted box $X$ is an uncertified proposal; solid borders denote certified blocks.}
  \label{fig:ablation-d}
\end{figure}
\addtocounter{figure}{-1}

\begin{ablationschedule}{Schedule for Figure~\ref{fig:ablation-d}:
carrier $X$ exposes a conflicting witness.}{tab:ablation-d}
$v_{23}$ & $O_0$ &  & $Q(B_{12})$. & Attempt $B_{13}$ on $Q(B_{12})$; old votes to all incoming members. \\[3pt]
$v_{24}$ & $O_1$ &  & NewViews for $v_{23}$ carry $Q(B_{12})$. & Churn $B_{13}'$ on $Q(B_{12})$; old votes to $O_2$. \\[3pt]
$v_{24}$ &  & $N_1$ & Old votes form $Q(B_{13})$. & $B_{14}$ on $Q(B_{13})$; honest incoming votes to $N_2$. \\[3pt]
$v_{25}$ & $O_2$ &  & Votes form $Q(B_{13}')$. & Attempt $B_{14}'$ on $Q(B_{13}')$; old votes to all incoming members. \\[3pt]
$v_{25}$ &  & $N_2$ & Votes form $Q(B_{14})$. & $B_{15}$ on $Q(B_{14})$; honest incoming votes to $\widecheck{N_3}$. \\[3pt]
$v_{26}$ &  & $\widecheck{N_3}$ & Incoming votes form $Q(B_{15})$. & $B_{16}$ on $Q(B_{15})$ to honest incoming members; votes to $N_0$ certify it. \\[3pt]
$v_{26}$ &  & $\widecheck{N_3}$ & Old votes form $Q(B_{14}')$. & $X$ on $Q(B_{14}')$ to $O_0$ before $B_{16}$; no incoming votes. \\
\end{ablationschedule}

Upon receiving $B_{16}$, $N_0$ finalises $B_{14}$ and its ancestor
$B_{13}$. Receiving $X$ first instead lets the old-only observer
$O_0$ finalise $B_{13}'$. The Byzantine proposer need not vote for $X$.
Delay the upper branch's own-source QCs for $B_{14},B_{15},B_{16}$
from the old committee until its $v_{25}$ votes for $B_{14}'$ are sent. The witness
$B_{13}'\qclink B_{14}'\anylink X$ uses only old-committee QCs.
Epoch locking blocks incoming votes for $X$ but does not invalidate
$X$ or its witness. Use distinct honest observers: $N_0$ has
finalised height $14$, whereas $O_0$ has not and can advance its
finality record to the conflicting height-$13$ block $B_{13}'$. This respects
the monotone-height update in \textsf{TryFinalise}. The committees
are disjoint, so $O_0$ emits no new-epoch vote. With truncation,
the witness $B_{13}'\qclink B_{14}'\anylink X$ finalises only $B_{12}$,
and the conflict disappears.

\subsection{First-block stop: no blocking-quorum guarantee}
\label{app:ablation-e}
Weaken only the stop condition for epoch $e$: permit completion
on receipt of a QC certifying the first block of epoch $e+1$, rather
than requiring a QC for its second or a later block. Equivalently,
for the certified block $C$ of source epoch $e+1$, replace the height
test $\heightof{C}\geq\estart{C}+1$ by
$\heightof{C}\geq\estart{C}$.
Use the prefix, committees, and delivery conventions of
Appendix~\ref{app:ablation-b}. Let $N_0$ lead $v_{24}$ and
$\widecheck{N_3}$ lead $v_{25}$. Unlike the schedule of Appendix~\ref{app:ablation-b}, this
schedule does not establish a safety or liveness failure. It shows
precisely which guarantee is lost at the moment the old committee
completes: two honest incoming members need not yet hold an
own-source QC.

\begin{figure}[H]
  \centering
  \renewcommand{\thefigure}{B.5}
  \renewcommand{\theHfigure}{appendix-b-5}
  \begin{tikzpicture}[font=\small, note/.append style={font=\scriptsize\itshape}]
\node (predots) at (0,0) {$\cdots$};
\node (b12) [block] at (1,0) {$B_{12}$};
\node (b13) [block] at (2.4,0) {$B_{13}$};
\node (b14) [blocknew] at (3.8,0) {$B_{14}$};
\path(b12.south) + (0,-0.25) node[vlabel] {$v_{22}$};
\path(b13.south) + (0,-0.25) node[vlabel] {$v_{23}$};
\path(b14.south) + (0,-0.25) node[vlabel] {$v_{24}$};
\path[arr] (b12.west) edge (predots.east)
 (b13.west) edge (b12.east) (b14.west) edge (b13.east);
\node[note,text width=4cm,align=center] (qc) at (7.3,0)
 {$Q(B_{14})$ reaches every member of $\comm{2}$,\\but only $\widecheck{N_3}$ in $\comm{3}$};
\path[arr,thin] (qc.west) edge (b14.east);
\node[note,text width=7.5cm,align=center] at (4.7,-1.2)
 {epoch $2$ completes; no honest incoming member yet holds an own-source QC};
\end{tikzpicture}
  \caption{Stopping on a first-block QC does not ensure an honest blocking quorum.}
  \label{fig:ablation-e}
\end{figure}
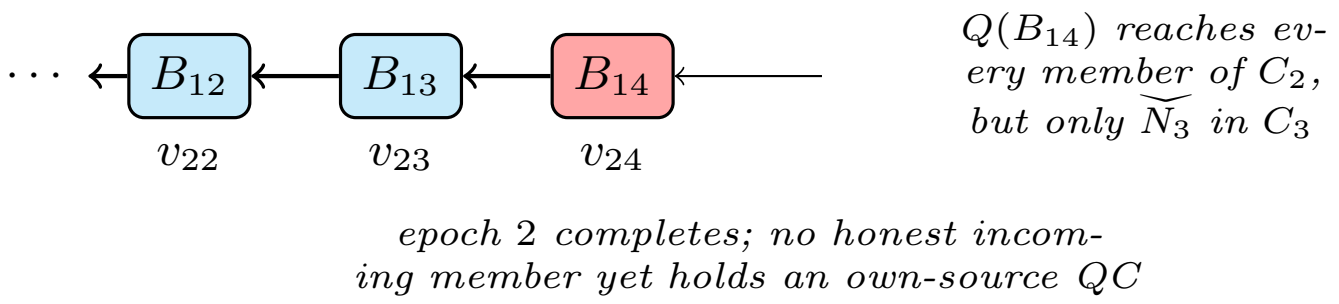
\addtocounter{figure}{-1}

\begin{ablationschedule}{Schedule for Figure~\ref{fig:ablation-e}:
early completion without an honest blocking quorum.}{tab:ablation-e}
$v_{23}$ & $O_0$ &  & $Q(B_{12})$. & Attempt $B_{13}$ on $Q(B_{12})$; old votes to all incoming members. \\[3pt]
$v_{24}$ &  & $N_0$ & Old votes form $Q(B_{13})$ at every incoming member, activating epoch $3$. & $B_{14}$ on $Q(B_{13})$; $N_0,N_1,N_2$ vote to $\widecheck{N_3}$, retaining $Q(B_{13})$. \\[3pt]
$v_{25}$ &  & $\widecheck{N_3}$ & Votes form $Q(B_{14})$. & Send $Q(B_{14})$ to every old member, but no other incoming member; the weakened rule stops epoch $2$. \\
\end{ablationschedule}

At $v_{25}$, only $\widecheck{N_3}$ in the incoming committee holds
$Q(B_{14})$. All three honest incoming members are active but none
holds an own-source QC; their epoch locks still permit competing
first blocks. Delay other deliveries until this finite prefix ends. Sending $Q(B_{14})$
to old members does not make them voting members of epoch $3$.
The original stop test does not fire on $Q(B_{14})$, since $B_{14}$
is the first block of its epoch. A QC for the \emph{second} block
requires three votes whose honest senders already processed the first
block's QC: at least two honest incoming members then retain an
own-source QC and block every later first-block candidate.

Boundary vote fanout already made the incoming committee operative,
so withholding $Q(B_{14})$ alone does not establish a permanent halt.
After synchronisation, the base protocol can recover through fresh
NewViews. The example separates the blocking-quorum guarantee from
that eventual recovery claim.

\subsection{View-ordered QCs: the new epoch starves}
\label{app:ablation-f}
Replace the lexicographic source-epoch-and-view QC order by the
view-only order: $qc_1\preceq qc_2$ if and only if
$\viewof{qc_1}\leq\viewof{qc_2}$. Use this replacement wherever a
greatest QC is selected, including $\highqc{e}$ updates and AggQC
selection. Retain epoch locking and all other Torch rules.
Use the prefix and disjoint four-member committees of
Appendix~\ref{app:ablation-b}, but let $O_3$ and $N_3$ be Byzantine;
all other validators are honest. The infinite continuation occurs
after $\mathrm{GST}$: honest links remain timely, and only Byzantine
actions are suppressed. Recoveries use fresh NewViews as above. Old leaders at $v_{23},\ldots,v_{31}$ repeat as
$O_0,\widecheck{O_3},O_1,O_2,\widecheck{O_3},O_0,O_1,\widecheck{O_3},O_2$.
Incoming leaders at $v_{24},\ldots,v_{32}$ repeat as
$N_0,N_1,\widecheck{N_3},N_2,N_0,\widecheck{N_3},N_1,N_2,\widecheck{N_3}$.
Both schedules are fair. Write $D_{15+k}$ for the uncertified incoming
second block at $v_{25+3k}$, extending $B_{14+k}''$, for $k\geq0$.
The blocks $D_{15},D_{16},\ldots$ are omitted from the drawing.

\begin{figure}[H]
  \centering
  \renewcommand{\thefigure}{B.6}
  \renewcommand{\theHfigure}{appendix-b-6}
  \begin{tikzpicture}[scale=1.0, every node/.style={transform shape}, font=\small]
\path(0,0) node (predots) {$\cdots$};
\path(predots.center) + (1.05, 0) node (b12) [block] {$B_{12}$};
\path(b12.center) + (1.05, 0) node (b13) [block] {$B_{13}$};
\path(b13.center) + (1.5, 1.1) node (b13c) [block] {$B_{13}'$};
\path(b13c.center) + (1.05, -1.1) node (b14a) [block] {$B_{14}$};
\path(b14a.center) + (1.5, 1.1) node (b14c) [block] {$B_{14}'$};
\path(b14c.center) + (1.05, -1.1) node (b15a) [block] {$B_{15}$};
\path(b13.center) + (1.15, -1.5) node (f1) [blocknew] {$B_{14}''$};
\path(b14a.center) + (1.15, -1.5) node (f2) [blocknew] {$B_{15}''$};
\path(b15a.center) + (1.15, -1.5) node (f3) [blocknew] {$B_{16}''$};
\path(b12.south) + (0, -0.25) node[vlabel] {$v_{22}$};
\path(b13.south) + (0, -0.25) node[vlabel] {$v_{23}$};
\path(b13c.south) + (0, -0.25) node[vlabel] {$v_{25}$};
\path(b14a.south) + (0, -0.25) node[vlabel] {$v_{26}$};
\path(b14c.south) + (0, -0.25) node[vlabel] {$v_{28}$};
\path(b15a.south) + (0, -0.25) node[vlabel] {$v_{29}$};
\path(f1.south) + (0, -0.25) node[vlabel] {$v_{24}$};
\path(f2.south) + (0, -0.25) node[vlabel] {$v_{27}$};
\path(f3.south) + (0, -0.25) node[vlabel] {$v_{30}$};
\path[arr]
  (b12.west) edge (predots.east)
  (b13.west) edge (b12.east)
  (b14a.north west) edge (b13c.south east)
  (b15a.north west) edge (b14c.south east)
  (f1.north west) edge (b13.south east)
  (f2.north west) edge (b14a.south east)
  (f3.north west) edge (b15a.south east);
\path[dasharr]
  (b13c.south west) edge (b12.north east)
  (b14c.west) edge (b13c.east);
\path(4.2,2.0) node[note] (n1) {attempts at $v_{23}, v_{26}, v_{29}$};

\end{tikzpicture}
  \caption{View-only QC ordering permits repeated first-block certification without successor progress.}
  \label{fig:ablation-f}
\end{figure}
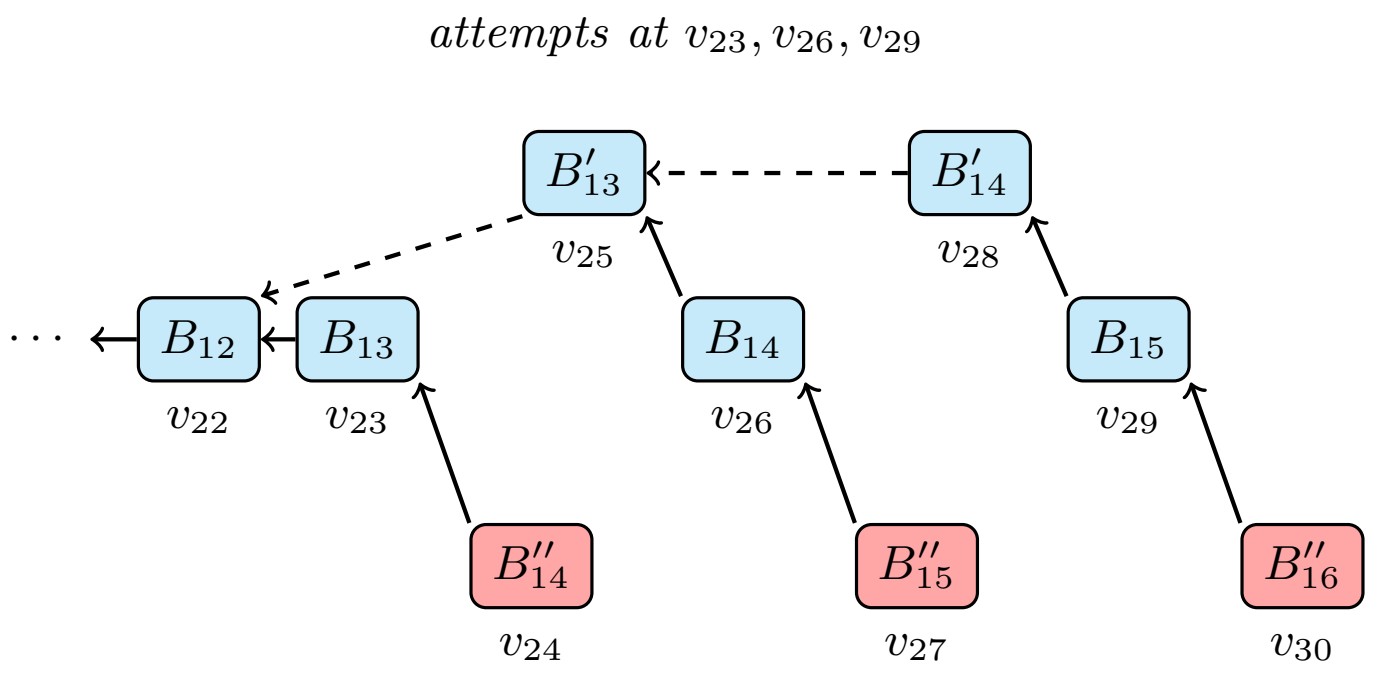
\addtocounter{figure}{-1}

\begin{ablationschedule}{Schedule for Figure~\ref{fig:ablation-f}: repeated first-block certification.}{tab:ablation-f}
$v_{23}$ & $O_0$ &  & $Q(B_{12})$. & Attempt $B_{13}$ on $Q(B_{12})$; three honest old votes to all incoming members. \\[3pt]
$v_{24}$ & $\widecheck{O_3}$ &  & Old NewViews for $v_{23}$ carry $Q(B_{12})$. & No recovery proposal. \\[3pt]
$v_{24}$ &  & $N_0$ & Old votes form $Q(B_{13})$. & $B_{14}''$ on $Q(B_{13})$; $N_0,N_1,N_2$ vote to $N_1$. \\[3pt]
$v_{25}$ & $O_1$ &  & Old NewViews for $v_{24}$ carry $Q(B_{12})$. & Churn $B_{13}'$ on $Q(B_{12})$; old votes to $O_2$. \\[3pt]
$v_{25}$ &  & $N_1$ & Votes form $Q(B_{14}'')$. & $D_{15}$ on $Q(B_{14}'')$; honest votes to $\widecheck{N_3}$. \\[3pt]
$v_{26}$ &  & $\widecheck{N_3}$ & Votes for $D_{15}$. & Discard votes for $D_{15}$. \\[3pt]
$v_{26}$ & $O_2$ &  & Votes form $Q(B_{13}')$. & Attempt $B_{14}$ on $Q(B_{13}')$; honest old votes to all incoming members. \\[3pt]
$v_{27}$ & $\widecheck{O_3}$ &  & Old NewViews for $v_{26}$ carry $Q(B_{13}')$. & No recovery proposal. \\[3pt]
$v_{27}$ &  & $N_2$ & Old votes form $Q(B_{14})$, replacing $Q(B_{14}'')$ by view order. & $B_{15}''$ on $Q(B_{14})$; honest incoming votes to $N_0$. \\[3pt]
$v_{28}$ & $O_0$ &  & Old NewViews for $v_{27}$ carry $Q(B_{13}')$. & Churn $B_{14}'$ on $Q(B_{13}')$; old votes to $O_1$. \\[3pt]
$v_{28}$ &  & $N_0$ & Votes form $Q(B_{15}'')$. & $D_{16}$ on $Q(B_{15}'')$; votes to $\widecheck{N_3}$. \\[3pt]
$v_{29}$ &  & $\widecheck{N_3}$ & Votes for $D_{16}$. & Discard votes for $D_{16}$. \\[3pt]
$v_{29}$ & $O_1$ &  & Votes form $Q(B_{14}')$. & Attempt $B_{15}$ on $Q(B_{14}')$; honest old votes to all incoming members. \\[3pt]
$v_{30}$ &  & $N_1$ & Old votes form the higher-view $Q(B_{15})$. & $B_{16}''$ on $Q(B_{15})$; repeat. \\
\end{ablationschedule}

Take old and incoming timeouts $4$ and $5$, restarted on voting
and timeout advance. Honest remote messages take $\delta=0.1$;
local processing is immediate. In the first cycle, $O_0$ proposes
attempt $B_{13}$ at time $t$. Incoming proposals $B_{14}''$ and
$D_{15}$ follow at $t+0.2$ and $t+0.4$, with votes for $D_{15}$
sent by $t+0.5$. Old-committee NewViews are sent at
$t+4$--$t+4.1$ and $t+8$--$t+8.1$. Their respective recipients are
$\widecheck{O_3}$, which stays silent, and $O_1$, which proposes churn
block $B_{13}'$ at $t+8.2$. Its QC lets $O_2$ propose retry attempt
$B_{14}$ at $t+8.4$. The QC $Q(B_{14})$ forms at $t+8.6$, before
the incoming committee can time out twice ($t+10.4$--$t+10.5$), and
lets $N_2$ propose $B_{15}''$.

Repeat every $8.4$ time units and three views. View-only storage
replaces $Q(B_{14+k}'')$ by $Q(B_{14+k})$ before each incoming
member's vote for $B_{15+k}''$, for $k\geq0$. Under Torch's QC order, each validator would retain the own-source
QC and refuse that vote. Each committee remains view-synchronised,
but no second-block QC forms: epoch $3$ never reaches its boundary,
the old epoch never stops, and old witnesses still truncate to $B_{12}$.

\subsection{Without boundary fanout: a phase-locked handoff}
\label{app:ablation-g}
Replace only boundary fanout: for a transition attempt $B$ from
$e$ to $e+1$, each voter sends its vote solely to
$\leaderfun{e+1}(\viewof{B}+1)$, instead of every member of
$\comm{e+1}$. Churn-block votes and NewViews retain their original
routes, and all other Torch rules remain unchanged. Use the disjoint
four-member committees of Appendix~\ref{app:ablation-b}, each with
$f_e=1$ and quorum size three. The infinite continuation keeps
honest links timely after $\mathrm{GST}$ and suppresses only Byzantine
actions. Here $B_{10}$ starts epoch $2$ at $v_{39}$, with $\minlen=4$,
so $B_{12}$ is the snapshot. Both committees use aligned round-robin
rotations: whenever $O_i$ leads a view, $N_i$ is its incoming leader.
Old leaders at $v_{40},\ldots,v_{47}$ are
$\widecheck{O_1},O_2,O_3,O_0,\widecheck{O_1},O_2,O_3,O_0$.
Only $\widecheck{O_1}$ and $\widecheck{N_0}$ are Byzantine.
\begin{figure}[H]
  \centering
  \renewcommand{\thefigure}{B.7}
  \renewcommand{\theHfigure}{appendix-b-7}
  \begin{tikzpicture}[scale=1.0, every node/.style={transform shape}, font=\small,
  note/.append style={font=\scriptsize\itshape}]
\node (b10) [block] at (0,0) {$B_{10}$};
\node (b11) [block] at (1.1,0) {$B_{11}$};
\node (b12) [block] at (2.3,0) {$B_{12}$};
\node (b13) [block, uncertified] at (3.5,-1.0) {$B_{13}$};
\node (b13p) [block, uncertified] at (4.7,1.0) {$B_{13}'$};
\node (silent) at (5.9,1.3) {$\times$};
\node (b13pp) [block] at (7.1,0) {$B_{13}''$};
\node (b14) [block, uncertified] at (8.3,-1.0) {$B_{14}$};
\node (b14p) [block, uncertified] at (9.5,1.0) {$B_{14}'$};
\node at (10.6,0) {$\cdots$};

\path[arr]
  (b11.west) edge (b10.east)
  (b12.west) edge (b11.east)
  (b13.north west) edge (b12.south east)
  (b14.north west) edge (b13pp.south east);
\path[dasharr] (b13p.south west) edge (b12.north east);
\path[dasharr] (b13pp.west) edge (b12.east);
\path[dasharr] (b14p.south west) edge (b13pp.north east);

\node[note] at (0,0.85) {epoch start};
\path(b10.south) + (0,-0.25) node[vlabel] {$v_{39}$};
\path(b11.south) + (0,-0.25) node[vlabel] {$v_{40}$};
\path(b11.north) + (0,0.35) node[vlabel] {$\widecheck{O_1}$};
\path(b12.south) + (0,-0.25) node[vlabel] {$v_{41}$};
\path(b12.north) + (0,0.35) node[vlabel] {$O_2$};
\path(b13.south) + (0,-0.25) node[vlabel] {$v_{42}$};
\path(b13.north) + (0,0.35) node[vlabel] {$O_3$};
\path(b13p.south) + (0,-0.25) node[vlabel] {$v_{43}$};
\path(b13p.north) + (0,0.35) node[vlabel] {$O_0$};
\path(silent.south) + (0,-0.25) node[vlabel] {$v_{44}$};
\path(silent.north) + (0,0.35) node[vlabel] {$\widecheck{O_1}$};
\path(b13pp.south) + (0,-0.25) node[vlabel] {$v_{45}$};
\path(b13pp.north) + (0,0.35) node[vlabel] {$O_2$};
\path(b14.south) + (0,-0.25) node[vlabel] {$v_{46}$};
\path(b14.north) + (0,0.35) node[vlabel] {$O_3$};
\path(b14p.south) + (0,-0.25) node[vlabel] {$v_{47}$};
\path(b14p.north) + (0,0.35) node[vlabel] {$O_0$};

\foreach \x in {4.7,9.5} {
  \node[vlabel] at (\x,-2.0) {$\widecheck{N_0}$};
  \node[blocknew, uncertified] at (\x,-2.6) {$X$};
}
\node[note, text width=2.2cm, align=center] at (7.1,-2.6)
  {the loop has period four};
\end{tikzpicture}
  \caption{Sending attempt votes only to the next incoming leader permits repeated failed handoffs.
  Dotted block borders denote uncertified proposals; solid borders denote certified blocks. The $X$ boxes mark suppressed incoming proposal opportunities, not blocks; $\times$ marks a silent old leader.}
  \label{fig:ablation-g}
\end{figure}
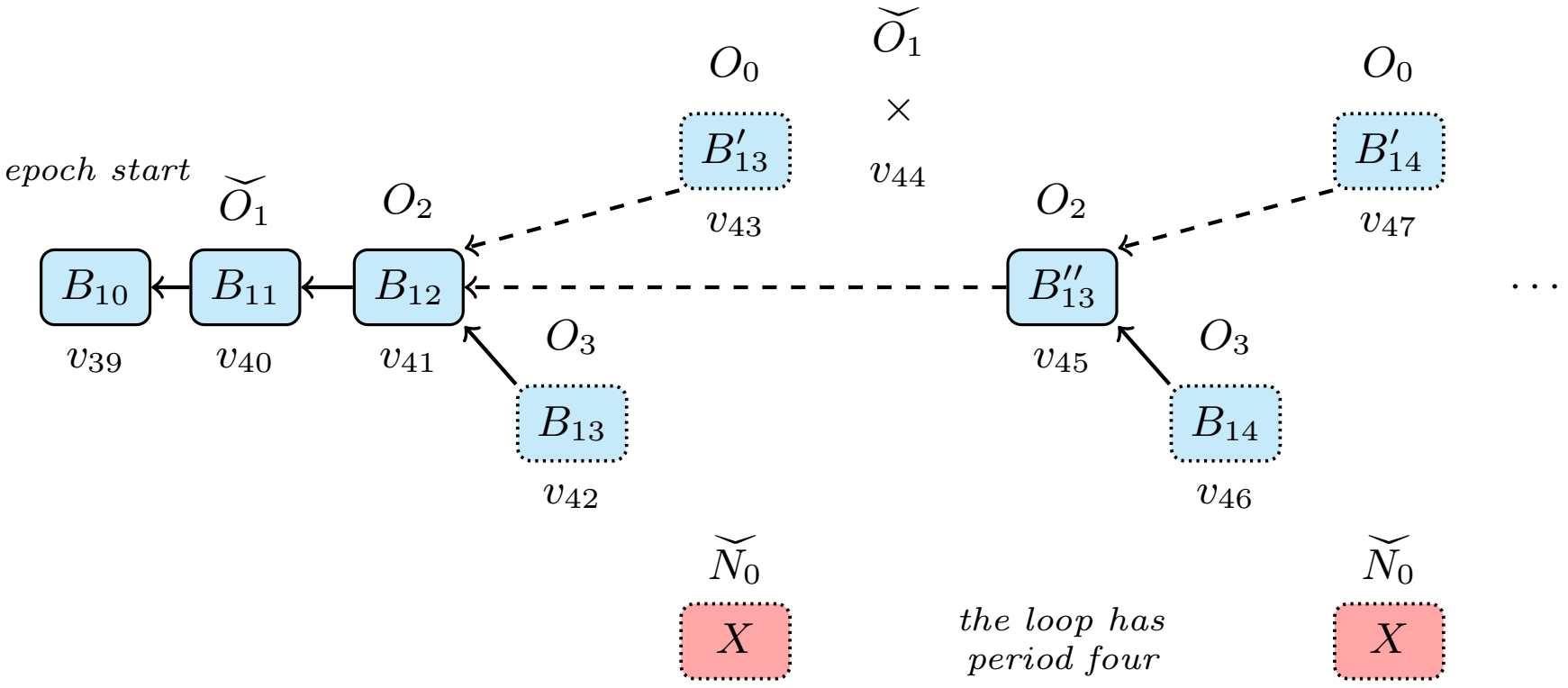
\addtocounter{figure}{-1}

\begin{ablationschedule}{Schedule for Figure~\ref{fig:ablation-g}:
round-robin handoff starvation.}{tab:ablation-g}
$v_{40}$ & $\widecheck{O_1}$ &  & $Q(B_{10})$. & $B_{11}$ on $Q(B_{10})$; old votes to $O_2$. \\[3pt]
$v_{41}$ & $O_2$ &  & Votes form $Q(B_{11})$. & $B_{12}$ on $Q(B_{11})$; old votes to $O_3$. \\[3pt]
$v_{42}$ & $O_3$ &  & Votes form $Q(B_{12})$. & Attempt $B_{13}$ on $Q(B_{12})$; $O_0,O_2,O_3$ vote only to $\widecheck{N_0}$. \\[3pt]
$v_{43}$ &  & $\widecheck{N_0}$ & Votes for $B_{13}$. & Discard votes; no proposal. \\[3pt]
$v_{43}$ & $O_0$ &  & NewViews for $v_{42}$ carry $Q(B_{12})$. & Churn $B_{13}'$ on $Q(B_{12})$; honest votes to $\widecheck{O_1}$, which discards them. \\[3pt]
$v_{44}$ & $\widecheck{O_1}$ &  & Old NewViews for $v_{43}$. & No proposal; honest old members time out and send NewViews to $O_2$. \\[3pt]
$v_{45}$ & $O_2$ &  & Three NewViews for $v_{44}$ carry $Q(B_{12})$. & Churn $B_{13}''$ on $Q(B_{12})$; old votes to $O_3$. \\[3pt]
$v_{46}$ & $O_3$ &  & Votes form $Q(B_{13}'')$. & Attempt $B_{14}$ on $Q(B_{13}'')$; honest votes only to $\widecheck{N_0}$. \\[3pt]
$v_{47}$ &  & $\widecheck{N_0}$ & Votes for $B_{14}$. & Discard votes; no proposal. \\[3pt]
$v_{47}$ & $O_0$ &  & NewViews for $v_{46}$ carry $Q(B_{13}'')$. & Churn $B_{14}'$ on $Q(B_{13}'')$; $\widecheck{O_1}$ discards its votes. Repeat. \\
\end{ablationschedule}

Honest validators can vote for $B_{13}$ and send a NewView for
$v_{42}$, so $O_0$ can propose $B_{13}'$ at $v_{43}$. The view gap
from $B_{12}$ makes $B_{13}'$ churn; its votes go to Byzantine
$\widecheck{O_1}$. Neither $B_{13}$ nor $B_{13}'$ becomes certified,
so subsequent NewViews still carry $Q(B_{12})$. At $v_{45}$, $O_2$
proposes churn block $B_{13}''$; honest collector $O_3$ forms
$Q(B_{13}'')$ and proposes its consecutive child, attempt $B_{14}$,
at $v_{46}$.

Inductively, attempt $B_{13+k}$ at $v_{42+4k}$ extends the certified
height-$(12+k)$ churn block: $B_{12}$ for $k=0$, and $B_{12+k}''$
for $k>0$. Votes for $B_{13+k}$ go to $\widecheck{N_0}$.
Votes for recovery block $B_{13+k}'$, proposed at $v_{43+4k}$, go
to $\widecheck{O_1}$. The next recovery block $B_{13+k}''$ is proposed
at $v_{45+4k}$; $O_3$ forms its QC at $v_{46+4k}$ and proposes
$B_{14+k}$, repeating the state four views and one height later. Both rotations remain fair, while the snapshot stays $B_{12}$.
All honest messages can arrive within the post-$\mathrm{GST}$ delay
bound. Reliable proposal broadcast reveals only the parent QCs,
which have target epoch $2$; no honest incoming instance activates.

With boundary fanout, every honest incoming member receives three
votes for $B_{13}$, forms $Q(B_{13})$ and activates. Subsequent recovery follows
under Assumption~\ref{ass:sync}, despite $\widecheck{N_0}$'s silence.

\clearpage

\endgroup

\fi

\section{Safety}
\label{sec:safety}
We now turn to the proof that Torch is safe.
We first show that two-chain finality witnesses that finalise new blocks
contain QCs from the same committee.

\begin{proposition}[Mixed-source two-chains add no finality]
\label{prop:mixed-source-finality}
A valid two-chain whose QCs have different source epochs cannot finalise new
blocks under Torch's truncation rule.
\end{proposition}

\begin{proof}
Consider a valid witness $B \qclink B' \anylink B''$ with
$\src{B}\neq\src{B'}$. Since $\src{B'}=\tgt{B}$,
block $B$ is a transition attempt. Set $P=\parentof{B}$ and
$s=\estart{B}$. Rule~\eqref{eq:target} gives $P \qclink B$ and
$\heightof{P}\geq s+\minlen-2$.
Since $\minlen\geq3$, $B$ cannot be its epoch's first block, so
$\src{P}=\src{B}$ and $\estart{P}=s$.
Their QCs give the same-source witness $P \qclink B \anylink B'$.
Both witnesses truncate to the ancestor at height $s+\minlen-2$.
\end{proof}

The safety proof relies on quorum intersection within one committee,
which Torch derives from the chain. We establish that this derivation
agrees across all valid branches of an epoch.

\begin{definition}
\label{def:coherent}
Epoch $e$ is \emph{coherent} in an execution if
$\commfun(\rho_B, e) = \commfun(\rho_{B'}, e)$ for all valid blocks
$B, B'$ with $\src{B} = \src{B'} = e$.
\end{definition}


\begin{restatable}[Per-epoch QC uniqueness]{proposition}{propqcuniqueness}
\label{prop:qc-uniqueness}
Suppose epoch $e$ is coherent. If QCs $qc_1$, $qc_2$ satisfy
$\sourceEpoch{qc_1}=\sourceEpoch{qc_2}=e$ and
$\viewof{qc_1}=\viewof{qc_2}$, then $\blockof{qc_1}=\blockof{qc_2}$.
\end{restatable}

\begin{proof}[Proof sketch]
Coherence puts both quorums in one committee; their intersection contains
an honest validator, who votes at most once per epoch and view.
\end{proof}

These two results underpin the following per-epoch safety argument.
We establish coherence and certification properties together by induction.

\Needspace{10\baselineskip}
\begin{restatable}{proposition}{propladder}
\label{prop:ladder}
In every execution of Torch, for every epoch $e$:
\begin{enumerate}
\item \label{it:coherent} epoch $e$ is coherent;
\item \label{it:extension} if $B \qclink B'$ with
$\src{B} = \src{B'} = e$ and $B'$ certified at view $v$, then every
certified block with source epoch $e$ and view above $v$ descends from
$B$;
\item \label{it:agreement} every certified transition attempt from
epoch $e$, and every valid block with source epoch $e+1$, has the
earliest certified attempt's parent $P^*$ as an ancestor.\looseness=-1
\end{enumerate}
\end{restatable}

\begin{proof}[Proof sketch]
All statements are proved simultaneously by induction on $e$.
Genesis fixes a coherent epoch $0$. Given item~\eqref{it:coherent},
Proposition~\ref{prop:qc-uniqueness} supplies the QC uniqueness needed
for items~\eqref{it:extension}--\eqref{it:agreement}; their proofs also use
epoch locking and correctly timed NewViews
(Lemmas~\extendedref{lem:extension} and~\extendedref{lem:attempt-agreement},
\appendixref{app:safety}). Item~\eqref{it:agreement} fixes the next
snapshot and hence coherence of epoch $e+1$
(Lemma~\extendedref{lem:bridge}, \appendixref{app:safety}).
Intersections stay within epoch $e$.
\end{proof}

\begin{restatable}{theorem}{thmsafety}
\label{thm:safety}
For any two directly finalised blocks $B$ and $B'$, either $B$ is an
ancestor of $B'$ or $B'$ is an ancestor of $B$.
\end{restatable}

\begin{proof}[Proof sketch]
By Proposition~\ref{prop:mixed-source-finality}, choose same-source
witnesses for two conflicting finality targets $B$ and $B'$.
If $\src{B} = \src{B'}$, order their
witness pairs by view: Proposition~\ref{prop:qc-uniqueness} settles equal
views, and Proposition~\ref{prop:ladder}\eqref{it:extension}
forces the later pair onto the earlier pair's branch;
their ancestors $B,B'$ lie on that branch. If $\src{B} < \src{B'}$, the ancestry of $B'$
contains a certified attempt $B''$ from epoch $\src{B}$, extending its
parent at the consecutive view; comparing this pair with $B$'s witness
pair by view, the same two results place both pairs on one
branch. Truncation keeps $B$ at or below the attempt's parent,
contradicting the assumed conflict. The full proof is in
\appendixref{app:safety}.
\end{proof}


\section{Liveness}
\label{sec:liveness}

An epoch is \emph{operative} when all honest committee members run
$\Active$ instances for it, and \emph{superseded} once a QC certifies
its successor epoch's second or later block.

\begin{assumption}[Per-epoch synchronisation]
\label{ass:sync}
After $\mathrm{GST}$, the honest members of every operative committee
are \emph{view-synchronised}, remaining in overlapping views long
enough to exchange a round of messages~\cite{bftlive}. Every leader
schedule $\leaderfun{e}$ is \emph{fair}: it selects two consecutive
honest members of $\comm{e}$ infinitely often, and every member
infinitely often. While the committee remains operative, timely
recovery opportunities for two consecutive honest-led views recur,
despite certificate-driven view changes.
\end{assumption}

\begin{restatable}[Liveness]{theorem}{thmliveness}
\label{thm:liveness}
Under Assumption~\ref{ass:sync}, every epoch $e$ becoming operative
after $\mathrm{GST}$ certifies an attempt $B$; the epoch-$e$
snapshot on $B$'s chain and its ancestors are finalised; and epoch
$e+1$ becomes operative or is superseded.
\end{restatable}

\shepherdchange{Theorem~\ref{thm:liveness} relies on a synchroniser satisfying
Assumption~\ref{ass:sync}. One possible timeout policy starts a timer on entering
view $v$, with duration $\mathit{base}\cdot 2^{\max(0,v-\viewof{F})}$, where $F$ is the
latest known finalised block at entry and $\mathit{base}>0$ is common to all
validators. Proof intuition and the full proof appear in
\appendixref{app:liveness}.}

\begingroup
\ifevaluationchanges
\color{red}
\evaluationredfloats
\hypersetup{linkcolor=red,citecolor=red,urlcolor=red}
\fi
\section{Experimental evaluation}\label{sec:evaluation}
We compare Torch, a \emph{Finality-gated} handoff~\cite{librabft,diembft},
and static FHS in a discrete-event simulator~\cite{torch-simulator}. Finality-gated uses fixed payload
boundaries and empty drains; static FHS retains one committee. The rotating
protocols alternate disjoint committees of 16 validators, with at most 100
transactions per payload. Network delays derive from inter-region
measurements~\cite{cloudpingdataset,cloudpingmethod}. Transaction-finality latency
runs from submission to the first QC evidence finalising the containing block.
The full evaluation appears in \appendixref{app:evaluation}.

\begin{figure}[!ht]\centering
\evaluationplot{
\definecolor{TorchBlue}{HTML}{0072B2}
\definecolor{GatedGreen}{HTML}{009E73}
\definecolor{StaticGray}{HTML}{555555}
\begin{adjustbox}{max width=\linewidth}
\begin{tikzpicture}
\begin{groupplot}[group style={group size=2 by 1,horizontal sep=1.5cm},
scale only axis,width=0.36\textwidth,height=2.7cm,
tick label style={font=\scriptsize},label style={font=\scriptsize},
title style={font=\scriptsize},grid=major,grid style={gray!20},
scaled y ticks=false,legend columns=3,
legend style={draw=none,font=\scriptsize,column sep=0.12cm}]
\nextgroupplot[title={(a) Progress during the stall},
xlabel={Time since stall onset (s)},ylabel={Certified transactions},
xmin=0,xmax=120,ymin=0,ymax=1100,
x axis line style={draw=none},clip=false,xtick={0,60,120},ytick={0,500,1000}]
\addplot[color=TorchBlue,mark=*,mark=none,line width=0.8pt] coordinates {(0,0.000000000) (1,0.000000000) (2,0.000000000) (3,0.000000000) (4,0.000000000) (5,100.000000000) (6,100.000000000) (7,100.000000000) (8,100.000000000) (9,100.000000000) (10,100.000000000) (11,100.000000000) (12,100.000000000) (13,100.000000000) (14,200.000000000) (15,200.000000000) (16,200.000000000) (17,200.000000000) (18,200.000000000) (19,200.000000000) (20,200.000000000) (21,200.000000000) (22,200.000000000) (23,300.000000000) (24,300.000000000) (25,300.000000000) (26,300.000000000) (27,300.000000000) (28,300.000000000) (29,300.000000000) (30,300.000000000) (31,300.000000000) (32,300.000000000) (33,300.000000000) (34,300.000000000) (35,300.000000000) (36,300.000000000) (37,300.000000000) (38,300.000000000) (39,300.000000000) (40,300.000000000) (41,400.000000000) (42,400.000000000) (43,400.000000000) (44,400.000000000) (45,400.000000000) (46,400.000000000) (47,400.000000000) (48,400.000000000) (49,400.000000000) (50,500.000000000) (51,500.000000000) (52,500.000000000) (53,500.000000000) (54,500.000000000) (55,500.000000000) (56,500.000000000) (57,500.000000000) (58,500.000000000) (59,600.000000000) (60,600.000000000) (61,600.000000000) (62,600.000000000) (63,600.000000000) (64,600.000000000) (65,600.000000000) (66,600.000000000) (67,600.000000000) (68,600.000000000) (69,600.000000000) (70,600.000000000) (71,600.000000000) (72,600.000000000) (73,600.000000000) (74,600.000000000) (75,600.000000000) (76,600.000000000) (77,700.000000000) (78,700.000000000) (79,700.000000000) (80,700.000000000) (81,700.000000000) (82,700.000000000) (83,700.000000000) (84,700.000000000) (85,800.000000000) (86,800.000000000) (87,800.000000000) (88,800.000000000) (89,800.000000000) (90,800.000000000) (91,800.000000000) (92,800.000000000) (93,800.000000000) (94,900.000000000) (95,900.000000000) (96,900.000000000) (97,900.000000000) (98,900.000000000) (99,900.000000000) (100,900.000000000) (101,900.000000000) (102,900.000000000) (103,900.000000000) (104,900.000000000) (105,900.000000000) (106,900.000000000) (107,900.000000000) (108,900.000000000) (109,900.000000000) (110,900.000000000) (111,900.000000000) (112,1000.000000000) (113,1000.000000000) (114,1000.000000000) (115,1000.000000000) (116,1000.000000000) (117,1000.000000000) (118,1000.000000000) (119,1000.000000000) (120,1000.000000000)};
\addplot[color=GatedGreen,mark=triangle*,mark indices={1,61,121},mark size=1.5pt,densely dashed,line width=1.1pt] coordinates {(0,0.000000000) (1,0.000000000) (2,0.000000000) (3,0.000000000) (4,0.000000000) (5,0.000000000) (6,0.000000000) (7,0.000000000) (8,0.000000000) (9,0.000000000) (10,0.000000000) (11,0.000000000) (12,0.000000000) (13,0.000000000) (14,0.000000000) (15,0.000000000) (16,0.000000000) (17,0.000000000) (18,0.000000000) (19,0.000000000) (20,0.000000000) (21,0.000000000) (22,0.000000000) (23,0.000000000) (24,0.000000000) (25,0.000000000) (26,0.000000000) (27,0.000000000) (28,0.000000000) (29,0.000000000) (30,0.000000000) (31,0.000000000) (32,0.000000000) (33,0.000000000) (34,0.000000000) (35,0.000000000) (36,0.000000000) (37,0.000000000) (38,0.000000000) (39,0.000000000) (40,0.000000000) (41,0.000000000) (42,0.000000000) (43,0.000000000) (44,0.000000000) (45,0.000000000) (46,0.000000000) (47,0.000000000) (48,0.000000000) (49,0.000000000) (50,0.000000000) (51,0.000000000) (52,0.000000000) (53,0.000000000) (54,0.000000000) (55,0.000000000) (56,0.000000000) (57,0.000000000) (58,0.000000000) (59,0.000000000) (60,0.000000000) (61,0.000000000) (62,0.000000000) (63,0.000000000) (64,0.000000000) (65,0.000000000) (66,0.000000000) (67,0.000000000) (68,0.000000000) (69,0.000000000) (70,0.000000000) (71,0.000000000) (72,0.000000000) (73,0.000000000) (74,0.000000000) (75,0.000000000) (76,0.000000000) (77,0.000000000) (78,0.000000000) (79,0.000000000) (80,0.000000000) (81,0.000000000) (82,0.000000000) (83,0.000000000) (84,0.000000000) (85,0.000000000) (86,0.000000000) (87,0.000000000) (88,0.000000000) (89,0.000000000) (90,0.000000000) (91,0.000000000) (92,0.000000000) (93,0.000000000) (94,0.000000000) (95,0.000000000) (96,0.000000000) (97,0.000000000) (98,0.000000000) (99,0.000000000) (100,0.000000000) (101,0.000000000) (102,0.000000000) (103,0.000000000) (104,0.000000000) (105,0.000000000) (106,0.000000000) (107,0.000000000) (108,0.000000000) (109,0.000000000) (110,0.000000000) (111,0.000000000) (112,0.000000000) (113,0.000000000) (114,0.000000000) (115,0.000000000) (116,0.000000000) (117,0.000000000) (118,0.000000000) (119,0.000000000) (120,0.000000000)};
\addplot[color=StaticGray,mark=square*,dashdotted,mark=none,line width=0.8pt] coordinates {(0,0.000000000) (1,0.000000000) (2,0.000000000) (3,0.000000000) (4,0.000000000) (5,100.000000000) (6,100.000000000) (7,100.000000000) (8,100.000000000) (9,100.000000000) (10,100.000000000) (11,100.000000000) (12,100.000000000) (13,100.000000000) (14,200.000000000) (15,200.000000000) (16,200.000000000) (17,200.000000000) (18,200.000000000) (19,200.000000000) (20,200.000000000) (21,200.000000000) (22,200.000000000) (23,300.000000000) (24,300.000000000) (25,300.000000000) (26,300.000000000) (27,300.000000000) (28,300.000000000) (29,300.000000000) (30,300.000000000) (31,300.000000000) (32,300.000000000) (33,300.000000000) (34,300.000000000) (35,300.000000000) (36,300.000000000) (37,300.000000000) (38,300.000000000) (39,300.000000000) (40,300.000000000) (41,400.000000000) (42,400.000000000) (43,400.000000000) (44,400.000000000) (45,400.000000000) (46,400.000000000) (47,400.000000000) (48,400.000000000) (49,400.000000000) (50,500.000000000) (51,500.000000000) (52,500.000000000) (53,500.000000000) (54,500.000000000) (55,500.000000000) (56,500.000000000) (57,500.000000000) (58,500.000000000) (59,600.000000000) (60,600.000000000) (61,600.000000000) (62,600.000000000) (63,600.000000000) (64,600.000000000) (65,600.000000000) (66,600.000000000) (67,600.000000000) (68,600.000000000) (69,600.000000000) (70,600.000000000) (71,600.000000000) (72,600.000000000) (73,600.000000000) (74,600.000000000) (75,600.000000000) (76,600.000000000) (77,700.000000000) (78,700.000000000) (79,700.000000000) (80,700.000000000) (81,700.000000000) (82,700.000000000) (83,700.000000000) (84,700.000000000) (85,800.000000000) (86,800.000000000) (87,800.000000000) (88,800.000000000) (89,800.000000000) (90,800.000000000) (91,800.000000000) (92,800.000000000) (93,800.000000000) (94,900.000000000) (95,900.000000000) (96,900.000000000) (97,900.000000000) (98,900.000000000) (99,900.000000000) (100,900.000000000) (101,900.000000000) (102,900.000000000) (103,900.000000000) (104,900.000000000) (105,900.000000000) (106,900.000000000) (107,900.000000000) (108,900.000000000) (109,900.000000000) (110,900.000000000) (111,900.000000000) (112,1000.000000000) (113,1000.000000000) (114,1000.000000000) (115,1000.000000000) (116,1000.000000000) (117,1000.000000000) (118,1000.000000000) (119,1000.000000000) (120,1000.000000000)};
\nextgroupplot[title={(b) Finality overhead},
ybar,bar width=9pt,xmin=-0.6,xmax=1.6,ymin=-0.5,ymax=3.3,
xtick={0,1},xticklabels={During stall,After recovery},
ylabel={\shortstack{Additional mean finality\\latency vs static FHS (s)}},
ylabel style={align=center},ytick={0,1,2,3},
legend to name=leg:main-evaluation]
\draw[gray,densely dashed] (axis cs:-0.6,0) -- (axis cs:1.6,0);
\addplot[draw=TorchBlue,fill=TorchBlue!65] coordinates {(0,-0.015239548326) (1,-0.024334833734)};
\addlegendentry{Torch}
\addplot[draw=GatedGreen,fill=GatedGreen!65] coordinates {(0,2.469679537574) (1,2.941974516592)};
\addlegendentry{Finality-gated}
\addlegendimage{color=StaticGray,densely dashed,line width=0.8pt}
\addlegendentry{Static FHS}
\node[font=\tiny,anchor=north,text=TorchBlue,xshift=-5pt] at (axis cs:0,-0.055239548) {-0.015};
\node[font=\tiny,anchor=north,text=TorchBlue,xshift=-5pt] at (axis cs:1,-0.064334834) {-0.024};
\node[font=\tiny,anchor=south,text=GatedGreen,xshift=5pt] at (axis cs:0,2.509679538) {2.47};
\node[font=\tiny,anchor=south,text=GatedGreen,xshift=5pt] at (axis cs:1,2.981974517) {2.94};
\end{groupplot}
\node[anchor=north] at ($(group c1r1.south)!0.5!(group c2r1.south)+(0,-0.8cm)$)
{\pgfplotslegendfromname{leg:main-evaluation}};
\end{tikzpicture}
\end{adjustbox}
}
\caption{A 120\,s finality stall with minimum epoch length 100,
200\,ms payload pacing and 50\% reference load.
(a) Median certified counts over three seeds; all counted transactions finalise.
(b) Additional mean finality latency relative to static FHS for arrivals during
the stall or the first 30\,s after recovery, averaged across seeds.}
\label{fig:evaluation-overview}
\end{figure}

\runin{Progress through finality stalls}
Figure~\ref{fig:evaluation-overview} uses minimum epoch length 100, a payload
interval paced at 200\,ms, and arrivals at 50\% of healthy static-FHS capacity
(approximately 249 transactions/s). For 120\,s, the scheduler delays
consecutive-view extensions while allowing recovery proposals to be certified.
Torch certifies 1000 transactions;
Finality-gated certifies none. All counted transactions eventually finalise;
finalised throughput during the stall is zero for every protocol. Relative to static FHS,
Finality-gated adds 2.47\,s of mean transaction-finality latency for arrivals
during the stall and 2.94\,s for arrivals in the first 30\,s after recovery.
Torch's mean remains within 25\,ms of static FHS for both cohorts. Torch certifies useful transactions in each third of the original 108 stalls.

\runin{Healthy handoffs}
Under healthy communication, 200\,ms payload pacing and 100\% reference load,
p95 transaction-finality latency is 586\,ms for Torch versus 861\,ms for
Finality-gated at a minimum epoch length of 100 blocks, and 589 versus
585\,ms at 1000 blocks per epoch. During healthy handoffs, Torch's measured advantage diminishes with longer
epochs or higher payload pacing: at 100 blocks per epoch and 500\,ms pacing, p95 is
1155 versus 1150\,ms. Execution, signature checks and bandwidth costs are omitted.
\par
\endgroup

\section{Related work}
\label{sec:related}

\runin{Reconfiguration as a finalised command}
\shepherdchange{Classical reconfiguration commits membership changes in the
replicated log~\cite{reconfsm,smart,bftsmart,dyno}, sometimes through an auxiliary
configuration service~\cite{verticalpaxos,matchmaker}.}
\shepherdchange{Dyno's HotStuff-based successor requires an honest quorum to
remain in the next configuration~\cite{dhotstuff}.}
\shepherdchange{Finality-gated activation excludes per-branch ambiguity;
overlap excludes wholesale replacement.} Reconfiguration below
consensus~\cite{dbrb,kuznetsovtonkikh} avoids agreement on a current
configuration, at the price of a weaker abstraction.\looseness=-1

\runin{Content-determined boundaries with finality-gated activation}
\shepherdchange{Diem and Simplex end epochs at reconfiguration events and wait
for finality, using payload-free drains~\cite{librabft} and a metadata-only
suffix~\cite{simplex}, respectively.} Torch keeps the
content-determined boundary and removes the gate and the drain.\looseness=-1

\runin{Activation on unfinalised data}
\shepherdchange{Longest-chain proof of stake derives committees from a
probabilistically stable prefix~\cite{snowwhite,ouroborospraos}.}
\shepherdchange{Ethereum computes committees per fork without quorum
handoff~\cite{ethspec}; Solana reports inconsistent leader schedules under
epoch-scale partitions~\cite{solanaleader}.}
\shepherdchange{BNB Smart Chain's Parlia activates before finality, motivating a
proposed finality gate~\cite{bscdivergence}.} Torch \shepherdchange{safely permits
activation before finality}
(Remark~\extendedref{rem:gamma-tight}, \appendixref{app:safety}).
Algorand~\cite{algorand} \shepherdchange{avoids handoff by sampling committees of
thousands per step from delayed stake.}

\shepherdchange{Sleepy consensus~\cite{sleepymodel} and dynamically available
protocols~\cite{permissionlessconsensus} accommodate unpredictable online
participation. Torch addresses handoff between explicitly selected committees
and retains FHS's per-epoch quorum requirements.}


\runin{Protocol-agnostic reconfiguration}
Gauss~\cite{gauss} \shepherdchange{separates reconfiguration from consensus using
finalised control transactions; its model excludes forks and pauses the
externalised log during handover.}
Komatovic et al.~\cite{poscompiler} \shepherdchange{compile permissioned consensus
into proof of stake, rejecting committee derivation from tentatively confirmed
blocks to avoid conflicting committees. They gate handoff on finality plus a
certification round, raising the liveness parameter}
from $\ell$ to $2\Delta + 2\ell$.

\runin{Handoff mechanisms in chained and committee-based BFT}
PaLa~\cite{pala} has outgoing and incoming committees vote jointly
during a transition window. Hybrid
Consensus~\cite{hybridconsensus} rotates externally determined
committees; Sui Lutris~\cite{suilutris} quiesces and drains its fast
path before handing over; the Internet Computer~\cite{icwhitepaper} reshapes
committees at DKG boundaries anchored in finalised summary blocks; and
Tendermint~\cite{tendermint,cometbftabci} applies validator-set
updates finalised at height $H$ from height $H+2$, finality-gated by
construction, but does not pipeline blocks.

\section{Conclusion}
\label{sec:conclusion}

We presented Torch, a handoff mechanism for FHS that
activates committees at the certified frontier: no \shepherdchange{separate finalisation phase}, no
pipeline drain, no committee overlap. Boundary vote fanout costs
$O(n_e n_{e+1})$ additional messages per attempt and removes the need
for leader alignment across committees. \shepherdchange{We prove safety under asynchrony
and liveness under partial synchrony.} Torch is prototyped in an industrial blockchain client;
we conjecture it generalises to all chained protocols with
certificate-based
justifications.

\bibliography{torch}

\ifpreproceedingsmode\else
\clearpage
\appendix
\renewcommand{\theHsection}{\Alph{section}}
\section{Schedules for Figure~\ref{fig:examples}}\label{app:fork-run}
\shepherdchange{We present detailed explanations of the runs in
Figure~\ref{fig:examples}.} The diagrams
are repeated in this appendix for the reader's convenience.

\subsection{The fork of Figure~\ref{fig:examples}(b)}
\label{app:fork-prefix}
\raggedbottom
\noindent\begin{minipage}{\linewidth}
\setlength{\intextsep}{6pt}
\begin{figure}[H]
  \centering
  \renewcommand{\thefigure}{A.1}
  \renewcommand{\theHfigure}{appendix-repeat-b}
  \begin{tikzpicture}[scale=0.80, every node/.style={transform shape}, font=\small,
  note/.append style={font=\scriptsize\itshape}]
\path(0,0) node (predots) {$\cdots$};
\path(predots.center) + (1.0, 0) node (b10) [block] {$B_{10}$};
\path(b10.center) + (1.0, 0)  node (b11) [block] {$B_{11}$};
\path(b10.center) + (1.65, -1.1) node (b11p) [block] {$B_{11}'$};
\path(b11.center) + (1.25, 0) node (b12) [block] {$B_{12}$};
\path(b11p.center) + (1.25, 0) node (b12p) [block] {$B_{12}'$};
\path(b12.center) + (1.6, 0) node (b13) [block] {$B_{13}$};
\path(b12p.center) + (1.6, 0) node (b13p) [block] {$B_{13}'$};
\path(b13.center) + (1.25, 0) node (b14) [block] {$B_{14}$};
\path(b14.center) + (1.0, 0) node (b15) [block] {$B_{15}$};
\path(b15.center) + (1.0, -1.1) node (b16l) [blocknew] {$B_{16}'$};
\path(b15.center) + (1.5, 0) node (b16) [blocknew] {$B_{16}$};
%
\path(b10.south)  + (0, -0.25) node[vlabel] (v14) {$v_{20}$};
\path(b11.south)  + (0.18, -0.25) node[vlabel] (v15) {$v_{21}$};
\path(b11p.south) + (0, -0.25) node[vlabel] {$v_{23}$};
\path(b12.south)  + (0, -0.25) node[vlabel] (v19) {$v_{25}$};
\path(b12p.south) + (0, -0.25) node[vlabel] {$v_{27}$};
\path(b13.south)  + (0, -0.25) node[vlabel] {$v_{29}$};
\path(b13p.south) + (0, -0.25) node[vlabel] {$v_{31}$};
\path(b14.south)  + (0, -0.25) node[vlabel] {$v_{33}$};
\path(b15.south)  + (0, -0.25) node[vlabel] {$v_{34}$};
\path(b16l.south) + (0, -0.25) node[vlabel] {$v_{35}$};
\path(b16.south)  + (0, -0.25) node[vlabel] {$v_{37}$};
%
\path(b16.center) + (1.0, 0) node (postdots) {$\cdots$};
\path[arr]
  (b10.west)  edge (predots.east)
  (b11.west)  edge (b10.east)
  (b15.west)  edge (b14.east)
  (postdots.west) edge (b16.east)
  (b16l.north west) edge (b15.south east);
\path[dasharr]
  (b11p.north west) edge (b10.south east)
  (b12.west)  edge (b11.east)
  (b12p.west) edge (b11p.east)
  (b13.west)  edge (b12.east)
  (b13p.west) edge (b12p.east)
  (b14.west)  edge (b13.east)
  (b16.west)  edge (b15.east);
%
\draw[densely dashed, thin]
  ($(b10.center) + (3.4, 0.9)$) -- ($(b10.center) + (3.4, -1.75)$);
\path(b10.center) + (3.4, 1.25) node[note, align=center]
  {attempts allowed\\from height $13$};
\path(b12.north) + (-0.75, 0.5) node[note] (snaplab) {snapshot block};
\path[arr, thin] (snaplab.south) edge (b12.north);
\path(b15.north) + (-0.3, 0.6) node[note, align=center] (attlab)
  {transition\\attempt};
\path[arr, thin] (attlab.south) edge (b15.north);
\path(b16.north) + (0, 0.65) node[note, text width=1.4cm, align=center] (newlab)
  {first block of epoch $3$};
\path[arr, thin] (newlab.south) edge (b16.north);
\path[arr, thin] (newlab.south west) edge[bend right=20] (b16l.north);
\end{tikzpicture}
  \caption{The fork and incoming-committee recovery, reproduced from
  Figure~\ref{fig:examples}(b).}
  \label{fig:appendix-fork}
\end{figure}
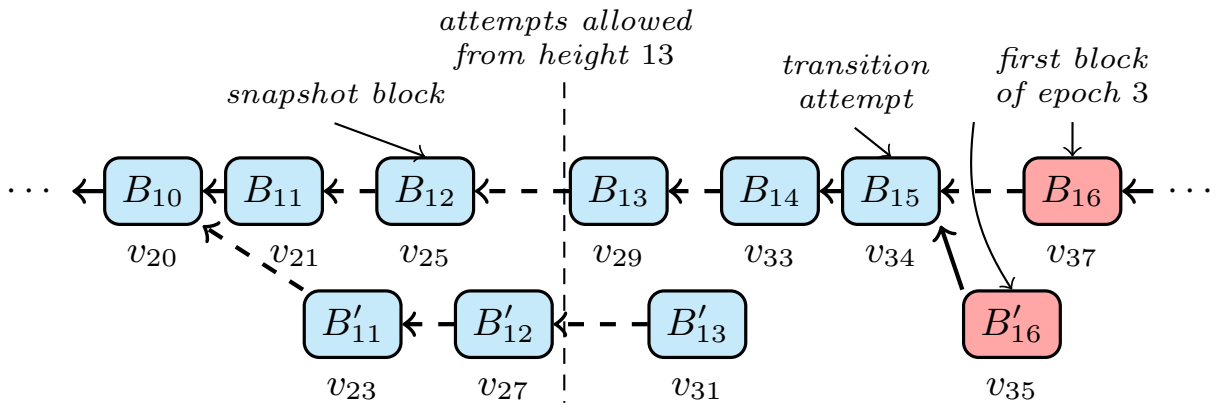
\addtocounter{figure}{-1}

\begin{table}[H]
  \caption{Fork schedule for Figure~\ref{fig:examples}(b). NewView senders and
  their carried QCs are listed in matching order. The parent QC shown
  in each proposal is the greatest received QC. Arrows list the voters
  and their collector; the collector forms the QC in the next view.}
  \label{tab:fork-schedule}
  \centering
  \small
  \setlength{\tabcolsep}{3pt}
  \renewcommand{\arraystretch}{1.18}
  \begin{tabular}{@{}llp{0.43\linewidth}p{0.34\linewidth}@{}}
    \hline
    \textbf{View} & \textbf{Leader} & \textbf{Messages received}
      & \textbf{Proposal / vote delivery} \\
    \hline
    $v_{21}$ & $V_0$ & Votes for $B_{10}$ form $Q_{10}$.
      & $B_{11}$ on $Q_{10}$;\newline
        $V_0,V_1,V_2,V_3\to V_1$. \\[3pt]
    $v_{22}$ & $V_1$ & Votes for $B_{11}$ form $Q_{11}$.
      & Proposal delayed. \\[3pt]
    $v_{23}$ & $V_2$ & NewViews for $v_{22}$ from $V_2,V_3,V_0$;\newline
        carry $Q_{10},Q_{10},Q_{10}$.
      & $B_{11}'$ on $Q_{10}$;\newline
        $V_2,V_3,V_0\to V_3$. \\[3pt]
    $v_{24}$ & $V_3$ & Votes for $B_{11}'$ form $Q_{11}'$.
      & Proposal delayed. \\[3pt]
    $v_{25}$ & $V_0$ & NewViews for $v_{24}$ from $V_1,V_2,V_0$;\newline
        carry $Q_{11},Q_{10},Q_{10}$.
      & $B_{12}$ on $Q_{11}$;\newline
        $V_1,V_2,V_0\to V_1$. \\[3pt]
    $v_{26}$ & $V_1$ & Votes for $B_{12}$ form $Q_{12}$.
      & Proposal delayed. \\[3pt]
    $v_{27}$ & $V_2$ & NewViews for $v_{26}$ from $V_2,V_3,V_0$;\newline
        carry $Q_{11},Q_{11}',Q_{11}$.
      & $B_{12}'$ on $Q_{11}'$;\newline
        $V_2,V_3,V_0\to V_3$. \\[3pt]
    $v_{28}$ & $V_3$ & Votes for $B_{12}'$ form $Q_{12}'$.
      & Proposal delayed. \\[3pt]
    $v_{29}$ & $V_0$ & NewViews for $v_{28}$ from $V_1,V_2,V_0$;\newline
        carry $Q_{12},Q_{11}',Q_{11}'$.
      & $B_{13}$ on $Q_{12}$;\newline
        $V_1,V_2,V_0\to V_1$. \\
    \hline
  \end{tabular}
\end{table}
\end{minipage}
\par\medskip

The fork of Figure~\ref{fig:examples}(b) is produced by message delay
alone. Take four honest validators $V_0,\ldots,V_3$ in epoch $2$,
with $f_2=1$ and quorum size $3$. Assume the round-robin leader
schedule $\leaderfun{2}(v)=V_{(v-1)\bmod 4}$, so the leaders
from $v_{21}$ are $V_0,V_1,V_2,V_3,V_0,\ldots$.
The epoch starts at height $10$ and $\minlen=4$, as in Figure~\ref{fig:examples}.
Write $Q_i=qc(B_i)$ and $Q_i'=qc(B_i')$. In the table,
``$B$ on $Q$'' means $\qcof{\justif{B}}=Q$; recovery proposals
are justified by AggQCs whose greatest QC is $Q$.
The prefix contains $B_{10}$ proposed at $v_{20}$; Table~\ref{tab:fork-schedule}
gives the subsequent deliveries. All these events occur before
$\mathrm{GST}$. Unlisted deliveries are delayed beyond the prefix;
in particular, at each even view, delay the collector's proposal and
any message revealing its new QC until after the next recovery.

\runin{Opening and repeating the fork}
The proposal of $B_{11}$ reveals $Q_{10}$ to all four validators,
but only $V_1$ learns $Q_{11}$. The recovery at $v_{23}$ omits the
NewView of $V_1$ carrying $Q_{11}$; the AggQC produced by the proposer
at $v_{23}$ selects $Q_{10}$ as its highest QC. The AggQC justifies
the proposal of block $B_{11}'$, a sibling of $B_{11}$.
Thereafter, each recovery AggQC omits the NewView from the sole holder
of the most recently formed QC and includes a NewView from the holder
of the other branch's QC. Thus the
proposal of $B_{12}$ at $v_{25}$ is justified by an AggQC whose highest QC is
$Q_{11}$, while $V_3$ holds $Q_{11}'$. At $v_{27}$, the proposal of $B_{12}'$ is
justified by an AggQC whose highest QC is $Q_{11}'$, while $V_1$
holds $Q_{12}$.
Each delivered proposal reveals $\qcof{\justif{B}}$ for its block $B$
to its voters. The QC subsequently formed from their votes for $B$ is
initially known only to the next view's collector.
Repeating the four-view cycle produces proposals for $B_{13}'$ at $v_{31}$ and $B_{14}$
at $v_{33}$.

\runin{Legality and termination of the fork}
Honest validators reach the required views by timing out; each recovery
AggQC contains three freshly sent NewViews for the immediately preceding
view, including the proposer's own.
For each successful proposal, the QC selected by its justification
is at least every voter's stored QC in the source-epoch-and-view order.
The epoch lock therefore passes as well. Each AggQC's NewViews are
authenticated, and it selects their greatest QC. Current
views never decrease, and the strict $\mathit{lastVoted}$ check prevents
voting twice at the same view. The QC holders omitted from a
recovery need not forget or lower their stored QCs.

Every certified block through $B_{14}$ has source and target epoch $2$.
The blocks $B_{13},B_{13}',B_{14}$ are churn blocks: their parent-view
gaps postpone the boundary even though the minimum length has been
reached. The delayed even-view proposals can be transition attempts,
but none gathers a quorum. The finite prefix can be made arbitrarily
long by repeating the cycle before releasing the delayed messages.
Appendix~\ref{app:fork-handoff} continues from $v_{34}$ with the
handoff and recovery of the incoming committee.

\subsection{The handoff of Figure~\ref{fig:examples}(b)}
\label{app:fork-handoff}
Continue the fork of Appendix~\ref{app:fork-prefix} through the
proposal of $B_{14}$ at $v_{33}$. Its votes reach $V_1$, which forms
$Q_{14}$. The two branches have different candidate snapshot blocks,
$B_{12}$ and $B_{12}'$, which may select different incoming committees.
The continuation below follows the branch through $B_{12}$; its
snapshot determines a disjoint incoming committee $\comm{3}=\{N_0,N_1,N_2,N_3\}$ of honest validators,
with $f_3=1$, quorum size $3$, and
$\leaderfun{3}(v)=N_{(v-1)\bmod4}$.
All events below occur before $\mathrm{GST}$; unlisted deliveries
are delayed until after the displayed schedule. In particular, no
old-committee recovery proposal is delivered during this continuation.

\begin{table}[H]
\caption{Handoff and incoming-committee recovery in Figure~\ref{fig:examples}(b).}
\label{tab:fork-handoff}
\centering\small
\setlength{\tabcolsep}{3pt}
\renewcommand{\arraystretch}{1.14}
\begin{tabular}{@{}llp{0.43\linewidth}p{0.34\linewidth}@{}}
\hline
\textbf{View} & \textbf{Leader} & \textbf{Messages received}
  & \textbf{Proposal / vote delivery} \\
\hline
$v_{34}$ & $V_1$ & Votes for $B_{14}$ form $Q_{14}$.
 & Attempt $B_{15}$ on $Q_{14}$; each $V_i\to N_0,\ldots,N_3$. \\[3pt]
$v_{35}$ & $N_2$ & Votes for $B_{15}$ form $Q_{15}$ at every incoming member, activating epoch $3$.
 & $B_{16}'$ on $Q_{15}$;\newline $N_0,N_1,N_2,N_3\to N_3$. \\[3pt]
$v_{36}$ & $N_3$ & Votes for $B_{16}'$ form $Q_{16}'$; only $N_3$ learns it.
 & Proposal $D_{17}$ delayed. \\[3pt]
$v_{37}$ & $N_0$ & NewViews for $v_{36}$ from $N_0,N_1,N_2$, all carrying $Q_{15}$.
 & $B_{16}$ on $Q_{15}$;\newline $N_0,N_1,N_2\to N_1$.\newline $N_3$ refuses to vote. \\[3pt]
$v_{38}$ & $N_1$ & Votes for $B_{16}$ form $Q_{16}$.
 & $B_{17}$ on $Q_{16}$;\newline $N_0,N_1,N_2,N_3\to N_2$. \\[3pt]
$v_{39}$ & $N_2$ & Votes for $B_{17}$ form $Q_{17}$.
 & $B_{18}$ on $Q_{17}$; deliver to all old and incoming members. \\
\hline
\end{tabular}
\end{table}

At $v_{34}$, the parent $B_{14}$ and its child $B_{15}$ have
consecutive views, and the minimum epoch length has been reached.
Thus $B_{15}$ has target epoch $3$, and each old validator sends its
vote to all incoming members $N_0,\ldots,N_3$.
To obtain the recovery NewViews at $v_{37}$, $N_0,N_1,N_2$ first
time out view $35$, sending NewViews carrying $Q_{15}$ to $N_3$,
then time out view $36$ and send NewViews carrying $Q_{15}$ to $N_0$.
Delay $N_3$'s NewView for $36$, which carries $Q_{16}'$.

\runin{Why recovery succeeds}
Boundary fanout makes epoch $3$ operative before the proposal of
$B_{16}'$. That proposal completes the witness
$B_{14}\qclink B_{15}\anylink B_{16}'$ and finalises $B_{12}$ at its
honest recipients. The block $B_{16}'$ is certified; its child
$D_{17}$, proposed at $v_{36}$, carries $Q_{16}'$, but delivery of
$D_{17}$ to the other incoming members is delayed. Only $N_3$ holds that
own-source QC when $N_0$ forms the AggQC justifying $B_{16}$ at $v_{37}$. Its three signers
still hold $Q_{15}$, so epoch locking permits their votes for
$B_{16}$. The two certified first-block candidates have different
views, consistent with per-epoch QC uniqueness.

After $B_{17}$ is delivered, all incoming members hold the own-source
$Q_{16}$. Release the delayed proposal $D_{17}$ and NewViews afterwards:
their lower-view $Q_{16}'$ cannot replace $Q_{16}$, and the stale
proposal $D_{17}$ cannot obtain new honest votes. The witness
$B_{16}\qclink B_{17}\anylink B_{18}$ finalises $B_{16}$.
The proposal of $B_{18}$ carries a QC for the second block of epoch $3$,
so every old member completes its epoch-$2$ instance.
The last two rows extend beyond Figure~\ref{fig:examples}(b).

\subsection{The old-committee retry of Figure~\ref{fig:examples}(c)}
\label{app:old-retry}

\noindent\begin{minipage}{\linewidth}
\setlength{\intextsep}{6pt}
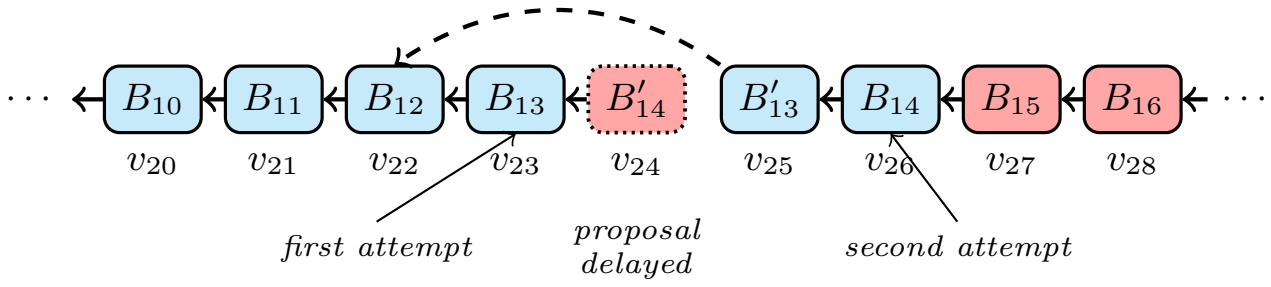
\begin{figure}[H]
  \centering
  \renewcommand{\thefigure}{A.2}
  \renewcommand{\theHfigure}{appendix-repeat-c}
  \begin{tikzpicture}[scale=0.80, every node/.style={transform shape}, font=\small,
  note/.append style={font=\scriptsize\itshape}]
\path(0,0) node (predots) {$\cdots$};
\path(predots.center) + (1.0, 0) node (b10) [block] {$B_{10}$};
\path(b10.center) + (1.0, 0) node (b11) [block] {$B_{11}$};
\path(b11.center) + (1.0, 0) node (b12) [block] {$B_{12}$};
\path(b12.center) + (1.0, 0) node (b13) [block] {$B_{13}$};
\path(b13.center) + (1.0, 0) node (b14l) [blocknew, uncertified] {$B_{14}'$};
\path(b14l.center) + (1.1, 0) node (b13s) [block] {$B_{13}'$};
\path(b13s.center) + (1.0, 0) node (b14s) [block] {$B_{14}$};
\path(b14s.center) + (1.0, 0) node (b15s) [blocknew] {$B_{15}$};
\path(b15s.center) + (1.0, 0) node (b16s) [blocknew] {$B_{16}$};
\path(b16s.center) + (0.95, 0) node (postdots) {$\cdots$};
\path(b10.south) + (0, -0.25) node[vlabel] {$v_{20}$};
\path(b11.south) + (0, -0.25) node[vlabel] {$v_{21}$};
\path(b12.south) + (0, -0.25) node[vlabel] {$v_{22}$};
\path(b13.south) + (0, -0.25) node[vlabel] {$v_{23}$};
\path(b14l.south) + (0, -0.25) node[vlabel] {$v_{24}$};
\path(b13s.south) + (0, -0.25) node[vlabel] {$v_{25}$};
\path(b14s.south) + (0, -0.25) node[vlabel] {$v_{26}$};
\path(b15s.south) + (0, -0.25) node[vlabel] {$v_{27}$};
\path(b16s.south) + (0, -0.25) node[vlabel] {$v_{28}$};
\path[arr]
  (b10.west) edge (predots.east)
  (b11.west) edge (b10.east)
  (b12.west) edge (b11.east)
  (b13.west) edge (b12.east)
  (b14l.west) edge (b13.east)
  (b14s.west) edge (b13s.east)
  (b15s.west) edge (b14s.east)
  (b16s.west) edge (b15s.east)
  (postdots.west) edge (b16s.east);
\path[dasharr]
  (b13s.north west) edge[bend right=35] (b12.north);
\path(b13.south) + (-1.15, -0.95) node[note] (att1lab) {first attempt};
\path[arr, thin] (att1lab.north) edge (b13.south);
\path(b14l.south) + (0, -0.95) node[note, text width=1.9cm, align=center] (lostlab)
  {proposal delayed};
\path(b14s.south) + (0.55, -0.95) node[note] (att2lab) {second attempt};
\path[arr, thin] (att2lab.north) edge (b14s.south);
\end{tikzpicture}
  \caption{The old-committee retry, reproduced from
  Figure~\ref{fig:examples}(c).}
  \label{fig:appendix-retry}
\end{figure}
\addtocounter{figure}{-1}

\begin{table}[H]
\caption{Old-committee retry and handoff in Figure~\ref{fig:examples}(c).}
\label{tab:old-retry}
\centering\small
\setlength{\tabcolsep}{3pt}
\renewcommand{\arraystretch}{1.14}
\begin{tabular}{@{}llp{0.43\linewidth}p{0.34\linewidth}@{}}
\hline
\textbf{View} & \textbf{Leader} & \textbf{Messages received}
  & \textbf{Proposal / vote delivery} \\
\hline
$v_{23}$ & $V_2$ & Votes for $B_{12}$ form $Q_{12}$.
 & Attempt $B_{13}$ on $Q_{12}$; each $V_i\to N_0,\ldots,N_3$, delivered only to $N_3$. \\[3pt]
$v_{24}$ & $N_3$ & Votes for $B_{13}$ form $Q_{13}$, activating epoch $3$ at $N_3$ only.
 & $B_{14}'$ on $Q_{13}$; delivery to others delayed. Its local vote is insufficient. \\[3pt]
$v_{25}$ & $V_0$ & NewViews for $v_{24}$ from $V_0,V_1,V_2$, all carrying $Q_{12}$.
 & Churn $B_{13}'$ on $Q_{12}$;\newline $V_0,V_1,V_2,V_3\to V_1$. \\[3pt]
$v_{26}$ & $V_1$ & Votes for $B_{13}'$ form $Q_{13}'$.
 & Attempt $B_{14}$ on $Q_{13}'$; each $V_i\to N_0,\ldots,N_3$. \\[3pt]
$v_{27}$ & $N_2$ & Votes for $B_{14}$ form $Q_{14}$ at every incoming member, activating or updating epoch $3$.
 & $B_{15}$ on $Q_{14}$;\newline $N_0,N_1,N_2,N_3\to N_3$. \\[3pt]
$v_{28}$ & $N_3$ & Votes for $B_{15}$ form $Q_{15}$.
 & $B_{16}$ on $Q_{15}$;\newline $N_0,N_1,N_2,N_3\to N_0$. \\[3pt]
$v_{29}$ & $N_0$ & Votes for $B_{16}$ form $Q_{16}$.
 & $B_{17}$ on $Q_{16}$; deliver to all old and incoming members. \\
\hline
\end{tabular}
\end{table}
\end{minipage}
\par\medskip

Use the same committees and leader schedules as
Appendix~\ref{app:fork-handoff}. Epoch $2$ starts with $B_{10}$ at
$v_{20}$ and $\minlen=4$. Consecutive children $B_{11},B_{12}$ are
certified at views $21,22$; $V_2$ holds $Q_{12}$ at $v_{23}$.
All events precede $\mathrm{GST}$; unlisted deliveries occur afterwards.

\runin{The first attempt fixes the committee}
At $v_{23}$, $V_2$ proposes transition attempt $B_{13}$ extending
$B_{12}$. Its votes reach only $N_3$, which forms $Q_{13}$ and
proposes $B_{14}'$ at $v_{24}$. This proposal carries $Q_{13}$ and
completes the witness $B_{12}\qclink B_{13}\anylink B_{14}'$,
finalising the snapshot $B_{12}$ at $N_3$. Delivery to every other
validator is delayed, so they need not yet know this finality.
The incoming committee is nevertheless fixed by $B_{12}$;
$B_{14}'$ need not itself be certified for the snapshot to be finalised.

\runin{Recovery and the second attempt}
The old instances never store $Q_{13}$, whose target epoch is $3$,
so their NewViews can still carry $Q_{12}$. Old members time out
view $23$; delay enough of their NewViews to prevent $V_3$ from
forming an AggQC for $23$. They then time out view $24$ and send
NewViews carrying $Q_{12}$ to $V_0$. At $v_{25}$, $V_0$ uses an
AggQC of these NewViews to propose $B_{13}'$, a sibling of $B_{13}$.
It is a churn block because view $25$ is not consecutive to
$B_{12}$'s view $22$.

The votes for $B_{13}'$ reach $V_1$, which forms $Q_{13}'$ and
proposes its child $B_{14}$ at $v_{26}$. The consecutive views
$25,26$ and the minimum epoch length make $B_{14}$ the second
transition attempt. Both $B_{13}$ and $B_{14}$ extend the same snapshot $B_{12}$
and therefore select the same committee $\comm{3}$: the old
committee's retry does not choose a different successor committee.
Each old validator sends its vote for $B_{14}$ to every incoming
member. Each recipient forms $Q_{14}$ and activates or updates its
epoch-$3$ instance at view $27$, where $N_2$ proposes $B_{15}$.

\runin{Why the incoming committee can resume}
Until $Q_{14}$ for retry attempt $B_{14}$ arrives, $N_3$ holds only
the cross-epoch $Q_{13}$;
its isolated vote for $B_{14}'$ produces no own-source QC.
Keep its timer from advancing past view $27$ before $Q_{14}$ arrives.
It can therefore update to $Q_{14}$ and vote for $B_{15}$ without
violating epoch locking or the once-per-view voting check.
The proposal of $B_{15}$ finalises $B_{12}$ through the witness
$B_{13}'\qclink B_{14}\anylink B_{15}$.

Once $B_{16}$ discloses $Q_{15}$, delayed votes for $B_{13}$ cannot
lower any incoming member's $\highqc{3}$, and the delayed proposal
of $B_{14}'$ cannot obtain honest votes. Finally, $B_{17}$, beyond
Figure~\ref{fig:examples}(c), carries the stop certificate, causing every
old member to complete its epoch-$2$ instance, and completes
$B_{15}\qclink B_{16}\anylink B_{17}$.

\subsection{\shepherdchange{The fast path of Figure~\ref{fig:examples}(a)}}
\label{app:fast-path}
In run (a) every proposal succeeds: $B_{13}$, extending $B_{12}$ at
the consecutive view past the minimum length, is the earliest possible
attempt; its votes reach the epoch-$3$ collector of view $24$, which
forms the boundary witness that finalises $B_{12}$ and settles the committee for epoch $3$. 
The collector then bootstraps epoch $3$ by proposing $B_{14}$. The QC for the later block $B_{15}$, 
included in the justification of $B_{16}$,
fires the stop condition that completes epoch $2$. The votes for
$B_{13}$ also reach every other incoming member in parallel; the successful
handoff adds no communication round or pipeline drain.

\clearpage
\flushbottom

\clearpage
\section{Lifting the rules}\label{sec:ablations}

\section{Proof of Safety}
\label{app:safety}

Throughout, fix an execution; all statements quantify over its finite
prefixes. For a coherent epoch $e$, we write $\comm{e}$ for the common
value of $\commfun(\rho_B, e)$ over the valid blocks $B$ with
$\src{B} = e$, and, for a block $B$ of epoch $e$,
$\mathsf{rel}(B) = \heightof{B} - \estart{B}$ for its relative
height. An ancestor may be the block itself. We use three consequences
of validity and the tag rules. First, every proper ancestor of a valid
block is certified, apart from the trusted genesis block. Second,
source epochs along a branch increase only by one, across a transition
attempt. Thus a valid block of source epoch greater than $e$ has a
certified attempt from $e$ in its ancestry. Third, blocks of the same
source epoch on one branch have the same epoch-start tag; their relative
heights therefore increase by one along each parent edge. These facts
follow by traversing the finite parent chain to genesis. In particular,
relative heights on different branches need not use the same start height.

\propqcuniqueness*

\begin{proof}
If either certificate is the trusted genesis QC, validity identifies
its block with genesis: every other valid block has a strictly greater
view. Otherwise both certificates are formed from votes.
Write $v \triangleq \viewof{qc_1} = \viewof{qc_2}$. Both QCs aggregate
quorums of the same committee $\comm{e}$ at the same view $v$. Any two
quorums of $2f_e + 1$ members of $\comm{e}$ intersect in at least
$f_e + 1$ validators, of which at least one is honest, and an honest
validator votes at most once per epoch and view. Therefore the two quorums cannot
certify two different blocks at the same epoch and view, as required.
\end{proof}

\begin{lemma}[Own-source parent monotonicity]
\label{lem:parent-monotonicity}
Suppose epoch $e$ is coherent. Let $B_1,B_2$ be certified blocks with
source epoch $e$ and $\viewof{B_1}<\viewof{B_2}$. Write
$q_1=\qcof{\justif{B_1}}$ and $q_2=\qcof{\justif{B_2}}$.
If $\sourceEpoch{q_1}=e$, then $\sourceEpoch{q_2}=e$ and
$q_1\qcle q_2$.
\end{lemma}

\begin{proof}
The two voting quorums intersect in an honest validator $V$. Its vote
for $B_1$ precedes its vote for $B_2$, since honest views only increase.
After voting for $B_1$, it retains $\highqc{e}_V\qcge q_1$.
Epoch locking at its vote for $B_2$ gives
$\sourceEpoch{q_2}\geq e$; eligibility for epoch $e$ gives the reverse
inequality, hence equality. It remains to compare views.

If $B_2$ is QC-justified, then
$\viewof{q_2}=\viewof{B_2}-1\geq\viewof{B_1}>\viewof{q_1}$.
Otherwise, $B_2$ carries an AggQC of NewViews for the expired view
$\viewof{B_2}-1$. Its selected parent has source epoch $e$, as just
proved, so coherence identifies the AggQC's committee with
$\comm{e}$. Intersect its quorum of NewView senders with $B_1$'s voting quorum and
choose an honest common member $U$. This member sent its NewView
\emph{after} voting for $B_1$: sending it earlier would advance its
current view to $\viewof{B_2}>\viewof{B_1}$, forbidding that vote.
Its NewView therefore carries a QC $\qcge q_1$. The AggQC selects
the greatest QC under $\qcle$, giving $q_2\qcge q_1$. This argument orders
voting and sending NewViews; it requires no assumption about when QCs are formed
or disclosed.
\end{proof}

\begin{lemma}[Extension of a branch, one step]
\label{lem:extension-step}
Suppose epoch $e$ is coherent, and let $B\qclink B'$ with
$\src{B}=\src{B'}=e$ and $B'$ certified. The certified source-$e$
block $B''$ of least view greater than $\viewof{B'}$, if one exists,
has $\parentof{B''}\in\{B,B'\}$.
\end{lemma}

\begin{proof}
Apply Lemma~\ref{lem:parent-monotonicity} to $B'$ and $B''$.
The selected QC of $B''$ has source epoch $e$ and view at least
$\viewof{B}=\viewof{B'}-1$, and strictly below $\viewof{B''}$.
By the minimality of $\viewof{B''}$, only the views of $B$ and $B'$
are possible. Proposition~\ref{prop:qc-uniqueness} identifies the selected parent
as one of those two blocks.
\end{proof}

\begin{lemma}
\label{lem:extension}
Suppose epoch $e$ is coherent, and let $B \qclink B'$ with
$\src{B} = \src{B'} = e$ and $B'$ certified at view $v$. Then every
certified block with source epoch $e$ and view greater than $v$ has $B$
as an ancestor.
\end{lemma}

\begin{proof}
If $B$ is genesis, every valid block descends from it. Otherwise put
$v=\viewof{B'}$ and use strong induction on $w>v$. Fix a certified
source-$e$ block $D$ with $\viewof{D}=w$, and suppose the claim holds
at every view in $(v,w)$. Set $q=\qcof{\justif{D}}$ and
$P=\blockof{q}=\parentof{D}$. Lemma~\ref{lem:parent-monotonicity}
and validity give
\[
  \sourceEpoch{q}=e,\qquad v-1\leq\viewof{P}<w.
\]
The parent cannot be genesis, whose view is smaller than that of the
non-genesis block $B$. Hence $P$ is certified, and there are three cases.
\begin{enumerate}
\item If $\viewof{P}=v-1=\viewof{B}$, QC uniqueness gives $P=B$.
\item If $\viewof{P}=v$, QC uniqueness gives $P=B'$, whose parent is $B$.
\item If $v<\viewof{P}<w$, the induction hypothesis gives that $P$
descends from $B$.
\end{enumerate}
In every case, $D$ extends a descendant of $B$, proving the claim.
\end{proof}

\begin{lemma}
\label{lem:attempt-agreement}
Suppose epoch $e$ is coherent, let $B^*$ be a certified transition
attempt from epoch $e$ of earliest view, and let
$P^* = \parentof{B^*}$. Then every certified transition attempt from
epoch $e$ has $P^*$ as an ancestor, and every valid block with source
epoch $e+1$ has $P^*$ as an ancestor.
\end{lemma}

\begin{proof}
A transition attempt extends its parent at the consecutive view by
rule~\eqref{eq:target}. Its relative height is at least $\minlen-1\geq2$,
so it is not its epoch's first block. Its parent therefore has the same
source epoch and epoch-start tag. Hence $P^* \qclink B^*$ with
$\src{P^*} = \src{B^*} = e$, and $B^*$ is certified, say at view $v^*$. Let
$B'$ be any certified transition attempt from epoch $e$. If
$\viewof{B'} = v^*$ then $B' = B^*$ by Proposition~\ref{prop:qc-uniqueness}. Otherwise
$\viewof{B'} > v^*$ by minimality, and Lemma~\ref{lem:extension} applies:
$B'$ has $P^*$ as an ancestor. Now fix a valid source-$(e+1)$ block $D$.
Let $F$ be the first source-$(e+1)$ block on its chain, and set
$A=\parentof{F}$. The source rule gives $\tgt{A}=e+1$ and
$\src{A}=e$, so $A$ is an attempt. The justification of $F$ certifies
$A$. The first part gives that $A$ descends from $P^*$, and therefore
so do $F$ and $D$.
\end{proof}

\begin{lemma}
\label{lem:bridge}
If epoch $e$ is coherent, then epoch $e+1$ is coherent, for every
$e + 1 \geq 1$.
\end{lemma}

\begin{proof}
If there is no valid source-$(e+1)$ block, coherence holds vacuously.
Otherwise any such block has a certified attempt from $e$ in its
ancestry. The nonempty set of certified attempt views has a least element;
choose an attempt $B^*$ at that view and put $P^*=\parentof{B^*}$.
Now let $B_1,B_2$ be any valid source-$(e+1)$ blocks, on branches
$\rho_1,\rho_2$. Lemma~\ref{lem:attempt-agreement} puts
$P^*$ on both branches, which therefore agree on all heights up to $\heightof{P^*}$; moreover both
branches assign epoch $e$ the same start height $s_e$ (recorded by
the tags along the common prefix). The snapshot block of epoch $e$ sits
at height $s_e + \minlen - 2 \leq \heightof{P^*}$ (rule~\eqref{eq:target}),
and therefore
within the common prefix. Let $\pi$ be the common prefix of $\rho_1$
and $\rho_2$ up to height $\heightof{P^*}$: it contains the snapshot
block of epoch $e$, so $\commfun(\pi, e+1)$ is defined, and each
$\rho_i$ extends $\pi$; by Definition~\ref{def:gamma},
$\commfun(\rho_i, e+1) = \commfun(\pi, e+1)$, and the two values
coincide, as required.
\end{proof}

\Needspace{10\baselineskip}
\propladder*

\begin{proof}
All statements are proved simultaneously by induction on $e$.
Epoch $0$ is coherent by construction, and an epoch with no valid
source-$e$ block is coherent vacuously. Given item~\eqref{it:coherent},
Proposition~\ref{prop:qc-uniqueness} supplies QC uniqueness within epoch
$e$. This is a prerequisite for the proofs of
Lemmas~\ref{lem:extension} and~\ref{lem:attempt-agreement}, which give
items~\eqref{it:extension}--\eqref{it:agreement}.
Lemma~\ref{lem:bridge} then gives coherence of epoch $e+1$.
All quorum intersections in these proofs take place within the already
coherent epoch $e$, so the induction is well founded.
\end{proof}

\begin{proposition}
\label{prop:snapshot-finality}
Suppose epoch $e$ is coherent.
\begin{enumerate}
\item If an attempt $B$ from epoch $e$ is certified, every certified
source-$e$ block at a view above $\viewof{B}$, and every valid block of a
later source epoch, descends from the snapshot on $B$'s branch.
Any observer of a valid block
extending the attempt directly finalises the snapshot, through the
truncation of the witness formed by the QCs of the attempt
and of its parent.
\item If any block with source epoch $e+1$ is finalised, then the
snapshot block of epoch $e$ on its branch is finalised.
\end{enumerate}
\end{proposition}

\begin{proof}
(1) Put $P=\parentof{B}$. Rule~\eqref{eq:target} and
$\minlen\geq3$ give
\[
 \begin{gathered}
 P\qclink B,\qquad \src{P}=\src{B}=e,\\
 \estart{P}=\estart{B},\qquad \mathsf{rel}(P)\geq\minlen-2.
 \end{gathered}
\]
Let $S$ be the ancestor of $P$ at relative height $\minlen-2$.
Lemma~\ref{lem:extension} makes every certified source-$e$ block of view
above $\viewof{B}$ a descendant of $P$, and hence of $S$.

For the later-epoch claim, choose a least-view certified attempt $B^*$
from $e$ and set $P^*=\parentof{B^*}$. Such an attempt exists because
$B$ is one. By Lemma~\ref{lem:attempt-agreement}, $P^*$ is an ancestor
of $B$. Since $P^*$ has source epoch $e$, its start tag agrees with
that of $B$, and $\mathsf{rel}(P^*)\geq\minlen-2$. Thus its snapshot
ancestor is exactly $S$. If $D$ has source epoch $e'>e$, its chain
contains a first source-$(e+1)$ block $F$. Lemma~\ref{lem:attempt-agreement}
makes $P^*$ an ancestor of $F$, so $S$ is an ancestor of $F$ and of $D$.
This also proves that every certified attempt from $e$ has snapshot $S$.

Finally, observing a valid child $D$ of $B$ supplies the QC for $B$
and its certified ancestry, including the QC for $P$. These form
$P\qclink B\anylink D$. Its truncation target has relative height
\[
 \min\bigl(\mathsf{rel}(P),\minlen-2\bigr)=\minlen-2,
\]
so the observer directly finalises $S$.

(2) A finalised source-$(e+1)$ block $D$ is valid and has a certified
attempt from $e$ in its ancestry. Applying part~(1) to that attempt
identifies its snapshot $S$ as an ancestor of $D$. By definition of
finality, $D$ is an ancestor of some directly finalised block $D'$,
possibly itself. Therefore $S$ is also an ancestor of $D'$ and is finalised.
\end{proof}

\begin{remark}
\label{rem:gamma-tight}
The snapshot block's placement at relative height $\minlen - 2$
(\S\ref{sec:protocol}) is the highest sound choice: one height up, at
relative height $\minlen - 1$, both guarantees fail at once. After a delayed transition attempt, that height hosts the first attempt $B^*$ on
one branch and its churn sibling on another (Appendix~\ref{app:ablation-a}), so the
branches differ at that height and Lemma~\ref{lem:attempt-agreement} no
longer identifies a common block at that height; and a valid child of the attempt supplies a two-chain that
finalises only the block at relative height $\minlen-2$, so Proposition~\ref{prop:snapshot-finality} fails as
well. A $\commfun$ discriminating on that height may assign two attempt
branches different committees, and with disjoint committees the two
branches can certify and finalise conflicting blocks independently:
coherence is lost, so Proposition~\ref{prop:qc-uniqueness} no longer
guarantees QC uniqueness.
\end{remark}

\thmsafety*

\begin{proof}
Assume for contradiction that $B$ and $B'$ are directly finalised and
conflict. Neither can be genesis, which is an ancestor of every valid block. By Proposition~\ref{prop:mixed-source-finality}, we may choose
same-source witnesses for both targets, even if mixed-source witnesses
are admitted. Under the truncation rule, $B$ is the target of a witness
$B_1 \qclink B_1' \anylink \cdot$: either $B = B_1$, or $B$ is the ancestor
of $B_1$ at relative height $\minlen - 2$; in both cases
$\src{B} = \src{B_1}$, and $B_1'$ is certified at view $\viewof{B_1} + 1$
with $\src{B_1'} = \src{B_1}$.
Similarly $B'$ is the target of a witness
$B_2 \qclink B_2' \anylink \cdot$ with $\src{B_2} = \src{B'}$. Both
source epochs are coherent by Proposition~\ref{prop:ladder}\eqref{it:coherent}. We
distinguish two exhaustive cases.

\emph{Case 1: $\src{B} = \src{B'} = e$.} Without loss of generality
$\viewof{B_1'} \leq \viewof{B_2'}$. If the views are equal, then
$B_1' = B_2'$ by Proposition~\ref{prop:qc-uniqueness}, so $B_1 = B_2$ and $B = B'$,
both the target of the same witness: a contradiction. Otherwise apply
Lemma~\ref{lem:extension} to $B_1 \qclink B_1'$: the certified block
$B_2'$, at a view above $\viewof{B_1'}$, has $B_1$ as an ancestor. Then
$B$, an ancestor of $B_1$, and $B'$, an ancestor of
$B_2 = \parentof{B_2'}$, are both ancestors of $B_2'$, and two
ancestors of one block are chain-comparable: a contradiction.

\emph{Case 2: $\src{B} = e \neq e' = \src{B'}$; without loss of
generality $e < e'$.} Since $\src{B_2} = e' > e$, the certified
ancestry of $B_2$ contains a block with source epoch $e$ and target
epoch $e+1$: a certified transition attempt $B_3$ from epoch $e$. By
rule~\eqref{eq:target}, $B_3$ extends its parent $P$ at the consecutive
view, with $\src{P} = \src{B_3} = e$ and
$\mathsf{rel}(P) \geq \minlen - 2$. We compare the views of the
certified blocks $B_1'$ and $B_3$ of epoch $e$. If
$\viewof{B_1'} = \viewof{B_3}$, then $B_1' = B_3$
(Proposition~\ref{prop:qc-uniqueness}) and $B_1 = P$. If
$\viewof{B_1'} < \viewof{B_3}$, then Lemma~\ref{lem:extension} applied to
$B_1 \qclink B_1'$ gives that $B_3$ has $B_1$ as an ancestor. In both cases
$B$ is an ancestor of $B_3$, hence of $B_2$, and $B$ and $B'$ are two
ancestors of $B_2$: a contradiction. If $\viewof{B_1'} > \viewof{B_3}$,
then Lemma~\ref{lem:extension} applied to $P \qclink B_3$ gives that
$B_1'$ has $P$ as an ancestor. Both $B$ and $P$ are ancestors of
$B_1'$, so they are comparable. They have the same source epoch $e$;
the tag rules on this common branch give $\estart{B}=\estart{P}$.
Truncation and the attempt-height rule yield
\[
 \mathsf{rel}(B)\leq\minlen-2\leq\mathsf{rel}(P),
 \qquad \heightof{B}\leq\heightof{P}.
\]
Consequently $B$ is an ancestor of $P$, hence of $B_3$ and $B_2$.
Again $B$ and $B'$ are ancestors of one block, a contradiction.
\end{proof}

\begin{lemma}[Certified relative-height monotonicity]
\label{lem:relative-height-monotonicity}
In a coherent epoch $e$, certified blocks $A,D$ with
$\src{A}=\src{D}=e$ and $\viewof{A}\leq\viewof{D}$ satisfy
$\mathsf{rel}(A)\leq\mathsf{rel}(D)$.
\end{lemma}
\begin{proof}
Equal views give $A=D$ by QC uniqueness. For strict inequality, use
strong induction on $\viewof{D}$. If $A$ is genesis or the first block
of its epoch on its branch, then $\mathsf{rel}(A)=0$ and the claim holds.
Otherwise put $P_A=\parentof{A}$ and $P_D=\parentof{D}$.
The parent of $A$ has source epoch $e$, so
Lemma~\ref{lem:parent-monotonicity} gives
\[
 \src{P_A}=\src{P_D}=e,\qquad
 \viewof{P_A}\leq\viewof{P_D}<\viewof{D}.
\]
If $P_A$ is genesis, its relative height is zero. Otherwise $P_D$
cannot be genesis, whose view is smaller than that of $P_A$; both
parents are certified. Equal parent views give $P_A=P_D$ by QC
uniqueness. Unequal parent views permit the induction hypothesis,
since $\viewof{P_D}<\viewof{D}$. Thus in every case
$\mathsf{rel}(P_A)\leq\mathsf{rel}(P_D)$. Each same-source parent
edge preserves the start tag and increases height by one, so
\[
 \mathsf{rel}(A)=\mathsf{rel}(P_A)+1
 \leq\mathsf{rel}(P_D)+1=\mathsf{rel}(D).
\]
This compares relative heights; it does not assume equal epoch-start
heights on different branches.
\end{proof}

\clearpage
\section{Proof of Liveness}
\label{app:liveness}

\runin{\shepherdchange{Proof intuition}}
We prove liveness using per-epoch FHS progress,
boundary fanout (Algorithm~\ref{alg:overlay}) and reliable proposal
broadcast.

Assumption~\ref{ass:sync} provides the synchronisation and leader
fairness needed for per-committee FHS progress~\cite{fasthotstuff}.
Boundary fanout activates every honest incoming member independently
of leader rotation. With only the next leader collecting, every
attempt can instead reach a Byzantine collector
(\appendixref{app:ablation-g}).

We argue two claims: epoch $e+1$ eventually becomes operative or
has been superseded by epoch $e+2$, and the stop condition permits
epoch $e$ to complete without preventing successor progress.

For the first claim, note that after
$\mathrm{GST}$, an operative epoch $e$ keeps certifying blocks, and two
consecutive honest leaders produce a transition attempt supported by a
quorum of votes; every honest voter sends its vote to every member of
the \emph{next} committee, which forms its QC. If the transition attempt fails, the old committee
will retry with a new transition attempt, since its AggQCs carry only
QCs eligible for epoch $e$.
By boundary fanout, every honest member of $\comm{e+1}$ receives
$2f_e+1$ honest votes for a timely transition attempt and forms and
processes its QC. This justifies a first block of epoch $e+1$,
whose proposal finalises epoch $e$ up to the snapshot. Reliable broadcast of proposals also
spreads their carried QCs to all honest members, including those
whose instances have not started, and block production resumes
through an AggQC.

The second argument shows why the instance of epoch $e$ can be
completed upon seeing a QC for the \emph{second} block of
epoch $e+1$: a quorum of $\comm{e+1}$ voted for that block and validated
its justification, an intra-epoch QC of epoch $e+1$, so
$f_{e+1}+1$ honest members hold one QC with source epoch $e+1$; by epoch locking, any first-block candidate the old committee
produces from this point on is refused by them, and stalls at
$2f_{e+1}$ votes. The old committee can no longer affect epoch $e+1$,
and its instance can be completed.\looseness=-1

\runin{\shepherdchange{Detailed proof}}
\shepherdchange{We formalise these two arguments as}
Propositions~\ref{prop:successor-start} and~\ref{prop:old-epoch-completion},
respectively, and then derive Theorem~\ref{thm:liveness}.

Throughout, each committee $\comm{e}$ has $n_e=3f_e+1$ members,
at most $f_e$ of them Byzantine, as in \S\ref{sec:model};
epoch coherence and snapshot agreement follow from
Proposition~\ref{prop:ladder}. We use the per-epoch FHS progress
argument under Assumption~\ref{ass:sync}. Reliable broadcast applies
only to proposals, as specified in \S\ref{sec:model}: a QC received
through a NewView or formed locally is processed by the overlay,
but is not itself reliably broadcast. For an instance of epoch $e$,
an \emph{own-source QC} has source epoch $e$; a \emph{stop certificate}
is a QC certifying the second or a later block of epoch $e+1$.

\runin{Synchroniser interface}
We make precise the synchroniser guarantees used under
Assumption~\ref{ass:sync}. They apply separately to each operative
committee. The common event handler of Algorithm~\ref{alg:fhs}
performs \emph{QC-driven catch-up}: after updating $\highqc{e}$,
an $\Active$ instance sets
\[
  \mathit{curView}[e]\coloneqq
  \max\bigl(\mathit{curView}[e],\viewof{\highqc{e}}+1\bigr)
\]
before further actions of that instance. This includes increases
through $\mathsf{Update}(qc)$ from individual NewViews, independently
of AggQC formation. The same inequality holds at activation.

\begin{definition}[Timely recovery opportunity]
\label{def:timely-recovery}
Fix an operative epoch $e$, a time $T\geq\mathrm{GST}$, and
consecutive views $v,v+1$ whose leaders in $\comm{e}$ are honest.
We call $(T,v)$ a \emph{timely recovery opportunity} when the
following conditions hold:
\begin{enumerate}
\item every honest member sends a NewView for $v-1$ after $T$;
all these NewViews, including the leader's own, are processed by
the leader of $v$ before it leaves view $v$;
\item the proposal of that leader, if it sends one, is processed
by every honest member before that member leaves view $v$;
\item if the proposed block is a churn block, every honest vote it generates
is processed by the leader of $v+1$ before it leaves view $v+1$
and before any honest member sends a NewView for $v$. The proposal
of the leader of $v+1$, if it sends one, is processed by every
honest member before that member leaves view $v+1$.
\end{enumerate}
Here an instance \emph{leaves view $w$} when its current view
becomes greater than $w$, or it becomes $\Completed$. A proposal
already sent by either leader is subject to the same delivery
condition as one sent after the NewViews or votes arrive.
\end{definition}

The timing conditions constrain messages actually sent; acceptance
and certification are established below. In particular, the
definition permits either leader to have already proposed in its view.
The execution-level recurrence required by Assumption~\ref{ass:sync}
is that, if every honest instance of an operative epoch remains
$\Active$, then
\[
  \forall T\geq\mathrm{GST}\;\exists v:
  \quad (T,v)\text{ is a timely recovery opportunity}.
\]
Certificate-driven jumps are permitted; these opportunities must
occur in views actually visited by the honest members. Thus timer
resets and jumps cannot indefinitely prevent the required honest
leaders from acting. This contract leaves the timer implementation
abstract and permits different base timeouts in different epochs.

\begin{lemma}[Compatibility of views and certificates]
\label{lem:sync-view-compatibility}
At every honest $\Active$ instance,
$\mathit{curView}[e]\geq\viewof{\highqc{e}}+1$.
Consequently, an honest NewView reporting view $v$ carries a QC
whose view is less than $v$. Moreover, every proposal $B$ emitted
by an honest leader on a QC or AggQC event satisfies
$\viewof{B}>\viewof{\qcof{\justif{B}}}$.
\end{lemma}
\begin{proof}
Activation establishes the inequality. The common event handler re-establishes it after each QC update.
Timeouts only increase the current view. A proposal or vote sets the
current view to a value no smaller than that of the common handler,
by its guard. Thus each possible state change preserves the inequality. On timeout, the validator sends a NewView carrying its current view
and stored QC before advancing, proving the NewView claim.

For a proposal-triggering event $j$, put $qc=\qcof{j}$.
The overlay's source-epoch filter ensures that, after the common
QC update, $qc$ and $\highqc{e}$ have the same source epoch.
The QC order therefore gives
$\viewof{qc}\leq\viewof{\highqc{e}}$. The proposal handler's
current-view guard yields
\[
  \viewof{B}=\viewof{j}+1
  \geq\mathit{curView}[e]
  \geq\viewof{\highqc{e}}+1
  >\viewof{qc}.
\]
This also covers an AggQC containing a NewView from a Byzantine validator: if its
selected QC advances the instance beyond the authorised proposal
view, the current-view guard prevents that proposal.
\end{proof}

\begin{lemma}[Recovery proposals after source stabilisation]
\label{lem:sync-recovery-proposal}
Suppose epoch $e$ becomes operative and every honest instance
subsequently remains $\Active$. There is a time $T_e$ such that,
in every timely recovery opportunity $(T,v)$ with $T\geq T_e$,
the leader of $v$ proposes a block and every honest member of
$\comm{e}$ votes for it.
\end{lemma}
\begin{proof}
Let $H_e$ be the set of honest members of $\comm{e}$. For $V\in H_e$,
write $q_V(t)$ for its stored QC at time $t$, and put
$\sigma_V(t)=\sourceEpoch{q_V(t)}$.
Eligibility gives $\sigma_V(t)\in\{e-1,e\}$, or $\{0\}$ if $e=0$.
The source component is monotone, so each $\sigma_V$ changes at most
once. Since $H_e$ is finite, there exists a finite time $T_e$ after
operativity and $\mathrm{GST}$ such that every $\sigma_V$ is constant
for $t\geq T_e$. Denote its eventual value by $\sigma_V$.

Consider a timely opportunity after $T_e$. The QC carried by each honest member's NewView is processed by the
leader through $\mathsf{Update}(qc)$.
Consequently the source epoch of the leader's $\highqc{e}$ is at
least that of every honest member's $\highqc{e}$. Writing $L$ for the
leader, we obtain
\[
  \sigma_L=\max_{V\in H_e}\sigma_V.
\]
The leader sends its own NewView for $v-1$ after $T_e$. It cannot
have proposed in $v$ before that send: proposing would advance its
current view to $v$, preventing a later timeout of $v-1$.
Hence the displayed equality holds whenever it proposes in $v$.

If the leader has not yet proposed, its aggregator reconsiders aggregation
whenever another valid NewView for $v-1$ arrives. Once it holds messages
from at least $2f_e+1$ distinct members of $\comm{e}$, it forms an AggQC
from the $2f_e+1$ messages with greatest carried QCs under $\qcle$,
subject to using distinct senders (ties may be broken arbitrarily). Discarding an earlier AggQC does not
mark the view as proposed, so it does not prevent this step.

By timely delivery, a quorum and the leader's own NewView become
available before the leader leaves $v$. The aggregate formed when
both are available selects a QC at least as great as the one carried
by the leader's NewView, even if that message is not itself selected.
Thus, unless the leader has already proposed, it processes an AggQC
selecting a
QC with source epoch at least $\sigma_L$. It cannot select a higher
source: processing that constituent NewView would increase $\sigma_L$
after $T_e$. Its selected source is therefore exactly $\sigma_L$,
and the source-epoch filter admits the AggQC. Its view is $v-1$;
processing it before leaving $v$ ensures $\mathit{curView}[e]\leq v$,
so the proposal guard $v\geq\mathit{curView}[e]$ holds. If the leader
has not already proposed, it therefore does so. If it has, consider that same earlier proposal. In both
cases the source-epoch filter ensures that its selected QC has
the source epoch of the leader's $\highqc{e}$, which satisfies every honest
member's epoch lock. Lemma~\ref{lem:sync-view-compatibility}
supplies the strict parent-view check; the honest construction
supplies the justification and tag checks.

At delivery each recipient has current view at most $v$. The carried
QC has view below $v$, and the source comparison just proved prevents
an epoch-lock failure. Updating its stored QC therefore leaves its
current view at most $v$, so the proposal passes the current-view check.
If a recipient has already voted in $v$, it voted for this block,
since the honest leader proposes at most once. Otherwise
$\mathit{lastVoted}<v$, and it votes on processing the proposal.
Thus every honest member sends its vote.
\end{proof}

\runin{First argument: progress of the successor epoch}

\begin{lemma}[Activation through a proposal]
\label{lem:proposal-activation}
Let $B$ be a valid proposal with $\src{B}=e$, received by an honest
member of $\comm{e}$. Then epoch $e$ eventually becomes operative or
is superseded.
\end{lemma}
\begin{proof}
The QC carried by the proposal is eligible for epoch $e$:
\[
  qc=\qcof{\justif{B}}, \qquad \targetEpoch{qc}=e.
\]
Reliable broadcast eventually delivers $B$, with its justification,
to every honest member of $\comm{e}$. Readiness ensures that these
members receive the proposal even if their instance $I[e]$ has not
started.

Fix an honest recipient $V$. If $I[e]$ is $\NotStarted$, the overlay
creates an $\Active$ instance with $\highqc{e}=qc$. If it is already
$\Active$, the instance remains active and its stored QC becomes
$\qcge qc$. This processing precedes the proposal's current-view
and voting checks, so activation does not require $V$ to vote for
$B$. The remaining case is $I[e]=\Completed$, whose stop certificate
witnesses that epoch $e$ is superseded.

The committee has finitely many honest members. Let $T$ be a time
by which every one has received $B$. If any honest instance has
completed by $T$, supersession follows from its stop certificate.
Otherwise all honest instances are $\Active$ at $T$, which is exactly
operativity.
\end{proof}

\begin{lemma}[Boundary activation]
\label{lem:boundary-activation}
Let $B$ be a valid transition attempt from epoch $e$ to $e+1$.
If at least $2f_e+1$ honest members of $\comm{e}$ send votes for
$B$ after $\mathrm{GST}$, then $B$ is eventually certified and
epoch $e+1$ eventually becomes operative or is superseded.
\end{lemma}
\begin{proof}
Choose $2f_e+1$ such voters. Algorithm~\ref{alg:overlay} sends each
of their votes to every member of the committee $\comm{e+1}$
determined by $B$'s branch. The quorum threshold is that of the
source committee, even when the incoming committee has a different
size.

Fix an honest incoming member $V$. Authenticated delivery after
$\mathrm{GST}$ eventually supplies all $2f_e+1$ votes to $V$.
The aggregator buffers them before activation and verifies that
they are distinct votes for $B$ from members of $\comm{e}$.
It therefore forms a valid QC $qc$ for $B$ and forwards it to the
overlay, independently of whether $V$ is the next leader.
Since $\targetEpoch{qc}=e+1$, processing $qc$ activates $I[e+1]$
if needed, unless that instance is already $\Completed$.

Thus $B$ is certified, and every honest incoming member eventually
processes an eligible QC or has completed its instance. As in
Lemma~\ref{lem:proposal-activation}, finiteness gives a common time
by which either every honest instance is $\Active$, or some stop
certificate witnesses supersession.
\end{proof}

\Needspace{12\baselineskip}
\begin{lemma}[Certified successor progress]
\label{lem:certified-successor-progress}
If a block with source epoch $e+1$ is certified, then:
\begin{enumerate}
\item epoch $e+1$ eventually becomes operative or is superseded;
\item the common snapshot of the certified attempts from epoch $e$
is finalised, together with all its ancestors, and the two-chain that finalises it
is eventually delivered to every honest validator following
the chain.
\end{enumerate}
In particular, both conclusions hold if an honest member of
$\comm{e}$ completes its epoch-$e$ instance.
\end{lemma}
\begin{proof}
Let $B''$ be a certified block with source epoch $e+1$, and let
$B'$ be the first block of that epoch on its chain. The block $B'$
is certified: either it equals $B''$, or it is an ancestor of a
valid block. Its parent $B=\parentof{B'}$ is a certified attempt
from epoch $e$ to $e+1$.

The QC for $B'$ contains $2f_{e+1}+1$ votes, of which at least
$f_{e+1}+1$ are honest. Each honest vote followed receipt and
processing of the valid proposal for $B'$. Consequently
Lemma~\ref{lem:proposal-activation} gives item~(1).

For item~(2), set $P=\parentof{B}$. Since $B$ is an attempt,
$P\qclink B$, and the proposal $B'$ supplies the witness
$P\qclink B\anylink B'$. Proposition~\ref{prop:snapshot-finality}(1)
identifies its truncated target as the snapshot on $B$'s chain.
An honest voter for $B'$ processed this witness before voting, so
that snapshot is finalised. Finality includes its ancestors.
Proposition~\ref{prop:ladder}\eqref{it:agreement} identifies this
snapshot with that of every other certified attempt from epoch $e$.
Reliable broadcast delivers $B'$ and its justification to every
honest validator following the chain, disseminating the witness.

Finally, an honest member completes $I[e]$ only upon processing a
QC for a second or later block of epoch $e+1$. Such a certificate
satisfies the premise just proved. This argument does not require
an entirely honest quorum of votes for the preceding attempt.
\end{proof}

\Needspace{9\baselineskip}
\begin{lemma}[A timely recovery pair]
\label{lem:timely-boundary-recovery}
Let $(T,v)$ be a timely recovery opportunity for epoch $e$.
Suppose its first leader proposes a valid churn block $B$ whose
parent has source epoch $e$. Then the leader of $v+1$ forms a QC
$q_B$ for $B$ and proposes a QC-justified child $B'$ of $B$.
Every honest member processes $B'$, retains $\highqc{e}\qcge q_B$,
and votes for $B'$. If $\mathsf{rel}(B)\geq\minlen-2$, then $B'$
is a transition attempt.
\end{lemma}
\begin{proof}
The selected parent QC has source epoch $e$, the greatest source
eligible for $e$, so every honest member's epoch lock accepts it. The proposal is valid,
and timely delivery supplies the current-view check. If an honest
member has already voted at $v$, it voted for $B$: the honest
leader proposes at most once. Otherwise its $\mathit{lastVoted}$
is below $v$, and it votes when processing $B$. Thus every honest
member sends a vote for $B$. Voting itself retains $v$ as the
current view.

Since $B$ is churn, its votes go to the next leader in $\comm{e}$.
Definition~\ref{def:timely-recovery}(3) lets that leader collect
an honest quorum before leaving $v+1$ and before any honest
NewView for $v$ is sent. Hence an AggQC for $v$ cannot preempt
this collection: such an AggQC requires a NewView from an honest validator.

The next leader could not have proposed in $v+1$ before processing
$B$, since that would contradict its timely processing of $B$
while its current view is at most $v$. After processing $B$, it
holds an own-source QC, so the source-epoch filter rejects an
older-source QC. If it has already proposed in $v+1$ by the time
the honest votes arrive, its justification must therefore be an
own-source QC for view $v$. Proposition~\ref{prop:qc-uniqueness}
identifies its block with $B$. Otherwise the newly formed QC
causes that proposal. In either case the leader's unique proposal
$B'$ extends $B$ and satisfies
\[
  \viewof{B'}=v+1=\viewof{B}+1,\qquad
  \mathsf{rel}(B')=\mathsf{rel}(B)+1.
\]
The tags give $\src{B'}=e$ and $\estart{B'}=\estart{B}$.
If $\mathsf{rel}(B)\geq\minlen-2$, rule~\eqref{eq:target} gives
$\tgt{B'}=e+1$. Every honest recipient processes $q_B$ before the
voting check and retains $\highqc{e}\qcge q_B$. Its justification
is an own-source QC,
and timely delivery supplies the current-view check. The same
one-proposal-per-honest-leader argument supplies
$\mathit{lastVoted}$: every honest member either has already voted
for $B'$ or votes when processing it. There are at least
$2f_e+1$ such members.
\end{proof}

\begin{lemma}[Progress while the old committee remains active]
\label{lem:old-epoch-attempt}
Under Assumption~\ref{ass:sync}, suppose epoch $e$ is operative at
some time at or after $\mathrm{GST}$. If no honest member of $\comm{e}$ subsequently
completes its instance, then some transition attempt from epoch $e$
receives votes from at least $2f_e+1$ honest members after
$\mathrm{GST}$.
\end{lemma}
\begin{proof}
All honest instances remain $\Active$. We first establish a common
own-source QC lower bound, then increase its certified relative height.

\emph{Obtaining an own-source QC.}
Choose a timely opportunity $(T,v)$ after the stabilisation time $T_e$
of Lemma~\ref{lem:sync-recovery-proposal}. Its first proposal receives
every honest vote. If it is an attempt, the claim follows. Otherwise
its votes reach the honest leader of $v+1$, which forms an own-source
QC. Choose another timely opportunity after this processing. The
source comparison in Lemma~\ref{lem:sync-recovery-proposal} shows that
its first leader selects an own-source QC $q_0$: that leader's
stabilised source is at least that of the honest QC holder, namely $e$.
Every honest member processes the resulting proposal and stores a QC
$\qcge q_0$. If this proposal is an attempt, again we are done.
Otherwise let $r_0=\mathsf{rel}(\blockof{q_0})\geq0$.

\emph{Increasing certified relative height.}
Suppose that at some time $t\geq T_e$ every honest member has
$\highqc{e}\qcge q$, where $q$ is an own-source QC eligible for $e$.
Put $r=\mathsf{rel}(\blockof{q})$, and choose a timely opportunity
$(T,v)$ with $T>t$. Let $B$ be its first proposal, which every honest
member votes for by Lemma~\ref{lem:sync-recovery-proposal}, and put
$p=\qcof{\justif{B}}$. We claim $p\qcge q$.

If the justification is an AggQC, its quorum contains an honest
sender. The sender's NewView for $v-1$ is sent after $T$, by the
opportunity's definition, and carries a QC $\qcge q$. The maximum
selected by the AggQC is therefore $\qcge q$.
If the justification is a QC, then $\viewof{p}=v-1$. The leader's
own NewView for $v-1$, sent after $T$, carries an own-source QC
$\qcge q$ of view less than $v-1$
(Lemma~\ref{lem:sync-view-compatibility}). Thus
$\viewof{p}>\viewof{q}$; the source-epoch filter gives
$\sourceEpoch{p}=e$, proving the claim also in this case.

Both $p$ and $q$ are own-source QCs. Applying
Lemma~\ref{lem:relative-height-monotonicity} to their certified blocks
(and treating a genesis QC as relative height zero) yields
\[
 \mathsf{rel}(\parentof{B})\geq r,\qquad
 \mathsf{rel}(B)=\mathsf{rel}(\parentof{B})+1\geq r+1.
\]
If $B$ is an attempt, its honest votes prove the claim. Otherwise
Lemma~\ref{lem:timely-boundary-recovery} gives a QC $q_B$ and a child
proposal that every honest member processes. If that child is an
attempt, its honest votes suffice. If it is churn, every honest member
now has $\highqc{e}\qcge q_B$, with
$\mathsf{rel}(\blockof{q_B})\geq r+1$. This is the induction
hypothesis for another opportunity.

After at most $\max(0,\minlen-2-r_0)$ such increases, the common
lower bound has relative height at least $\minlen-2$. The next
opportunity produces either an attempt directly or a churn block
whose consecutive child is an attempt, by
Lemma~\ref{lem:timely-boundary-recovery}. Thus the process terminates
after finitely many opportunities with at least $2f_e+1$ honest votes
for an attempt. All these votes are after $\mathrm{GST}$: each first
leader's proposal follows its own NewView after $T$, and the second
leader's proposal follows its processing of the first proposal.

All stored QCs in this argument have target epoch $e$. In particular,
recovery never needs the QC of an earlier unsuccessful attempt,
whose target epoch would be $e+1$.
\end{proof}

\begin{proposition}[Progress of the successor epoch]
\label{prop:successor-start}
Under Assumption~\ref{ass:sync}, if epoch $e$ becomes operative
after $\mathrm{GST}$, then a transition attempt $B$ from epoch $e$
is certified and epoch $e+1$ eventually becomes operative or is
superseded.
\end{proposition}
\begin{proof}
If an honest old member subsequently completes its instance, its
stop certificate has a certified transition attempt $B$ in its
ancestry. Lemma~\ref{lem:certified-successor-progress}(1) gives the
conclusion for epoch $e+1$. Otherwise,
Lemma~\ref{lem:old-epoch-attempt} supplies an attempt supported by an
honest quorum, and Lemma~\ref{lem:boundary-activation} gives both
certification and the conclusion for epoch $e+1$.
\end{proof}

\Needspace{8\baselineskip}
\runin{Second argument: completion of the old epoch}

\begin{lemma}[Persistence after the stop certificate]
\label{lem:stop-persistence}
Let $B$ be a certified second block of epoch $e$, at view
$v=\viewof{B}$. Then:
\begin{enumerate}
\item at least $f_e+1$ honest members of $\comm{e}$ retain an
own-source QC from their vote for $B$ onwards, and subsequently
refuse to vote for proposals justified by cross-epoch QCs;
\item every valid AggQC for epoch $e$ reporting an expired view
$w>v$ selects an own-source QC;
\item every certified block $B'$ with $\src{B'}=e$ and
$\viewof{B'}>v$ has an own-source parent QC.
\end{enumerate}
\end{lemma}
\begin{proof}
Let $Q$ be a voting quorum for $B$ and let $H\subseteq Q$ be
its honest members. Since $|Q|=2f_e+1$ and at most $f_e$ members
are Byzantine, $|H|\geq f_e+1$. Since $B$ is a second block, its parent belongs
to epoch $e$, so $\qcof{\justif{B}}$ has source epoch $e$.
Each member of $H$ processes this QC before voting. Monotonicity
of $\highqc{e}$ in the source-epoch-and-view order ensures that it
retains an own-source QC thereafter. Epoch locking then rejects
a justification whose selected QC has source epoch $e-1$.
This proves item~(1).

For item~(2), let $Q'$ be the quorum of NewView signers in the
AggQC. Both $Q$ and $Q'$ belong to the coherent committee
$\comm{e}$. Since $|H|+|Q'|\geq(f_e+1)+(2f_e+1)>3f_e+1$, choose
$V\in H\cap Q'$.
Its NewView for view $w$ must follow its vote for $B$: sending
that NewView advances its current view to $w+1>v$, after which
it could not vote at view $v$. The NewView therefore carries an
own-source QC by item~(1). All QCs eligible for epoch $e$ have
source epoch $e-1$ or $e$, and the AggQC selects their maximum
under $\qcle$. Hence its selected QC has source epoch $e$.

For item~(3), apply Lemma~\ref{lem:parent-monotonicity} to $B$
and $B'$. Its premise holds because the parent QC of $B$ has
source epoch $e$. The parent QC of $B'$ therefore also has
source epoch $e$.
\end{proof}

\begin{lemma}[Retirement through a successor proposal]
\label{lem:proposal-retirement}
If an honest member of $\comm{e+1}$ receives a valid proposal for
the third block of epoch $e+1$ on its branch, every honest member
of $\comm{e}$ following the chain eventually has a $\Completed$
epoch-$e$ instance. The same conclusion holds if any third or
later block of epoch $e+1$ is certified.
\end{lemma}
\begin{proof}
Let $B$ be the proposed third block and $P=\parentof{B}$ its
second-block parent. Since $\minlen\geq3$, $P$ precedes the
minimum attempt height and is a churn block. Write $qc=\qcof{\justif{B}}$ for the QC certifying $P$. It satisfies
\[
  \sourceEpoch{qc}=\targetEpoch{qc}=e+1,
  \qquad \heightof{P}=\estart{P}+1.
\]
Reliable broadcast delivers $B$ and its justification to every
honest old member following the chain. The overlay routes the
proposal to epoch $e+1$ and checks its carried QC. The displayed
conditions are exactly the stop test for $I[e]$ in
Algorithm~\ref{alg:overlay}, so the recipient sets $I[e]$ to
$\Completed$. This state is never reversed. Finiteness of
$\comm{e}$ gives a time by which every such honest member has
completed its instance.

If instead a third or later block is certified, its chain contains
a certified third block. At least one honest member voted for
that block after receiving its proposal, so the preceding argument
applies to that proposal.
\end{proof}

\begin{lemma}[Progress to a third-block proposal]
\label{lem:third-block-progress}
Under Assumption~\ref{ass:sync}, if epoch $e+1$ becomes operative
or is superseded, an honest member of $\comm{e+1}$ eventually
receives a valid proposal for a third block of that epoch.
\end{lemma}
\begin{proof}
First suppose epoch $e+1$ is superseded, either already or at some
later time. Its supersession certificate has a certified transition
attempt $A$ from $e+1$ in its ancestry. Otherwise no honest instance
completes, and the epoch remains operative after $\mathrm{GST}$.
Lemma~\ref{lem:old-epoch-attempt}, applied to $e+1$, supplies an
attempt $A$ supported by an honest quorum; boundary activation
(Lemma~\ref{lem:boundary-activation}) certifies it.

In both cases $A$ is certified and
$\mathsf{rel}(A)\geq\minlen-1\geq2$. Let $D$ be its ancestor
at relative height $2$, possibly $A$ itself. The block $D$ is
certified, so its voting quorum contains at least $f_{e+1}+1$
honest members. Each voted only after receiving its valid proposal.
Since relative height $2$ identifies the third block of epoch $e+1$
on that branch, the required proposal has been received.
\end{proof}

\begin{proposition}[Completion of the old epoch]
\label{prop:old-epoch-completion}
Under Assumption~\ref{ass:sync}, suppose epoch $e+1$ becomes
operative or is superseded. Then the common snapshot of the
certified attempts from epoch $e$, together with all its ancestors,
is eventually finalised, and every honest old member following the
chain eventually completes its epoch-$e$ instance. Whenever an honest
old member completes, at least $f_{e+1}+1$ honest incoming members
already retain own-source QCs and permanently refuse further votes
for first-block candidates.
\end{proposition}
\begin{proof}
Lemma~\ref{lem:third-block-progress} supplies a valid third-block
proposal. Its parent is a certified second block, so
Lemma~\ref{lem:certified-successor-progress}(2) gives snapshot
finality. Lemma~\ref{lem:proposal-retirement} gives eventual
completion at every honest old member following the chain.

At any honest old member's completion, the stop certificate
certifies a second or later block of epoch $e+1$. In either case
the second block on that chain is certified, and
Lemma~\ref{lem:stop-persistence}(1) supplies the permanent honest
QC holders. Items~(2) and~(3) of that lemma show that later-view
AggQCs and certified blocks use own-source QCs.
Thus the old committee can retire with this recovery information
already held by the incoming committee.
\end{proof}

\Needspace{10\baselineskip}
\thmliveness*

\begin{proof}
Fix an epoch $e$ that becomes operative after $\mathrm{GST}$.
Proposition~\ref{prop:successor-start} gives a certified attempt $B$
and an operative or superseded epoch $e+1$.
Proposition~\ref{prop:old-epoch-completion} gives finality of the
common snapshot and its ancestors. By snapshot agreement
(Proposition~\ref{prop:ladder}\eqref{it:agreement}), this is the
snapshot on $B$'s chain, proving all conclusions.
\end{proof}

\clearpage
\begingroup
\ifevaluationchanges
\color{red}
\evaluationredfloats
\hypersetup{linkcolor=red,citecolor=red,urlcolor=red}
\fi
\setcounter{secnumdepth}{3}
\section{Experimental evaluation}\label{app:evaluation}
\subsection{Overview}
We have compared how different handoff mechanisms affect transaction finality
during an epoch change, measured as the elapsed time between a transaction's
submission and the first production of evidence that finalises the block in
which it is included. We evaluated Torch and the Finality-gated handoff over
Fast-HotStuff (FHS)~\cite{fasthotstuff}. We also evaluated FHS with a fixed
committee, to distinguish delays introduced by reconfiguration from those of the
underlying consensus protocol. We also measured transaction throughput: finalised
transactions per second in healthy operation, and useful certified and finalised
transactions per second during loss of finality and recovery. The results support
the throughput benefit of avoiding empty drains for short epochs and preserving
useful payload work during periods without finality, while showing that earlier
inclusion does not always imply earlier finalisation.

The experiments consider both healthy handoffs and handoffs during which the
chain continues growing but cannot establish finality. In the latter case, Torch
can include transactions in blocks above the snapshot while the finality-gated
protocol produces empty drain blocks. Those transactions still have to wait for
finality: Torch truncates an epoch's finality witnesses at its snapshot,
and blocks above it become final by inheritance from the next epoch. We
therefore measure submission to finality, including both the wait for inclusion
and the wait for the necessary evidence after inclusion.

\subsubsection{Protocols}
For the rotating protocols, consider a handoff from epoch $e$ to epoch $e+1$,
and denote their committees by $C_e$ and $C_{e+1}$. All three implementations
share the FHS state machine and certificate rules, subject to the changes
required by their handoff mechanisms. We use a Python discrete-event simulator~\cite{torch-simulator} with
symbolic signatures and simulated network delays derived from measurements
between AWS regions~\cite{cloudpingdataset,cloudpingmethod}.

\paragraph{Torch.}
We implement Torch according to the protocol specified in the paper.

\paragraph{Finality-gated.}
This baseline adapts the finality-gated handoff of~\cite{librabft,diembft} to FHS. It uses a fixed epoch length of $M$ payload blocks. Payload blocks
advance execution height and carry execution payloads, whereas drain blocks have
no payload and do not contribute to execution height. Let $B$ be the last payload
block of epoch $e$, at its predetermined boundary height. Until $B$ is finalised,
proposals extending $B$ or its drain successors must be drain blocks. Votes for
$B$ and the drain blocks are collected within $C_e$. When a collector in $C_e$
assembles a QC proving $B$'s finality, it broadcasts the proof to all validators.
The validators in $C_{e+1}$ verify the proof, construct a synthetic epoch-start QC bound to
$B$, and start proposing payload blocks extending $B$'s execution state. The drain
suffix supplies consensus evidence but is excluded from epoch $e+1$'s execution
chain. We use FHS's finality rule throughout. The baseline uses empty draining, proof broadcast and a synthetic epoch-start
certificate to implement finality-gated handoff, while retaining FHS's finality rule.

\paragraph{Static FHS.}
We implement the standard FHS protocol~\cite{fasthotstuff} with a single fixed
committee throughout each experiment. It receives the same transaction stream
and imposed network disturbance as the rotating protocols, providing a reference
for consensus performance without committee handoff.

\subsection{Experimental setup}\label{sec:experiment-setup}
\subsubsection{Committees, payloads and network}
The rotating protocols alternate between two disjoint committees of 16 validators;
static FHS retains one committee of 16 validators. Each committee therefore has
$f=5$ and quorum size $2f+1=11$. The experiments introduce network delays rather
than Byzantine equivocation or permanently faulty validators. Payloads contain
at most 100 transactions. The original handoff-latency and stall grids use
epoch parameter 20: for Torch this is the
minimum consensus epoch length $M$, and for Finality-gated it is the
fixed number of payload heights per epoch. The two mechanisms retain their own
boundary rules, so this choice does not equate their payload counts per rotation.
The healthy-throughput experiment varies this parameter from 5 to 10000
(Section~\ref{sec:throughput}). Additional healthy-finality runs use $M=100$
and $M=1000$; the main-text stall example uses $M=100$.

The network is simulated using the fixed delay parameters in
Table~\ref{tab:simulated-network}. Region names label simulated validator
locations, as specified below. All protocols use the simulator's
quorum-gated Intent synchroniser; the timer and quorum-echo rules are shared
between the three implementations. The handoff-latency and stall runs use base
timeout $\tau=\max(8\delta,I+4\delta)$, where $\delta$ is the maximum simulated
link delay and $I$ is the payload interval defined below. Healthy capacity and
arrival-rate calibration runs use $\tau=8\delta$; the policies differ at
$I=1000$\,ms. Both retain the same Intent rules and exponential backoff.
The leader rotation is fixed across the reported short-stall runs; their latency
ordering is specific to that schedule.

\begin{table}[h]\centering\small
\begin{tabular}{ll}\toprule
Parameter&Values\\\midrule
Minimum payload interval $I$&0, 200, 500, 1000 ms\\
Imposed finality-loss duration $D$&0, 2, 5, 10 s\\
Reference load $\rho$&10, 30, 50, 100\% of static-FHS capacity\\
Transaction submission window&30 s\\
Seeds per protocol and setting&3\\
\bottomrule\end{tabular}
\caption{Parameters of the short-stall transaction-finality experiments. Committee size,
epoch parameter, payload capacity and network model are fixed as described above.}
\end{table}

\paragraph{Payload pacing.}
The minimum payload interval $I$ controls how frequently a branch can propose
blocks containing execution payloads. If the preceding payload was proposed at
time $t$, its next payload cannot be proposed before $t+I$; if its justification
arrives later, it is proposed when the justification is processed. The proposer
selects transactions at proposal time, including arrivals during the wait.
For example, with $I=200$\,ms, a payload proposed at 1.000\,s can be followed by
another at 1.200\,s if the necessary QC is available by then. A QC arriving at
1.250\,s instead permits a proposal at 1.250\,s.

Finality-gated's drain blocks are proposed as soon as their justifications permit, without
waiting for $I$; their messages and votes still incur network delay. The first payload of epoch $e+1$ respects the interval from the last payload of epoch $e$. A normal
payload block is paced even when it contains no transactions. Pacing models a
minimum interval for batching transactions; it does not model CPU execution or
the time needed to serialise a particular block size.

\paragraph{Periods without finality.}
At the start of the measured handoff we impose a network schedule of duration $D$.
During this interval, the scheduler holds remote proposals that extend their
parents at consecutive views and NewViews that would permit such an extension.
It also holds remote votes for a proposal after observing a remote send of that
proposal. Votes sent before this registration may pass, including those generated
by proposer self-delivery or for proposals already in flight when the schedule
starts. The held messages are released after the interval. AggQC-justified recovery proposals that skip a view above their parent
can still be delivered and certified. The schedule therefore permits chain growth
while withholding the consecutive-view links needed for finality. Torch can
continue extending its epoch $e$ with payloads; Finality-gated extends its boundary
with empty blocks. Static FHS is subjected to the same rule for the same relative
duration. The case $D=0$ imposes no such delay. Recovery after the interval may
still require message exchanges and timer expiry, so $D$ is not the total handoff
or recovery time.

\subsubsection{Simulated network delays}
Message delays are simulated using parameters derived from inter-region
measurements. The model assigns validators to eight AWS-region locations,
corresponding to Northern Virginia (US-E), Oregon (US-W), Ireland (IE), Frankfurt
(DE), Tokyo (JP), Singapore (SG), Mumbai (IN), and S\~ao Paulo (BR). Each committee
has two simulated validators at each location, so both disjoint committees have
the same geographical distribution.

We derive the latency parameters from version 1 of the \emph{AWS All-Regions
Ping dataset}, archived on Zenodo~\cite{cloudpingdataset}. The archive contains
CloudPing measurements between probes running in AWS
regions~\cite{cloudpingmethod}.
We use the archive whose SHA-256 is recorded with the artifact, and select files
with dates in their names from 1 January 2023 through 30 April 2024. The available
files run from 15 January 2023 through 10 April 2024, with gaps. A snapshot is used
only if all 64 directed pairs for the eight selected regions have a finite,
positive reported value. This leaves 8997 snapshots and excludes 1145 incomplete
or invalid snapshots. We neither fill gaps in time nor impute missing values.

For a directed pair $(a,b)$, let $m_{a,b}$ be the median of its \emph{reported
snapshot averages} over the retained files. This is a median across aggregated
observations, not a median over raw packet samples. To retain a symmetric delay
model, we set $R_{a,b}=(m_{a,b}+m_{b,a})/2$, including $R_{a,a}=m_{a,a}$ on the
diagonal. Table~\ref{tab:simulated-network} reports these derived parameters.
The directional medians, selected-file count, archive checksum, date-selection
rule and extraction script are supplied with the artifact.

\begin{table}[h]\centering\small
\begin{tabular}{lrrrrrrrr}\toprule
&US-E&US-W&IE&DE&JP&SG&IN&BR\\\midrule
US-E&4.85&64.38&70.02&93.28&162.51&231.13&189.29&115.89\\
US-W&64.38&3.07&119.31&142.49&98.72&162.05&219.76&175.16\\
IE&70.02&119.31&3.01&27.34&207.74&178.88&124.04&179.41\\
DE&93.28&142.49&27.34&3.84&225.36&158.90&129.03&204.84\\
JP&162.51&98.72&207.74&225.36&3.42&72.37&132.26&263.47\\
SG&231.13&162.05&178.88&158.90&72.37&3.04&58.16&331.03\\
IN&189.29&219.76&124.04&129.03&132.26&58.16&3.29&300.42\\
BR&115.89&175.16&179.41&204.84&263.47&331.03&300.42&3.36\\
\bottomrule\end{tabular}
\caption{Symmetric latency parameters derived from the archived measurements, in milliseconds. Entries are rounded to two decimal places; the simulator uses the full-precision artifact matrix. They parameterise the simulated network delays.}
\label{tab:simulated-network}\end{table}

For each message between distinct validators at locations $a$ and $b$, the
simulator uses the one-way delay, in milliseconds,
\[
  d_{a,b}=\frac{R_{a,b}}{2}(1+\varepsilon),
  \qquad \varepsilon\in[-0.1,0.1],
\]
where the seed determines a pseudorandom perturbation for that message.
Symmetrising the measurements, interpreting half of $R_{a,b}$ as a one-way delay,
and adding uniform 10\% jitter are explicit modelling assumptions. The jitter is
not estimated from the archived averages, which are not per-message delay samples.
Same-location messages use the corresponding archived diagonal parameter; a
validator's delivery to itself is immediate. There is no additional size-dependent
transmission time or bandwidth contention. During the imposed finality-loss
interval, the scheduler can hold the selected messages longer, as described above.

\subsubsection{Transaction arrivals and measurement}
\paragraph{Start of the experiment.}
We first run each protocol without transaction arrivals until a collector
aggregates a QC for epoch 1's snapshot in Torch, or epoch 1's boundary payload in
Finality-gated. We denote this event's time by $t_0$ and report times relative to it.
At $t_0$ we start transaction arrivals and, when $D>0$, the network schedule
specified above. Static FHS has no epoch boundary: its QC at height 38, equal to
$2M-2$ for $M=20$, serves only as a measurement marker. This marker neither changes
its committee nor alters its consensus rules. Each run thus begins measurement
with an empty transaction queue, after the protocol has processed an initial
prefix. This is an experiment around a selected handoff, rather than a workload
already running before that handoff.

\paragraph{Arrival rate.}
For each payload interval $I$, we first run saturated static FHS and measure its
finalised transaction throughput. Let $\mu_{\mathrm{FHS}}(I)$ be the mean throughput
across the three calibration seeds. For reference load $\rho$, the measured runs
use the common arrival rate
\[
  \lambda=\rho\,\mu_{\mathrm{FHS}}(I).
\]
Thus 50\% load means half of the static-FHS throughput measured at that payload
interval, not blocks that are necessarily half full in every protocol. The TPS
is identical across the three protocols at a given $(I,D,\rho)$. It changes when
$I$ changes because the reference throughput is recalibrated.

\begin{table}[h]\centering\small
\begin{tabular}{rrrrrr}\toprule
$I$ (ms)&Reference TPS&10\% TPS&30\% TPS&50\% TPS&100\% TPS\\\midrule
0&584.26&58.43&175.28&292.13&584.26\\
200&497.22&49.72&149.17&248.61&497.22\\
500&200.00&20.00&60.00&100.00&200.00\\
1000&100.00&10.00&30.00&50.00&100.00\\
\bottomrule\end{tabular}
\caption{Static-FHS throughput used to set the transaction arrival rates. The
same rate is used for all three protocols at each reference load.}
\end{table}

Transaction $k$ is submitted at time $t_0+k/\lambda$. Proposers select the oldest
transactions not already included on the branch they extend, up to the payload
capacity. The simulator makes every submitted transaction available to all
eligible proposers; it does not model propagation between transaction pools.
We measure precisely the transactions submitted during $(t_0,t_0+30\,\mathrm{s}]$.
For each parameter combination, all three protocols therefore receive the same
transaction IDs at the same relative submission times. Arrivals continue beyond
30\,s at the same rate, and each run continues until all transactions in this
measurement set are finalised. Transactions that finalise after the submission
window remain in the statistics. If a run does not complete the set within
1000\,s of $t_0$, the experiment fails instead of reporting percentiles over an
incomplete set.

\paragraph{Finality latency.}
For a transaction $x$ included in block $B_x$, let $t_{\mathrm{sub}}(x)$ be its
submission time and $t_{\mathrm{fin}}(B_x)$ the earliest time a validator aggregates
QC evidence that establishes $B_x$'s finality under the relevant protocol rule.
The evidence can finalise $B_x$ directly or finalise a descendant, making $B_x$
final by inheritance. We measure
\[
  L(x)=t_{\mathrm{fin}}(B_x)-t_{\mathrm{sub}}(x).
\]
The QC certifying $B_x$ alone does not generally establish its finality. For Torch,
the observer applies snapshot truncation and inheritance when identifying the
finality target. This is the time of first finality-QC evidence, not necessarily
the time a validator updates its local finalised head. For an ordinary FHS
witness consisting of $B$, its consecutive child $B'$ and a completing proposal
$B''$, the collector of $QC(B')$ already holds the
two QCs used by the rule. The paper's state machine normally processes that
evidence on receiving the completing proposal $B''$, which payload pacing can
delay. The Finality-gated implementation acts on the QC directly. We use the same
QC-evidence endpoint for all three protocols, excluding later proposal
propagation, local state updates and client notification.

\paragraph{Percentiles and repetitions.}
We compute p50, p95 and p99 over the transaction latencies in each run. A p95 of
2\,s means that at least 95\% of the measured transactions finalise within 2\,s of
submission. More precisely, for $N$ sorted latencies, the reported percentile at
fraction $p$ is the $\lceil pN\rceil$-th latency. We repeat every setting with three
seeds. Each plotted point is the median of the three per-run percentiles, and
whiskers span their minimum and maximum; they are not confidence intervals.
Lines connect the tested points without asserting values at intermediate settings.

\subsection{Transaction finality during handoff and recovery}
Figure~\ref{fig:matched-summary} compares p95 transaction-finality latency for
Torch, Finality-gated and static FHS at 50\% reference load. Panel (a)
considers healthy communication ($D=0$) and varies the minimum payload interval
$I$ over 0, 200, 500 and 1000\,ms. The transaction rate is recalibrated for each $I$,
so this panel compares the protocols at equal reference utilisation, rather than
holding the absolute TPS fixed while changing the payload interval.

Panel (b) fixes $I=1000$\,ms and varies $D$ over 0, 2, 5 and 10\,s. Here the offered
rate is approximately 50 transactions per second for every point. Both panels
measure the full 30\,s submission set, including transactions submitted after the
imposed finality-loss interval. The vertical axis gives p95 latency in seconds;
the horizontal axes give $I$ in milliseconds and $D$ in seconds, respectively.
\begin{figure}[!ht]\centering
\evaluationplot{
\definecolor{TorchBlue}{HTML}{0072B2}
\definecolor{GatedOrange}{HTML}{D55E00}
\definecolor{StaticGray}{HTML}{555555}

\begin{adjustbox}{max width=\linewidth}
\begin{tikzpicture}
\begin{groupplot}[group style={group size=2 by 1,horizontal sep=1.25cm},
width=0.43\textwidth,height=4.6cm,
tick label style={font=\scriptsize},label style={font=\footnotesize},
title style={font=\footnotesize},grid=major,grid style={gray!20},
scaled y ticks=false,yticklabel style={/pgf/number format/fixed},
error bars/y dir=both,error bars/y explicit,
error bars/error mark options={rotate=90,mark size=1.4pt,line width=0.5pt},
legend style={draw=none,font=\small,column sep=0.2cm},legend columns=3,]
\nextgroupplot[legend to name=leg:matched-main,title={(a) Healthy handoff},xlabel={Payload interval (ms)},
ylabel={Transaction p95 (s)},xmin=-40,xmax=1040,xtick={0,200,500,1000},ymin=0,ymax=3.2]
\addplot[color=TorchBlue,mark=*,solid,line width=0.9pt,mark size=1.7pt] coordinates {
(0,0.558262783) += (0,0.002165484) -= (0,0.000421118)
(200,0.593720036) += (0,0.002821954) -= (0,0.000316659)
(500,1.193676997) += (0,0.002211397) -= (0,0.001301698)
(1000,2.312160569) += (0,0.005164947) -= (0,0.004379872)
};

\addlegendentry{Torch}
\addplot[color=GatedOrange,mark=triangle*,densely dashed,line width=0.9pt,mark size=1.7pt] coordinates {
(0,0.574368984) += (0,0.002043996) -= (0,0.000143625)
(200,0.604927954) += (0,0.001304100) -= (0,0.004142991)
(500,1.144005140) += (0,0.004780684) -= (0,0.002982842)
(1000,2.118090051) += (0,0.001956307) -= (0,0.001376338)
};

\addlegendentry{Finality-gated}
\addplot[color=StaticGray,mark=square*,dashdotted,line width=0.9pt,mark size=1.7pt] coordinates {
(0,0.538830529) += (0,0.000011039) -= (0,0.000712774)
(200,0.573943787) += (0,0.000027008) -= (0,0.001367046)
(500,1.150677126) += (0,0.002232856) -= (0,0.005065311)
(1000,2.107893767) += (0,0.008534145) -= (0,0.000390231)
};

\addlegendentry{Static FHS}
\nextgroupplot[title={(b) Finality-loss period},xlabel={Imposed loss (s)},
ylabel={Transaction p95 (s)},xmin=-0.4,xmax=10.4,xtick={0,2,5,10},ymin=0,ymax=11.5]
\addplot[color=TorchBlue,mark=*,solid,line width=0.9pt,mark size=1.7pt] coordinates {
(0,2.312160569) += (0,0.005164947) -= (0,0.004379872)
(2,2.499824788) += (0,0.001295795) -= (0,0.004426777)
(5,4.807252676) += (0,0.000921521) -= (0,0.006126755)
(10,8.947510033) += (0,0.010288442) -= (0,0.004127914)
};

\addplot[color=GatedOrange,mark=triangle*,densely dashed,line width=0.9pt,mark size=1.7pt] coordinates {
(0,2.118090051) += (0,0.001956307) -= (0,0.001376338)
(2,2.211518604) += (0,0.012470211) -= (0,0.002867401)
(5,5.208415181) += (0,0.015573634) -= (0,0.009799679)
(10,10.148283597) += (0,0.008658529) -= (0,0.007763468)
};

\addplot[color=StaticGray,mark=square*,dashdotted,line width=0.9pt,mark size=1.7pt] coordinates {
(0,2.107893767) += (0,0.008534145) -= (0,0.000390231)
(2,2.131863493) += (0,0.002342383) -= (0,0.001076501)
(5,4.694174581) += (0,0.003280389) -= (0,0.014787638)
(10,8.622006636) += (0,0.004657855) -= (0,0.000155647)
};

\end{groupplot}\end{tikzpicture}
\end{adjustbox}
\par\pgfplotslegendfromname{leg:matched-main}
}
\caption{Transaction-finality latency for Torch, Finality-gated and static FHS at 50\% of the static-FHS reference throughput. (a) Healthy communication ($D=0$) with varying minimum payload interval $I$. (b) Varying finality-loss duration $D$ with $I=1000$\,ms. The measurement includes all transactions submitted during the 30\,s window beginning at the selected snapshot/boundary QC, or virtual marker for static FHS. Points are medians of three per-run p95 values; whiskers span the observed seeds. The arrival rate is recalibrated for each $I$ and is shared by the protocols.}
\label{fig:matched-summary}\end{figure}
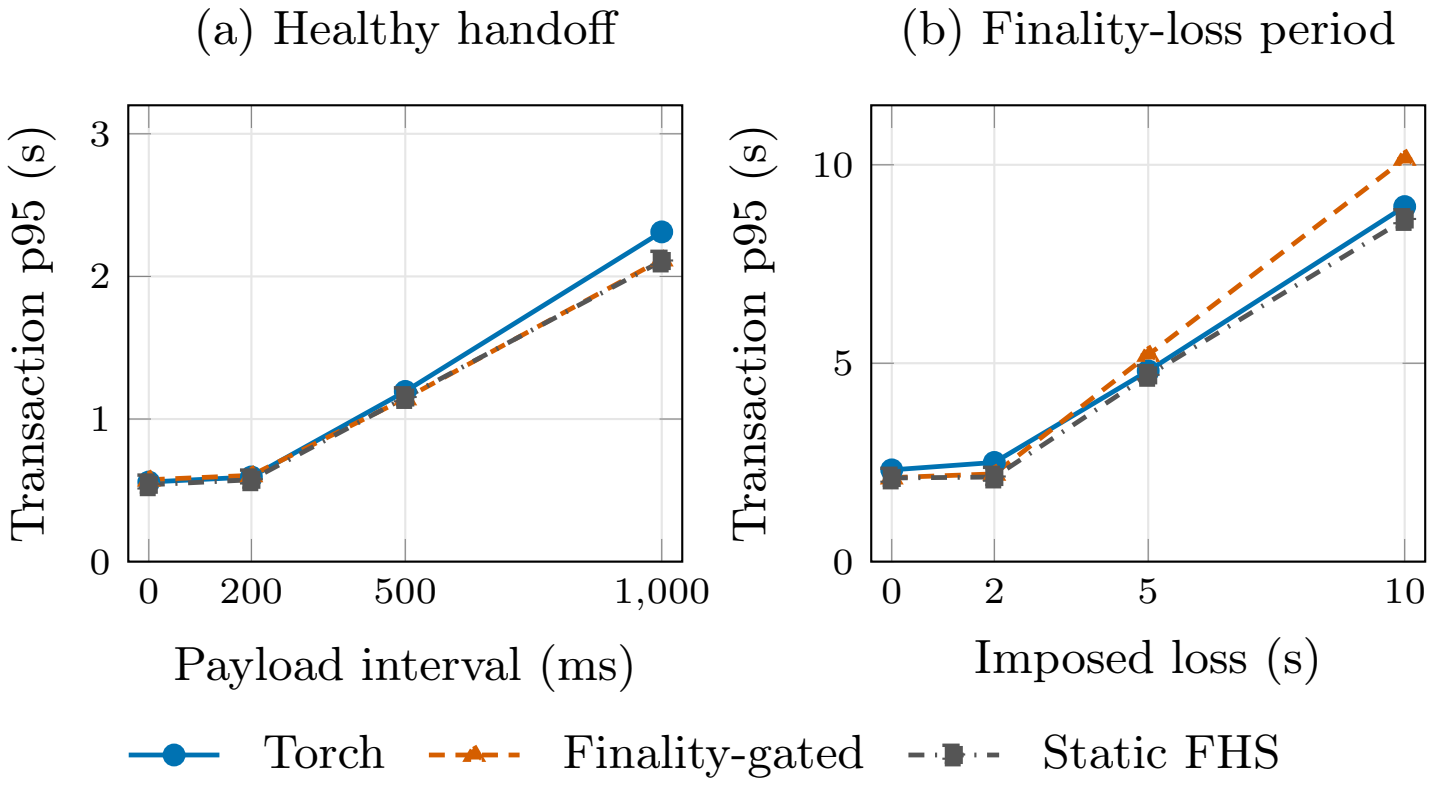
With healthy communication and $I=1000$\,ms, Torch's p95 is 2.31\,s, compared with 2.12\,s for Finality-gated and 2.11\,s for static FHS. In this setting the committee for epoch $e$ can finish an empty drain and communicate
its finality proof before the next payload is due. Torch instead permits
transactions to enter its epoch $e$'s transition attempt, whose finality
still waits for a witness from epoch $e+1$. Consequently, avoiding an empty block
does not necessarily reduce the waiting time of those transactions.

For $D=10$\,s at the same payload interval and rate, Torch's p95 is 8.95\,s, compared with 10.15\,s for Finality-gated and 8.62\,s for static FHS. These values describe the fixed leader rotation used here. In the seed-0 Torch
trace, the initial snapshot is replaced at the same height. The replacement
snapshot includes 100 transactions and is certified before recovery. A further
100 enter an above-snapshot transition attempt before recovery, but its QC forms
after release. All 200 transactions eventually finalise. Thus this example
contains useful early inclusion, but does not demonstrate certification of
nonattempt stretch blocks during the stall. The prolonged-stall experiment in
Section~\ref{sec:throughput} supplies evidence of repeated above-snapshot
certification. We do not infer a general short-stall latency ordering from this
single leader schedule.

\subsubsection{Median transaction-finality latency}
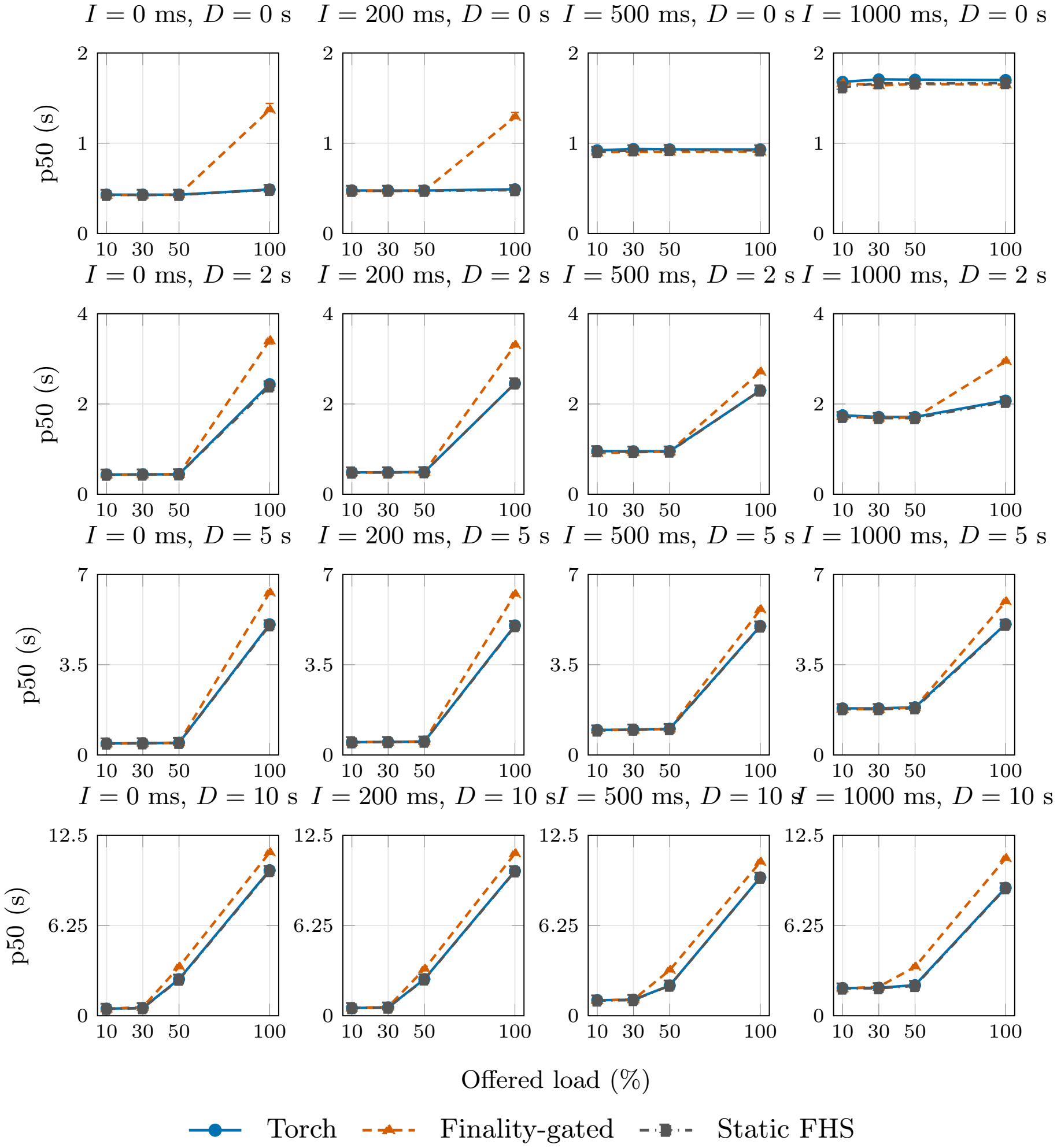
Figure~\ref{fig:matched-p50} reports p50 for every combination of payload interval,
finality-loss duration and reference load. Columns fix $I$ to 0, 200, 500 and 1000\,ms;
rows fix $D$ to 0, 2, 5 and 10\,s. Each panel varies $\rho$ over 10, 30, 50 and 100\%, with
p50 latency in seconds on the vertical axis. Within a panel, all protocols receive
the same transaction stream. The vertical scale is shared across a row but can
change between rows.

For example, with $I=200$\,ms, $D=10$\,s and 10\% load, the medians are 0.53\,s for Torch, 0.54\,s for Finality-gated and 0.53\,s for static FHS. At 50\% load, they rise to 2.54\,s, 3.23\,s and 2.51\,s, respectively. The disturbance has the same duration in both settings; the larger arrival rate
makes payload opportunities after it more scarce. The median need not approach
10\,s: with a 30\,s submission window and $D=10$\,s, only the first third of
transactions are submitted during the interval itself. Later arrivals are also
measured, including those that encounter a queue left by the disturbance.
\input{figures/evaluation/fig_matched_p50.tex}
At 100\% reference load, the arrival rate may exceed a rotating protocol's
sustainable throughput even after the disturbance. The resulting medians describe
a finite 30\,s submission set under that offered rate; they must not be interpreted
as steady-state latencies. Further measurements below each protocol's sustainable
capacity are needed to locate the onset of persistent queue growth.

\subsubsection{95th-percentile transaction-finality latency}
Figure~\ref{fig:matched-p95} repeats the same parameter grid for p95. It measures
the time within which 95\% of the selected transactions finalise, rather than the
median transaction's wait. The rows, columns and load values are the same as in
Figure~\ref{fig:matched-p50}; only the reported percentile changes.

At $I=200$\,ms, $D=10$\,s and 50\% load, p95 is 9.24\,s for Torch, 9.77\,s for the Finality-gated and 9.24\,s for static FHS. Here Torch is close to the unchanged-committee reference, whereas the
finality-gated handoff increases the waiting time of transactions in the upper
part of the distribution. With $I=1000$\,ms and $D=0$, the ordering reverses:
Torch's final blocks of epoch $e$ waits for finality evidence from epoch $e+1$, while an empty
drain can finish within the interval before the next payload. Both effects are
visible without selecting only the transactions that happened to finalise during
the 30\,s submission window.
\input{figures/evaluation/fig_matched_p95.tex}
The 100\% points combine the effects of the selected handoff with any persistent
capacity deficit at that arrival rate. The 50\% comparisons are therefore useful
when attributing a latency difference to the imposed disturbance without relying
on those potentially overloaded cases.

\subsubsection{99th-percentile transaction-finality latency}
Figure~\ref{fig:matched-p99} gives p99 for the same executions and transaction
sets. This percentile records the time within which 99\% of transactions finalise;
it is neither the maximum latency nor the average latency of the slowest 1\%.
It can expose a delay affecting too few transactions to move the median.

With healthy communication, $I=1000$\,ms and 50\% load, Torch's p99 is 2.91\,s, compared with 2.17\,s for Finality-gated and 2.16\,s for static FHS. The difference is consistent with the additional wait for evidence from epoch $e+1$ for transactions placed in Torch's attempt. The single-transaction trace
below shows where that wait occurs. For $D=10$\,s, the imposed interval and the
time needed to recover dominate many p99 values. Nevertheless, the Finality-gated
handoff can add a further wait for payload inclusion after finality is again
possible. A similar p50 therefore does not imply a similar p99.
\input{figures/evaluation/fig_matched_p99.tex}
These percentiles are computed over all transactions submitted in the 30\,s set.
They do not isolate only arrivals during the disturbance, and their values can
change with the submission window. Reporting the complete set avoids omitting
slow transactions. Figure~\ref{fig:buildup-profile} additionally identifies the
submission cohorts bearing the cost in the prolonged-stall experiment.

\subsubsection{Transaction throughput}\label{sec:throughput}
We measured saturated healthy throughput at epoch parameters 5, 10, 20, 50,
100, 1000 and 10000, and payload pacing of 0, 200, 500 and 1000\,ms. The 252
runs use three seeds, 16 validators per committee and full 100-transaction payloads. We divide the measured finalised transaction count by its finality-event time
span: three warmup and 20 measured epochs for $M\leq1000$, and one warmup and
two measured epochs for $M=10000$ to bound the experiment cost. Static FHS uses corresponding execution-height segments
without rotating committees. Each protocol retains its own boundary rule.

We also count transactions at their first QC certification and first finality evidence
directly in the 576 matched-arrival runs. Only transactions in the common submitted
set that eventually finalise count; orphaned work and empty drains contribute zero.
The short-stall results are retained: for $I=200$\,ms, $D=10$\,s and 50\%
reference load, Torch certifies 100 transactions while Finality-gated certifies
none. We extend the same scheduler and timers to $D\in\{30,60,120\}$\,s, all
four pacing values and 10, 50 and 100\% reference load. These 324 additional runs
use three seeds and identical 150\,s submission windows. We measure rates during
$[0,D)$, each third of that interval, and the first 30\,s after recovery.
Background arrivals continue until every measured transaction finalises.
\input{figures/evaluation/fig_throughput.tex}
Each healthy handoff uses one accepted certified empty drain in Finality-gated
and none in Torch. With no pacing, finalised throughput at $M=5$ is 588.7\,TPS for
Torch versus 465.4\,TPS for Finality-gated; at $M=50$ it is
584.4 versus 572.6\,TPS. At $M=10000$, the rates
are 584.7 and 584.6\,TPS, with overlapping observed seed ranges;
this experiment does not resolve an advantage there. This is a long-epoch
reference point, not a measured convergence threshold. These measurements support a greater
throughput cost of draining at shorter epochs. At 500 and 1000\,ms pacing,
all protocols achieve approximately 200 and 100\,TPS: pacing hides that cost.

With $I=200$\,ms and 50\% reference load, Torch certifies
300,
600 and
1000 useful transactions during the
30, 60 and 120\,s stalls, respectively; Finality-gated certifies zero.
Every Torch run in the prolonged grid certifies useful transactions in every
third of its stall. All counted transactions eventually finalise; no protocol
produces their finality evidence during the stall. Table~\ref{tab:accepted-block-categories}
classifies the accepted work in the seed-0 trace.
In the first 30\,s after recovery, median finalised throughput for this case is
526.7\,TPS for Torch versus
466.7\,TPS for Finality-gated.
This includes release of previously certified work, not steady-state capacity.
The positive in-stall certification rate is limited by synchroniser timeouts and
is not a guarantee under arbitrary asynchrony. Complete counts and rates accompany
the artifact.
\paragraph{Queue buildup and transaction latency.}
For each prolonged-stall run we recorded accepted proposal and first finality-QC
evidence times, and the inclusion queue just before recovery. Inclusion is defined
retrospectively on the eventual finalised chain, excluding discarded proposals;
these counts are not local mempool sizes. We split latency into the waits before
and after inclusion, and group transactions by submission during the stall,
after recovery, and in 5\,s intervals.
\begin{table}[H]\centering\small
\begin{tabular}{lrrr}\toprule
&\multicolumn{2}{c}{Before recovery}&Eventually\\
Accepted block category&Included&Certified&finalised\\\midrule
Replacement snapshot&100&100&100\\
Nonattempt stretch blocks&900&900&900\\
Transition attempt&100&0&100\\
\midrule Total&1100&1000&1100\\\bottomrule\end{tabular}
\caption{Transactions on the eventual finalised chain in the seed-0 Torch trace at $I=200$\,ms, $D=120$\,s and 50\% reference load. All 1100 included transactions eventually finalise; the last 100 are certified only after recovery.}
\label{tab:accepted-block-categories}\end{table}

At $I=200$\,ms, $D=120$\,s and 50\% reference load,
29,833 transactions have arrived before recovery.
The 1,100 inclusions in Table~\ref{tab:accepted-block-categories} leave
28,733 awaiting inclusion in Torch, versus
29,833 in Finality-gated. Both queues are large:
about 249\,TPS arrive while timeout recovery certifies only 8.3\,TPS in Torch.
The load percentage refers to healthy static-FHS capacity.

\begin{table}[h]\centering\small
\begin{tabular}{llrrr}\toprule
&Submission cohort&\multicolumn{3}{c}{Mean transaction latency (s)}\\
Protocol&&To inclusion&Inclusion to finality&Total\\\midrule
Torch&During stall&85.65&2.58&88.23\\
Finality-gated&During stall&91.71&0.37&92.07\\
Static FHS&During stall&85.67&2.56&88.23\\
Torch&First 30 s after recovery&50.28&0.38&50.66\\
Finality-gated&First 30 s after recovery&56.29&0.37&56.66\\
Static FHS&First 30 s after recovery&50.35&0.37&50.73\\
\bottomrule\end{tabular}
\caption{Latency decomposition with $I=200$\,ms, $D=120$\,s and 50\% reference load. Each entry averages the three per-run transaction means. Components sum to total latency before rounding; percentile values do not generally add. Submission cohorts are $[0,D)$ and $[D,D+30]$ in the common 150\,s submission window.}
\label{tab:buildup-components}\end{table}

\begin{figure}[!ht]\centering
\evaluationplot{
\definecolor{TorchBlue}{HTML}{0072B2}\definecolor{GatedOrange}{HTML}{D55E00}\definecolor{StaticGray}{HTML}{555555}
\begin{adjustbox}{max width=\linewidth}
\begin{tikzpicture}\begin{axis}[width=0.82\textwidth,height=4.0cm,xlabel={Submission time relative to recovery (s)},ylabel={Transaction finality p50 (s)},xmin=-120,xmax=30,ymin=0,ymax=130,xtick={-120,-80,-40,0,30},grid=major,tick label style={font=\small},label style={font=\small},legend columns=3,legend style={draw=none,font=\small,at={(0.5,-0.37)},anchor=north}]
\path[fill=gray!12] (axis cs:-120,0) rectangle (axis cs:0,130);
\addplot[color=TorchBlue,mark=*,line width=0.8pt,mark size=1.3pt] coordinates {(-117.5,118.005486142) (-112.5,114.442925496) (-107.5,112.030362421) (-102.5,109.450749473) (-97.5,106.978931422) (-92.5,104.427861843) (-87.5,101.952331077) (-82.5,99.438914313) (-77.5,96.932343838) (-72.5,94.472677373) (-67.5,92.018978343) (-62.5,89.445533202) (-57.5,86.908165725) (-52.5,84.438090477) (-47.5,81.896998098) (-42.5,79.415049970) (-37.5,76.895350529) (-32.5,74.400391568) (-27.5,71.987052263) (-22.5,69.415240019) (-17.5,66.946828595) (-12.5,64.433002337) (-7.5,61.952119843) (-2.5,59.396919384) (2.5,56.940053382) (7.5,54.399658068) (12.5,51.970051816) (17.5,49.427704242) (22.5,46.885736110) (27.5,44.417775007)};
\addlegendentry{Torch}
\addplot[color=GatedOrange,mark=triangle*,densely dashed,line width=0.8pt,mark size=1.3pt] coordinates {(-117.5,119.275235521) (-112.5,116.741990346) (-107.5,114.468454187) (-102.5,112.199794549) (-97.5,109.684449823) (-92.5,107.406093399) (-87.5,105.084858592) (-82.5,102.676953153) (-77.5,100.417578162) (-72.5,97.866451028) (-67.5,95.603472809) (-62.5,93.337403866) (-57.5,90.834384887) (-52.5,88.540637055) (-47.5,86.161677894) (-42.5,83.797722603) (-37.5,81.525662460) (-32.5,78.994173595) (-27.5,76.711932131) (-22.5,74.437428382) (-17.5,71.958584120) (-12.5,69.683420500) (-7.5,67.236395079) (-2.5,64.930884328) (2.5,62.649375859) (7.5,60.122823611) (12.5,57.837766618) (17.5,55.544807656) (22.5,53.081321756) (27.5,50.796462334)};
\addlegendentry{Finality-gated}
\addplot[color=StaticGray,mark=square*,dashdotted,line width=0.8pt,mark size=1.3pt] coordinates {(-117.5,117.638718043) (-112.5,114.440537235) (-107.5,111.949854857) (-102.5,109.420078635) (-97.5,106.954770271) (-92.5,104.409750332) (-87.5,101.938242027) (-82.5,99.417371605) (-77.5,96.901256207) (-72.5,94.432709591) (-67.5,91.917996713) (-62.5,89.435850921) (-57.5,86.919459779) (-52.5,84.453617928) (-47.5,81.908517686) (-42.5,79.421808506) (-37.5,76.913240474) (-32.5,74.403335766) (-27.5,71.943098065) (-22.5,69.425104251) (-17.5,66.959209988) (-12.5,64.445766780) (-7.5,61.972067020) (-2.5,59.422313919) (2.5,56.972621171) (7.5,54.454076682) (12.5,51.957626822) (17.5,49.478836563) (22.5,46.950340375) (27.5,44.466306613)};
\addlegendentry{Static FHS}
\end{axis}\end{tikzpicture}
\end{adjustbox}
}
\caption{Finality latency by submission time for the same $I=200$\,ms, $D=120$\,s, 50\%-load runs. Each point is the median across three runs of p50 latency for transactions submitted in a common 5\,s interval, plotted at its midpoint. All transactions in each interval are followed until finality. Shading marks submission during the stall; the unshaded portion covers arrivals in the first 30\,s after recovery. Lines join measured cohorts and do not represent individual transaction trajectories.}
\label{fig:buildup-profile}\end{figure}
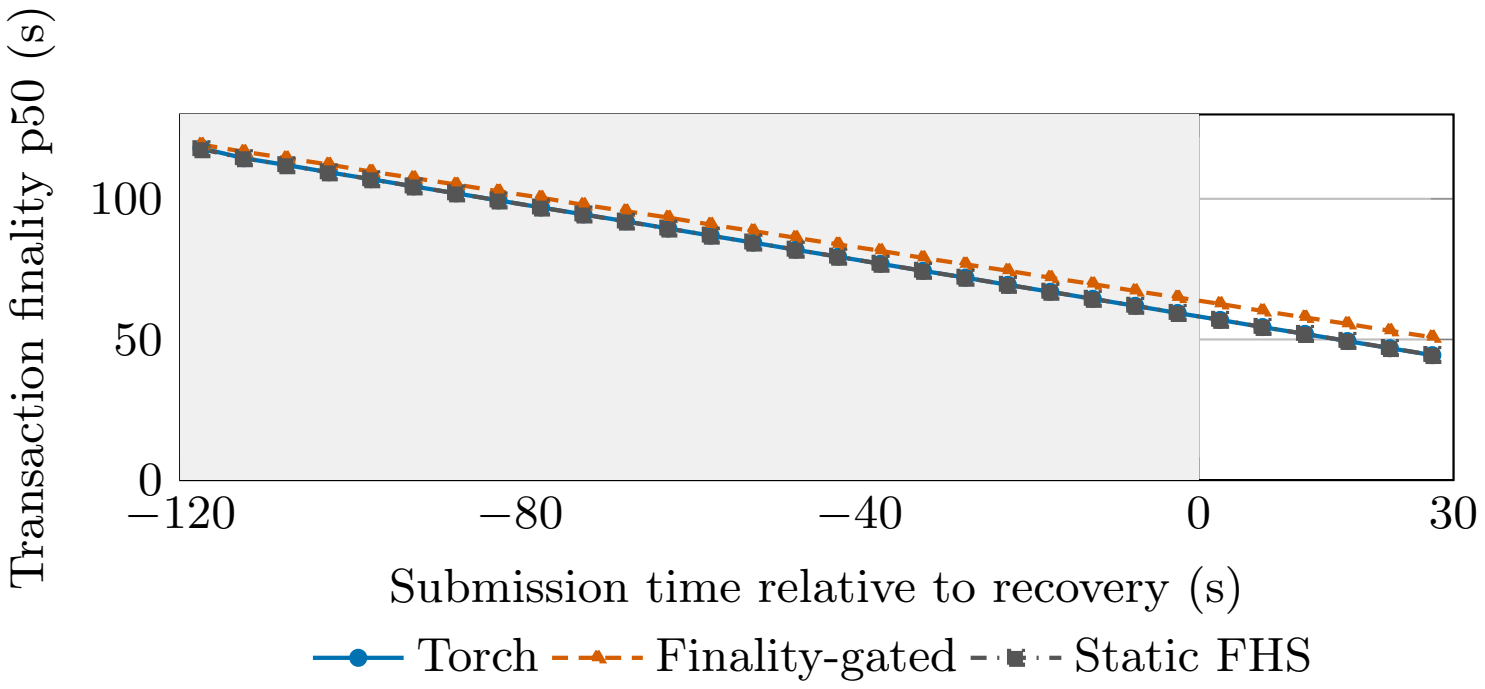
During-stall arrivals save
6.05\,s before inclusion but wait
2.21\,s longer afterwards: a net saving of
3.84\,s. Post-recovery arrivals save
6.00\,s, almost entirely before inclusion. Smaller initial queues and subsequent
handoff costs both contribute; this experiment does not isolate their effects.
\subsubsection{Inclusion, certification and finality of one transaction}
Figure~\ref{fig:matched-timeline} follows transaction 1 in one execution of each
protocol, with seed 0, $I=1000$\,ms, $D=0$ and 10\% reference load. The common
arrival rate is approximately 10 transactions per second, so this transaction
is submitted at relative time 0.100\,s. The horizontal axis is time since the
snapshot/boundary QC, or the virtual marker in static FHS. The dot marks submission,
the open circle the proposal containing the transaction, the triangle that
payload's own QC, and the diamond the first QC evidence that finalises it.
The diamond's label is an event time; subtracting the submission time gives the
transaction-finality latency defined above.
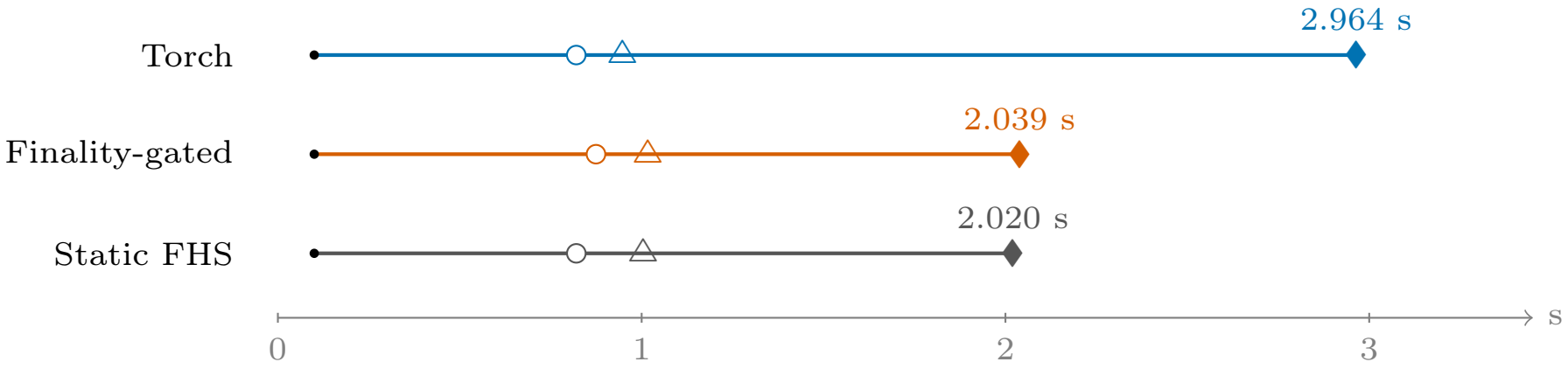
\begin{figure}[!ht]\centering
\evaluationplot{
\definecolor{TorchBlue}{HTML}{0072B2}
\definecolor{GatedOrange}{HTML}{D55E00}
\definecolor{StaticGray}{HTML}{555555}

\begin{adjustbox}{max width=\linewidth}
\begin{tikzpicture}[x=2.75cm,y=0.75cm,font=\scriptsize]
\draw[->,gray] (0,-0.65)--(3.45,-0.65) node[right]{s};
\draw[gray] (0,-0.6)--(0,-0.7) node[below]{0};
\draw[gray] (1,-0.6)--(1,-0.7) node[below]{1};
\draw[gray] (2,-0.6)--(2,-0.7) node[below]{2};
\draw[gray] (3,-0.6)--(3,-0.7) node[below]{3};
\node[anchor=east] at (-0.08,2){Torch};
\draw[TorchBlue,line width=0.8pt] (0.1,2)--(2.963688,2);
\fill[black] (0.1,2) circle (1pt);
\draw[TorchBlue,fill=white] (0.820266,2) circle (2pt);
\node[TorchBlue,inner sep=0pt] at (0.947358,2) {$\triangle$};
\node[TorchBlue,inner sep=0pt] at (2.963688,2) {$\blacklozenge$};
\node[anchor=south,TorchBlue] at (2.963688,2.1){2.964 s};
\node[anchor=east] at (-0.08,1){Finality-gated};
\draw[GatedOrange,line width=0.8pt] (0.1,1)--(2.038519,1);
\fill[black] (0.1,1) circle (1pt);
\draw[GatedOrange,fill=white] (0.874449,1) circle (2pt);
\node[GatedOrange,inner sep=0pt] at (1.017315,1) {$\triangle$};
\node[GatedOrange,inner sep=0pt] at (2.038519,1) {$\blacklozenge$};
\node[anchor=south,GatedOrange] at (2.038519,1.1){2.039 s};
\node[anchor=east] at (-0.08,0){Static FHS};
\draw[StaticGray,line width=0.8pt] (0.1,0)--(2.019840,0);
\fill[black] (0.1,0) circle (1pt);
\draw[StaticGray,fill=white] (0.820380,0) circle (2pt);
\node[StaticGray,inner sep=0pt] at (1.004429,0) {$\triangle$};
\node[StaticGray,inner sep=0pt] at (2.019840,0) {$\blacklozenge$};
\node[anchor=south,StaticGray] at (2.019840,0.1){2.020 s};
\end{tikzpicture}
\end{adjustbox}
}
\caption{Submission, inclusion, certification and finality of transaction 1 in seed 0, with $I=1000$\,ms, $D=0$ and 10\% reference load. Times are relative to the selected snapshot/boundary QC or static-FHS marker. The filled dot marks submission; the open circle marks the proposal containing the transaction; the triangle marks that payload\textquotesingle s QC; and the diamond marks the first QC evidence that finalises it. Diamond labels are event times, from which the submission time must be subtracted to obtain transaction-finality latency.}
\label{fig:matched-timeline}\end{figure}
Torch includes the transaction in its epoch $e$'s transition attempt at 0.820\,s. The attempt's QC is collected at 0.947\,s, but the certificate does not yet finalise the transaction's block: Torch's truncation rule still applies to the old epoch's tail. It becomes final by inheritance at 2.964\,s, giving a submission-to-finality latency of approximately 2.864\,s.

Finality-gated's committee for epoch $e$ completes an empty drain before this transaction is included. The transaction enters the first payload of epoch $e+1$ at 0.874\,s and is finalised at 2.039\,s, for a latency of 1.939\,s. Static FHS proposes its containing block at 0.820\,s and produces finality evidence at 2.020\,s, for a latency of 1.920\,s. This trace locates the waits for inclusion and finality in one execution; the
percentile figures report the complete transaction sets across seeds. Whether a
particular transaction's block is included or certified earlier is not sufficient
to determine which mechanism gives it the lowest finality latency.

\subsection{Complete results and scope}
The evaluation contains 576 short-stall runs, 252 saturated healthy-throughput
runs, 333 prolonged-stall runs and 288 healthy-handoff finality runs at longer
epoch lengths, in addition to the static-FHS calibrations.
Table~\ref{tab:matched-complete} gives p50, p95 and p99 for the 64 short-stall
settings of $(I,D,\rho)$. Each protocol has separate p50, p95 and p99 columns in milliseconds,
with each percentile summarised by its median across three runs. Figures~\ref{fig:direct-throughput}
and~\ref{fig:buildup-profile} summarise the throughput and submission-cohort
experiments; their complete per-run counts, rates and latency components are
supplied with the implementation. Every finite transaction cohort completed
before its observation limit, so unfinished transactions were not excluded.
\begingroup\footnotesize\setlength{\tabcolsep}{2.5pt}\renewcommand{\arraystretch}{0.85}
\evaluationtablerules\setlength{\arrayrulewidth}{0.25pt}
\begin{longtable}{|r|r|r!{\evaluationrulecolor\vrule width 1.2pt}r|>{\columncolor[gray]{0.94}}r|>{\columncolor[gray]{0.87}}r!{\evaluationrulecolor\vrule width 1.2pt}r|>{\columncolor[gray]{0.94}}r|>{\columncolor[gray]{0.87}}r!{\evaluationrulecolor\vrule width 1.2pt}r|>{\columncolor[gray]{0.94}}r|>{\columncolor[gray]{0.87}}r|}
\caption{Transaction-finality latency in milliseconds for all short-stall settings. Each percentile is the median across three runs. Light-grey columns give p95; darker-grey columns give p99.}\label{tab:matched-complete}\\
\hline
\multicolumn{3}{|c!{\evaluationrulecolor\vrule width 1.2pt}}{Parameters}&\multicolumn{3}{c!{\evaluationrulecolor\vrule width 1.2pt}}{Torch}&\multicolumn{3}{c!{\evaluationrulecolor\vrule width 1.2pt}}{Finality-gated}&\multicolumn{3}{c|}{Static FHS}\\\hline
$I$ (ms)&$D$ (s)&$\rho$ (\%)&p50&p95&p99&p50&p95&p99&p50&p95&p99\\\hline
\endfirsthead
\hline
\multicolumn{3}{|c!{\evaluationrulecolor\vrule width 1.2pt}}{Parameters}&\multicolumn{3}{c!{\evaluationrulecolor\vrule width 1.2pt}}{Torch}&\multicolumn{3}{c!{\evaluationrulecolor\vrule width 1.2pt}}{Finality-gated}&\multicolumn{3}{c|}{Static FHS}\\\hline
$I$ (ms)&$D$ (s)&$\rho$ (\%)&p50&p95&p99&p50&p95&p99&p50&p95&p99\\\hline
\endhead
\multicolumn{12}{r}{Continued on next page}\\\endfoot
\endlastfoot
0&0&10&430&559&642&427&576&707&427&538&568\\\hline
0&0&30&430&558&648&427&575&706&427&538&568\\\hline
0&0&50&430&558&646&431&574&706&428&539&569\\\hline
0&0&100&488&599&702&1369&2265&2347&483&578&609\\\hline
0&2&10&436&1020&2219&434&1105&2303&434&1034&2232\\\hline
0&2&30&439&1361&2224&437&1398&2309&435&1367&2238\\\hline
0&2&50&443&1656&2290&445&1738&2368&439&1649&2301\\\hline
0&2&100&2439&2550&2654&3406&4227&4310&2388&2502&2536\\\hline
0&5&10&448&3687&4817&446&4034&5233&444&3628&4826\\\hline
0&5&30&456&3982&4864&454&4324&5238&451&3966&4832\\\hline
0&5&50&473&4266&4980&482&4679&5296&466&4254&4895\\\hline
0&5&100&5069&5192&5294&6291&7121&7203&5027&5118&5145\\\hline
0&10&10&488&8687&9817&487&9034&10233&479&8628&9826\\\hline
0&10&30&539&8982&9864&598&9324&10238&520&8966&9832\\\hline
0&10&50&2533&9266&9980&3383&9679&10296&2492&9254&9895\\\hline
0&10&100&10080&10199&10303&11301&12114&12197&10021&10116&10143\\\hline
200&0&10&477&595&736&472&605&758&472&573&593\\\hline
200&0&30&476&594&730&473&605&758&472&574&594\\\hline
200&0&50&476&594&730&474&605&758&472&574&594\\\hline
200&0&100&490&610&744&1291&2109&2243&480&582&603\\\hline
200&2&10&484&1018&2225&481&1161&2368&481&1032&2239\\\hline
200&2&30&486&1426&2225&484&1527&2368&483&1435&2239\\\hline
200&2&50&491&1688&2285&491&1832&2415&487&1694&2295\\\hline
200&2&100&2456&2577&2712&3304&4101&4234&2456&2557&2578\\\hline
200&5&10&496&3617&4824&495&4091&5297&493&3626&4833\\\hline
200&5&30&504&4010&4830&504&4456&5297&500&3980&4833\\\hline
200&5&50&522&4244&4964&529&4768&5345&515&4239&4865\\\hline
200&5&100&5024&5151&5287&6231&7018&7152&4993&5094&5116\\\hline
200&10&10&534&8617&9824&537&9091&10297&528&8626&9833\\\hline
200&10&30&575&9010&9830&615&9456&10297&560&8980&9833\\\hline
200&10&50&2536&9244&9964&3229&9768&10345&2512&9241&9865\\\hline
200&10&100&10024&10151&10287&11230&12015&12147&9992&10093&10114\\\hline
500&0&10&922&1174&1555&902&1141&1174&903&1129&1161\\\hline
500&0&30&936&1200&1579&903&1144&1183&921&1150&1184\\\hline
500&0&50&932&1194&1580&904&1144&1180&924&1151&1186\\\hline
500&0&100&931&1193&1576&906&1146&1181&921&1149&1183\\\hline
500&2&10&956&1568&2527&910&1469&2669&952&1330&2298\\\hline
500&2&30&952&1559&2527&932&1632&2669&940&1352&2313\\\hline
500&2&50&955&1683&2527&946&1965&2669&944&1682&2308\\\hline
500&2&100&2297&2562&2943&2710&2950&2985&2296&2523&2557\\\hline
500&5&10&969&3694&4894&972&4399&5599&947&3696&4896\\\hline
500&5&30&983&4127&4894&975&4564&5599&982&3877&4896\\\hline
500&5&50&1019&4464&5064&1021&4897&5599&1003&4215&4896\\\hline
500&5&100&4999&5267&5642&5639&5879&5914&4979&5207&5242\\\hline
500&10&10&1075&8625&9825&1064&9399&10599&1052&8634&9834\\\hline
500&10&30&1114&8879&9825&1119&9564&10599&1085&8634&9834\\\hline
500&10&50&2092&9215&9825&3158&9897&10599&2084&8799&9834\\\hline
500&10&100&9577&9892&10217&10639&10879&10914&9557&9790&9845\\\hline
1000&0&10&1680&2257&2857&1665&2141&2168&1619&2078&2105\\\hline
1000&0&30&1707&2308&2908&1640&2103&2155&1665&2109&2162\\\hline
1000&0&50&1704&2312&2912&1656&2118&2171&1662&2108&2161\\\hline
1000&0&100&1700&2318&2918&1650&2114&2165&1666&2115&2167\\\hline
1000&2&10&1749&2475&3075&1723&2193&3072&1711&2169&2224\\\hline
1000&2&30&1713&2494&3094&1692&2188&3138&1688&2138&2291\\\hline
1000&2&50&1713&2500&3100&1700&2212&3152&1685&2132&2296\\\hline
1000&2&100&2075&2688&3288&2946&3412&3462&2046&2495&2547\\\hline
1000&5&10&1807&4727&5927&1782&4872&6072&1775&4627&5227\\\hline
1000&5&30&1808&4794&5994&1781&4938&6138&1777&4685&5285\\\hline
1000&5&50&1851&4807&6007&1842&5208&6152&1812&4694&5294\\\hline
1000&5&100&5075&5688&6288&5947&6412&6462&5047&5496&5549\\\hline
1000&10&10&1916&8523&9723&1886&9808&11008&1883&8542&9742\\\hline
1000&10&30&1937&8590&9790&2006&9875&11075&1903&8609&9809\\\hline
1000&10&50&2119&8948&9803&3386&10148&11088&2064&8622&9822\\\hline
1000&10&100&8863&9748&10160&10895&11360&11409&8824&9291&9832\\\hline
\end{longtable}\endgroup

\paragraph{Longer-epoch stall example.}
Figure~\ref{fig:evaluation-overview} in Section~\ref{sec:evaluation} uses nine
additional runs at $M=100$, retaining 200\,ms payload pacing, a 120\,s stall,
50\% reference load, the 150\,s submission window and three seeds.
Torch certifies 1000 transactions during the stall in every seed, while
Finality-gated certifies none; all counted transactions eventually finalise.
Mean transaction-finality latency, averaged across the three per-run means,
is 88.23\,s for Torch, 90.72\,s for Finality-gated and 88.25\,s for static FHS
for arrivals during the stall. For arrivals in the first 30\,s after recovery,
the respective means are 50.68, 53.65 and 50.71\,s. Figure~\ref{fig:evaluation-overview}(b)
subtracts each seed's static-FHS cohort mean before averaging the differences
across seeds: Finality-gated adds 2.47 and 2.94\,s for the two cohorts, while
Torch differs by $-0.015$ and $-0.024$\,s. These small negative differences
indicate near-equal performance to static FHS in this setting.

\subsubsection{Healthy finality at longer epoch lengths}
Table~\ref{tab:healthy-long-epochs} extends the healthy-communication finality
measurements to minimum epoch lengths $M=100$ and $M=1000$. For each length,
we use the same four payload intervals, four reference loads and three seeds
as in the short-stall grid, giving 144 runs across the three protocols.
The static-FHS calibration rates are reused, so each pacing/load setting has
the same offered transaction rate as at $M=20$. The initial queue is empty;
transactions are submitted for 30\,s starting at the first collected QC for
epoch~1's snapshot or boundary, or the corresponding virtual height in static
FHS. Background traffic continues until every selected transaction finalises.

At $M=100$, 200\,ms pacing and 100\% reference load, Torch's p95 finality
latency is 586\,ms versus 861\,ms for Finality-gated; p99 is 616\,ms versus
897\,ms. At 50\% load, p95 is nearly equal: 576 versus 577\,ms.
At $M=1000$, the 100\%-load p95 values are 589 and 585\,ms, respectively.
The healthy finality advantage at 200\,ms pacing therefore diminishes with
longer epochs in these measurements. At 500\,ms pacing and 100\% load,
p95 is 1155 versus 1150\,ms for $M=100$, and 1155 versus 1151\,ms for
$M=1000$; Finality-gated also has lower p99 at both lengths.

These are boundary-anchored transaction cohorts, rather than averages over
whole epochs. At $M=1000$, the 30\,s submission window covers the anchored
handoff but no further rotations; shorter epochs can include additional
handoffs. Changing $M$ also changes the leader phase at the anchor under the
fixed schedule. The measurements do not isolate these effects.

\begingroup\footnotesize\setlength{\tabcolsep}{2.5pt}\renewcommand{\arraystretch}{0.85}
\evaluationtablerules\setlength{\arrayrulewidth}{0.25pt}
\begin{longtable}{|r|r|r!{\evaluationrulecolor\vrule width 1.2pt}r|>{\columncolor[gray]{0.94}}r|>{\columncolor[gray]{0.87}}r!{\evaluationrulecolor\vrule width 1.2pt}r|>{\columncolor[gray]{0.94}}r|>{\columncolor[gray]{0.87}}r!{\evaluationrulecolor\vrule width 1.2pt}r|>{\columncolor[gray]{0.94}}r|>{\columncolor[gray]{0.87}}r|}
\caption{Healthy-handoff transaction-finality latency in milliseconds at minimum epoch lengths $M=100$ and $M=1000$. Each percentile is the median across three runs. Light-grey columns give p95; darker-grey columns give p99.}\label{tab:healthy-long-epochs}\\
\hline
\multicolumn{3}{|c!{\evaluationrulecolor\vrule width 1.2pt}}{Parameters}&\multicolumn{3}{c!{\evaluationrulecolor\vrule width 1.2pt}}{Torch}&\multicolumn{3}{c!{\evaluationrulecolor\vrule width 1.2pt}}{Finality-gated}&\multicolumn{3}{c|}{Static FHS}\\\hline
$M$&$I$ (ms)&$\rho$ (\%)&p50&p95&p99&p50&p95&p99&p50&p95&p99\\\hline
\endfirsthead
\hline
\multicolumn{3}{|c!{\evaluationrulecolor\vrule width 1.2pt}}{Parameters}&\multicolumn{3}{c!{\evaluationrulecolor\vrule width 1.2pt}}{Torch}&\multicolumn{3}{c!{\evaluationrulecolor\vrule width 1.2pt}}{Finality-gated}&\multicolumn{3}{c|}{Static FHS}\\\hline
$M$&$I$ (ms)&$\rho$ (\%)&p50&p95&p99&p50&p95&p99&p50&p95&p99\\\hline
\endhead
\multicolumn{12}{r}{Continued on next page}\\\endfoot
\endlastfoot
100&0&10&428&540&572&427&542&582&428&538&569\\\hline
100&0&30&428&540&571&427&543&579&428&538&568\\\hline
100&0&50&428&540&571&428&543&580&428&538&568\\\hline
100&0&100&485&580&612&583&796&833&498&589&617\\\hline
100&200&10&474&576&604&473&577&608&473&573&595\\\hline
100&200&30&473&576&603&473&577&607&473&573&593\\\hline
100&200&50&473&576&602&473&577&608&473&574&593\\\hline
100&200&100&482&586&616&623&861&897&487&588&609\\\hline
100&500&10&911&1148&1186&918&1151&1183&908&1138&1172\\\hline
100&500&30&930&1163&1207&921&1151&1184&926&1154&1189\\\hline
100&500&50&924&1155&1204&921&1151&1185&920&1149&1183\\\hline
100&500&100&925&1155&1204&920&1150&1183&923&1151&1185\\\hline
100&1000&10&1654&2106&2554&1678&2152&2174&1626&2085&2110\\\hline
100&1000&30&1684&2148&2621&1660&2110&2160&1672&2116&2169\\\hline
100&1000&50&1687&2152&2634&1672&2124&2175&1676&2123&2175\\\hline
100&1000&100&1684&2149&2644&1674&2125&2178&1671&2120&2169\\\hline
1000&0&10&427&538&566&428&539&567&428&537&566\\\hline
1000&0&30&427&539&567&428&539&567&428&537&565\\\hline
1000&0&50&428&538&567&428&538&568&428&537&566\\\hline
1000&0&100&500&596&625&495&588&615&482&574&602\\\hline
1000&200&10&473&573&593&473&574&593&472&573&593\\\hline
1000&200&30&472&573&592&473&574&593&472&573&593\\\hline
1000&200&50&473&573&592&473&573&593&472&573&593\\\hline
1000&200&100&488&589&611&485&585&606&484&586&609\\\hline
1000&500&10&909&1144&1182&934&1168&1191&904&1131&1161\\\hline
1000&500&30&927&1160&1208&919&1151&1184&922&1150&1183\\\hline
1000&500&50&925&1156&1204&918&1147&1181&921&1148&1183\\\hline
1000&500&100&924&1155&1202&921&1151&1183&921&1149&1181\\\hline
1000&1000&10&1642&2099&2549&1625&2083&2105&1623&2076&2105\\\hline
1000&1000&30&1673&2138&2615&1657&2109&2156&1664&2109&2162\\\hline
1000&1000&50&1684&2148&2629&1668&2115&2168&1672&2116&2170\\\hline
1000&1000&100&1688&2152&2639&1670&2122&2173&1672&2121&2172\\\hline
\end{longtable}\endgroup

\subsubsection{Interpretation and limitations}
The direct throughput measurements support the paper's motivation that empty
draining costs payload capacity, particularly with short epochs when network
rounds determine progress. This healthy-throughput advantage diminishes as epochs
grow. At $M=10000$, unpaced throughput is approximately 585\,TPS for both
protocols, with overlapping observed seed ranges. This long-epoch reference point
does not establish a convergence threshold. Long payload intervals can
also hide the drain cost. During the tested finality-loss intervals, Torch
repeatedly certifies useful payloads that Finality-gated's drains exclude, including in
every third of each prolonged stall. Finalised throughput is zero for all
protocols during these intervals; the positive certification rate measures
useful progress under the chosen schedule, not a bound under arbitrary asynchrony.

Backlog snapshots and latency decomposition show a smaller inclusion queue and
shorter inclusion waits for Torch. For transactions submitted during the stall,
a longer post-inclusion wait partly offsets that advantage. These observations
do not isolate the initial backlog reduction from the cost of later Finality-gated
handoffs while the queue is served. For example, with
$I=1000$\,ms and 50\% reference load, Torch's p95 is 8.95\,s versus Finality-gated's
10.15\,s for a 10\,s stall, but with healthy communication its p99 is 2.91\,s
versus 2.17\,s. Across the short-stall grid, Torch's median penalty is at most
67\,ms; its largest p99 penalty is 753\,ms (35\%). Preserving payload production
therefore does not always imply earlier finality.

The offered load is calibrated against healthy static-FHS capacity. Even a
50\% reference load can exceed Torch's timeout-limited throughput during a stall,
so epoch stretching need not prevent a large inclusion queue. The simulation
omits signature verification, transaction execution, message serialisation and
bandwidth contention; transactions are immediately available to all eligible
proposers. In particular, boundary fanout incurs network delay but no bandwidth
queueing. Pacing models a minimum payload interval rather than measured
construction cost. The queue is initially empty, submission windows are 30\,s
or 150\,s, and each setting has three seeds. Committee size is fixed, and epoch
length varies in the healthy-throughput and healthy-finality experiments, with
an additional stall example at $M=100$; the
$M=10000$ throughput runs use
two measured epochs rather than twenty. The results describe these simulated
settings, rather than establish production latency or scalability.

\subsubsection{Reproduction}
The standalone simulator repository~\cite{torch-simulator} supplies the simulator, archive-derived
matrix and extraction script, parameter files, per-run outputs and figure
generator. The derived matrix is bundled, so rerunning the simulation requires
no network access. The first command below is only needed to independently
rederive that matrix from the public archive. Using Python 3.12 or later
(the reported runs used 3.12.16), run the commands from the repository root to
regenerate the numerical results, plots and tables. The final command also
builds a standalone plot-only PDF at
\path{figures/matched/simulation_figures.pdf}. The simulation requires no
third-party Python runtime packages; optional PDF compilation uses PDFLaTeX
with PGFPlots and standard LaTeX table packages.
\begin{verbatim}
python experiments/derive_cloudping_matrix.py \
  --archive /tmp/cloudping.tgz --download
python experiments/run_matched_handoff.py
python experiments/run_throughput.py
python experiments/run_prolonged_throughput.py
python experiments/run_large_epoch_capacity.py
python experiments/run_prolonged_throughput.py \
  --config experiments/prolonged_epoch_100.toml \
  --out results/prolonged_epoch_100
python experiments/run_matched_handoff.py \
  --config experiments/healthy_finality_100.toml \
  --out results/healthy_finality_100
python experiments/run_matched_handoff.py \
  --config experiments/healthy_finality_1000.toml \
  --out results/healthy_finality_1000
python experiments/build_matched_figures.py --compile
\end{verbatim}
The data retain their collection-time source fingerprints; subsequent changes
to presentation sources do not change the recorded numerical observations.
The parameter files record the seed counts, submission windows, observation
limits and healthy-throughput measurement windows. The result metadata records the calibration rates and a source fingerprint;
the figure manifest records hashes of its numerical inputs. Per-run outputs are grouped under \path{results/matched_handoff/},
\path{results/throughput/}, \path{results/large_epoch_capacity/} and
\path{results/prolonged_throughput/}. The longer-epoch stall example is in
\path{results/prolonged_epoch_100/}. The longer-epoch finality outputs are in
\path{results/healthy_finality_100/} and
\path{results/healthy_finality_1000/}. Each supplies per-run values and a
\path{table.csv} percentile summary. The short-stall percentile summary is
\path{table.csv}; the prolonged-stall outputs also include \path{backlog.csv},
\path{cohorts.csv}, \path{submission_bins.csv} and \path{block_events.csv.gz} for
independent inspection of inclusion queues and latency decomposition.

\clearpage
\endgroup

\fi

\end{document}